\documentclass[longauth]{aa} 

\usepackage{graphicx}
\usepackage{xcolor}
\usepackage{txfonts}
\usepackage{hyperref}
\usepackage{tikz}
\usepackage{orcidlink}
\hypersetup{
    colorlinks=true,
    linkcolor=blue,
    citecolor=teal,
    urlcolor=magenta,
}
\usepackage{booktabs}
\usepackage{listings}

\defcitealias{DR4-DPACP-207}{LL26}

\newcommand{\Gaia}{{\it Gaia }}

\definecolor{lime}{HTML}{A6CE39}
\DeclareRobustCommand{\orcidicon}{
	\begin{tikzpicture}
	\draw[lime, fill=lime] (0,0)
	circle [radius=0.16]
	node[white] {{\fontfamily{qag}\selectfont \tiny ID}};
	\draw[white, fill=white] (-0.0625,0.095)
	circle [radius=0.007];
	\end{tikzpicture}
	\hspace{-2mm}
}
\DeclareRobustCommand{\orcit}[1]{
	\href{https://orcid.org/#1}{\orcidicon}
}
\titlerunning{3D geometry of the Large Magellanic Cloud}

\begin{document} 
\definecolor{dkgreen}{rgb}{0,0.6,0}
\definecolor{gray}{rgb}{0.5,0.5,0.5}
\definecolor{mauve}{rgb}{0.58,0,0.82}

  \title{\Gaia Data Release 4:\\ The parallax and 3D geometry of the Large Magellanic Cloud}

   \author{
{\it Gaia} Collaboration
\and A.~Recio-Blanco\orcit{0000-0002-6550-7377}\inst{\ref{inst:0001}}\thanks{Corresponding author: \email{alejandra.recio-blanco@oca.eu}}
\and C.~Navarrete\orcit{0000-0002-4777-9934}\inst{\ref{inst:0001},\ref{inst:0003}}\thanks{Corresponding author: \email{camila.navarrete@usm.cl}}
\and M.~Cruz Reyes\orcit{0000-0003-2443-173X}\inst{\ref{inst:0005}}\thanks{Corresponding author: \email{mcruzre1@jh.edu}}
\and R.I.~Anderson\orcit{0000-0001-8089-4419}\inst{\ref{inst:0004}}
\and L.~Lindegren\orcit{0000-0002-5443-3026}\inst{\ref{inst:0006}}
\and N.~Nardetto\orcit{0000-0002-7399-0231}\inst{\ref{inst:0001}}
\and P.J.~McMillan\orcit{0000-0002-8861-2620}\inst{\ref{inst:0008}}
\and J.~Bland-Hawthorn\orcit{0000-0001-7516-4016}\inst{\ref{inst:0009}}
\and N.~Cristi-Cambiaso\orcit{0009-0005-2053-1671}\inst{\ref{inst:0001},\ref{inst:0011}}
\and D.~Stello\orcit{0000-0002-4879-3519}\inst{\ref{inst:0012},\ref{inst:0009}}
\and S.~Khanna\orcit{0000-0002-2604-4277}\inst{\ref{inst:0014}}
\and P.A.~Palicio\orcit{0000-0002-7432-8709}\inst{\ref{inst:0001},\ref{inst:0016},\ref{inst:0017}}
\and R.~Drimmel\orcit{0000-0002-1777-5502}\inst{\ref{inst:0014}}
\and \'{O}.~Jim\'{e}nez-Arranz\orcit{0000-0001-7434-5165}\inst{\ref{inst:0006}}
\and J.~Hern\'{a}ndez\orcit{0000-0002-0361-4994}\inst{\ref{inst:0020}}
\and E.~Poggio\orcit{0000-0003-3793-8505}\inst{\ref{inst:0014}}
\and P.~Kervella\orcit{0000-0003-0626-1749}\inst{\ref{inst:0022},\ref{inst:0023}}
\and P.~de Laverny\orcit{0000-0002-2817-4104}\inst{\ref{inst:0001}}
\and M.~Biermann\orcit{0000-0002-5791-9056}\inst{\ref{inst:0025}}
\and G.M.~Seabroke\orcit{0000-0003-4072-9536}\inst{\ref{inst:0026}}
\and A.G.A.~Brown\orcit{0000-0002-7419-9679}\inst{\ref{inst:0027}}
\and A.~Vallenari\orcit{0000-0003-0014-519X}\inst{\ref{inst:0028}}
\and J.~Sahlmann\orcit{0000-0001-9525-3673}\inst{\ref{inst:0020}}
\and J.H.J.~de Bruijne\orcit{0000-0001-6459-8599}\inst{\ref{inst:0030}}
\and T.~Prusti\orcit{0000-0003-3120-7867}\inst{\ref{inst:0031},\ref{inst:0030}}
\and F.~Arenou\orcit{0000-0003-2837-3899}\inst{\ref{inst:0033},\ref{inst:0022}}
\and C.~Babusiaux\orcit{0000-0002-7631-348X}\inst{\ref{inst:0035}}
\and J.~Bakker\inst{\ref{inst:0020}}
\and A.~Barbier\orcit{0009-0004-0983-931X}\inst{\ref{inst:0037}}
\and O.L.~Creevey\orcit{0000-0003-1853-6631}\inst{\ref{inst:0001}}
\and C.~Ducourant\orcit{0000-0003-4843-8979}\inst{\ref{inst:0039}}
\and D.W.~Evans\orcit{0000-0002-6685-5998}\inst{\ref{inst:0040}}
\and L.~Eyer\orcit{0000-0002-0182-8040}\inst{\ref{inst:0041}}
\and C.~Jordi\orcit{0000-0001-5495-9602}\inst{\ref{inst:0042},\ref{inst:0043},\ref{inst:0044}}
\and S.A.~Klioner\orcit{0000-0003-4682-7831}\inst{\ref{inst:0045}}
\and U.~Lammers\orcit{0000-0001-8309-3801}\inst{\ref{inst:0020}}
\and X.~Luri\orcit{0000-0001-5428-9397}\inst{\ref{inst:0042},\ref{inst:0048},\ref{inst:0043}}
\and F.~Mignard\orcit{0000-0002-9525-6505}\inst{\ref{inst:0001}}
\and S.~Randich\orcit{0000-0003-2438-0899}\inst{\ref{inst:0051}}
\and P.~Sartoretti\orcit{0000-0002-6574-7565}\inst{\ref{inst:0033},\ref{inst:0022}}
\and R.~Smiljanic\orcit{0000-0003-0942-7855}\inst{\ref{inst:0054}}
\and P.~Tanga\orcit{0000-0002-2718-997X}\inst{\ref{inst:0001},\ref{inst:0051}}
\and D.~Teyssier\orcit{0000-0002-6261-5292}\inst{\ref{inst:0020},\ref{inst:0058}}
\and N.A.~Walton\orcit{0000-0003-3983-8778}\inst{\ref{inst:0040}}
\and C.~Aerts\orcit{0000-0003-1822-7126}\inst{\ref{inst:0060},\ref{inst:0061},\ref{inst:0062}}
\and C.A.L.~Bailer-Jones\inst{\ref{inst:0062}}
\and U.~Bastian\orcit{0000-0002-8667-1715}\inst{\ref{inst:0025}}
\and M.~Cropper\orcit{0000-0003-4571-9468}\inst{\ref{inst:0026}}
\and A.~Hutton\inst{\ref{inst:0020}}
\and F.~Jansen\inst{\ref{inst:0067}}
\and D.~Katz\orcit{0000-0001-7986-3164}\inst{\ref{inst:0022}}
\and C.~Nicolas\inst{\ref{inst:0037}}
\and C.~Soubiran\orcit{0000-0003-3304-8134}\inst{\ref{inst:0039}}
\and F.~Th\'{e}venin\orcit{0000-0002-5032-2476}\inst{\ref{inst:0001}}
\and F.~van Leeuwen\orcit{0000-0003-1781-4441}\inst{\ref{inst:0040}}
\and R.~Andrae\orcit{0000-0001-8006-6365}\inst{\ref{inst:0062},\ref{inst:0074}}
\and M.~Audard\orcit{0000-0003-4721-034X}\inst{\ref{inst:0041}}
\and R.~Blomme\orcit{0000-0002-2526-346X}\inst{\ref{inst:0076}}
\and J.~Casta\~{n}eda\orcit{0000-0001-7820-946X}\inst{\ref{inst:0077},\ref{inst:0042},\ref{inst:0043}}
\and F.~De Angeli\orcit{0000-0003-1879-0488}\inst{\ref{inst:0040}}
\and C.~Fabricius\orcit{0000-0003-2639-1372}\inst{\ref{inst:0043},\ref{inst:0042},\ref{inst:0048}}
\and M.~Fouesneau\orcit{0000-0001-9256-5516}\inst{\ref{inst:0062}}
\and Y.~Fr\'{e}mat\orcit{0000-0002-4645-6017}\inst{\ref{inst:0076}}
\and L.~Galluccio\orcit{0000-0002-8541-0476}\inst{\ref{inst:0001},\ref{inst:0087}}
\and A.~Guerrier\orcit{0009-0009-8218-5670}\inst{\ref{inst:0037}}
\and U.~Heiter\orcit{0000-0001-6825-1066}\inst{\ref{inst:0089}}
\and E.~Masana\orcit{0000-0002-4819-329X}\inst{\ref{inst:0043},\ref{inst:0042},\ref{inst:0048}}
\and R.~Messineo\inst{\ref{inst:0093}}
\and K.~Nienartowicz\orcit{0000-0001-5415-0547}\inst{\ref{inst:0094},\ref{inst:0095}}
\and F.~Pailler\orcit{0000-0002-4834-481X}\inst{\ref{inst:0037}}
\and P.~Panuzzo\orcit{0000-0002-0016-8271}\inst{\ref{inst:0033},\ref{inst:0022}}
\and W.~Roux\orcit{0000-0002-7816-1950}\inst{\ref{inst:0037}}
\and R.~Sordo\orcit{0000-0003-4979-0659}\inst{\ref{inst:0028}}
\and G.~Gracia-Abril\orcit{0009-0002-3537-2982}\inst{\ref{inst:0101},\ref{inst:0025}}
\and A.~Mora\inst{\ref{inst:0058}}
\and J.~Portell\orcit{0000-0002-8886-8925}\inst{\ref{inst:0077},\ref{inst:0042},\ref{inst:0043}}
\and M.~Altmann\orcit{0000-0002-0530-0913}\inst{\ref{inst:0025},\ref{inst:0108}}
\and K.~Benson\inst{\ref{inst:0026}}
\and J.~Berthier\orcit{0000-0003-1846-6485}\inst{\ref{inst:0108}}
\and P.W.~Burgess\orcit{0009-0002-6668-4559}\inst{\ref{inst:0040}}
\and D.~Busonero\orcit{0000-0002-3903-7076}\inst{\ref{inst:0014}}
\and G.~Busso\orcit{0000-0003-0937-9849}\inst{\ref{inst:0040}}
\and H.~C\'{a}novas\orcit{0000-0001-7668-8022}\inst{\ref{inst:0058}}
\and J.M.~Carrasco\orcit{0000-0002-3029-5853}\inst{\ref{inst:0048},\ref{inst:0042},\ref{inst:0043}}
\and B.~Carry\orcit{0000-0001-5242-3089}\inst{\ref{inst:0001}}
\and A.~Cellino\orcit{0000-0002-6645-334X}\inst{\ref{inst:0014}}
\and N.~Cheek\inst{\ref{inst:0120}}
\and G.~Clementini\orcit{0000-0001-9206-9723}\inst{\ref{inst:0121}}
\and Y.~Damerdji\orcit{0000-0002-3107-4024}\inst{\ref{inst:0122},\ref{inst:0123},\ref{inst:0124}}
\and M.~Davidson\orcit{0000-0001-9271-4411}\inst{\ref{inst:0125}}
\and P.~de Teodoro\inst{\ref{inst:0020}}
\and L.~Delchambre\orcit{0000-0003-2559-408X}\inst{\ref{inst:0123}}
\and A.~Dell'Oro\orcit{0000-0003-1561-9685}\inst{\ref{inst:0051}}
\and E.~Fraile Garcia\orcit{0000-0001-7742-9663}\inst{\ref{inst:0129}}
\and D.~Garabato\orcit{0000-0002-7133-6623}\inst{\ref{inst:0130},\ref{inst:0131}}
\and P.~Garc\'{i}a-Lario\orcit{0000-0003-4039-8212}\inst{\ref{inst:0020}}
\and N.~Garralda Torres\inst{\ref{inst:0133}}
\and P.~Gavras\orcit{0000-0002-4383-4836}\inst{\ref{inst:0129}}
\and R.~Haigron\inst{\ref{inst:0033},\ref{inst:0022}}
\and N.C.~Hambly\orcit{0000-0002-9901-9064}\inst{\ref{inst:0125}}
\and D.L.~Harrison\orcit{0000-0001-8687-6588}\inst{\ref{inst:0040}}
\and D.~Hatzidimitriou\orcit{0000-0002-5415-0464}\inst{\ref{inst:0139}}
\and S.T.~Hodgkin\orcit{0000-0002-5470-3962}\inst{\ref{inst:0040}}
\and B.~Holl\orcit{0000-0001-6220-3266}\inst{\ref{inst:0041},\ref{inst:0095}}
\and S.~Jamal\orcit{0000-0002-3929-6668}\inst{\ref{inst:0062}}
\and G.~Jevardat de Fombelle\orcit{0000-0001-6166-8221}\inst{\ref{inst:0041}}
\and S.~Jordan\orcit{0000-0001-6316-6831}\inst{\ref{inst:0025}}
\and A.~Krone-Martins\orcit{0000-0002-2308-6623}\inst{\ref{inst:0146},\ref{inst:0147}}
\and A.C.~Lanzafame\orcit{0000-0002-2697-3607}\inst{\ref{inst:0148},\ref{inst:0149}}
\and A.~Lobel\orcit{0000-0001-5030-019X}\inst{\ref{inst:0076}}
\and W.~L\"{o}ffler\orcit{0009-0003-1319-5601}\inst{\ref{inst:0025}}
\and A.~Lorca\orcit{0000-0002-7985-250X}\inst{\ref{inst:0152}}
\and O.~Marchal\orcit{0000-0001-7461-8928}\inst{\ref{inst:0153}}
\and P.M.~Marrese\orcit{0000-0002-8162-3810}\inst{\ref{inst:0087},\ref{inst:0155}}
\and A.~Moitinho\orcit{0000-0003-0822-5995}\inst{\ref{inst:0156},\ref{inst:0157}}
\and P.~Montegriffo\orcit{0000-0001-5013-5948}\inst{\ref{inst:0121}}
\and K.~Muinonen\orcit{0000-0001-8058-2642}\inst{\ref{inst:0159},\ref{inst:0160}}
\and M.~Nu\~{n}ez Campos\inst{\ref{inst:0152}}
\and I.~Oreshina-Slezak\inst{\ref{inst:0001}}
\and P.~Osborne\orcit{0000-0003-4482-3538}\inst{\ref{inst:0040}}
\and E.~Pancino\orcit{0000-0003-0788-5879}\inst{\ref{inst:0051}}
\and T.~Pauwels\inst{\ref{inst:0076}}
\and M.~Riello\orcit{0000-0002-3134-0935}\inst{\ref{inst:0040}}
\and A.C.~Robin\orcit{0000-0001-8654-9499}\inst{\ref{inst:0167}}
\and T.~Roegiers\orcit{0000-0002-1231-4440}\inst{\ref{inst:0168}}
\and L.M.~Sarro\orcit{0000-0002-5622-5191}\inst{\ref{inst:0169}}
\and C.~Siopis\orcit{0000-0002-6267-2924}\inst{\ref{inst:0170},\ref{inst:0171}}
\and M.~Smith\inst{\ref{inst:0026}}
\and A.~Sozzetti\orcit{0000-0002-7504-365X}\inst{\ref{inst:0014}}
\and E.~Utrilla\inst{\ref{inst:0174}}
\and K.~Weingrill\orcit{0000-0002-8163-2493}\inst{\ref{inst:0175}}
\and H.~Zhao\orcit{0000-0003-2645-6869}\inst{\ref{inst:0176}}
\and U.~Abbas\orcit{0000-0002-5076-766X}\inst{\ref{inst:0014}}
\and P.~\'{A}brah\'{a}m\orcit{0000-0001-6015-646X}\inst{\ref{inst:0178},\ref{inst:0179}}
\and A.~Abreu Aramburu\orcit{0000-0003-3959-0856}\inst{\ref{inst:0180}}
\and S.~Ahmed\orcit{0000-0001-8304-5586}\inst{\ref{inst:0040}}
\and V.S.~Akhmetov\orcit{0000-0001-8824-9385}\inst{\ref{inst:0014},\ref{inst:0183},\ref{inst:0184}}
\and B.~Alessi\orcit{0000-0003-3900-0254}\inst{\ref{inst:0156}}
\and D.~Almeida\orcit{0009-0007-7230-1434}\inst{\ref{inst:0156},\ref{inst:0157},\ref{inst:0188}}
\and G.~Altavilla\orcit{0000-0002-9934-1352}\inst{\ref{inst:0087},\ref{inst:0155}}
\and M.A.~\'{A}lvarez\orcit{0000-0002-6786-2620}\inst{\ref{inst:0130},\ref{inst:0131}}
\and F.~Anders\orcit{0000-0003-4524-9363}\inst{\ref{inst:0042},\ref{inst:0048},\ref{inst:0043}}
\and E.~Anglada Varela\orcit{0000-0001-7563-0689}\inst{\ref{inst:0152}}
\and T.~Antoja\orcit{0000-0003-2595-5148}\inst{\ref{inst:0042},\ref{inst:0048},\ref{inst:0043}}
\and S.~Baig\orcit{0009-0004-8992-680X}\inst{\ref{inst:0200}}
\and D.~Baines\orcit{0000-0002-6923-3756}\inst{\ref{inst:0020}}
\and S.G.~Baker\orcit{0000-0002-6436-1257}\inst{\ref{inst:0026}}
\and L.~Balaguer-N\'{u}\~{n}ez\orcit{0000-0001-9789-7069}\inst{\ref{inst:0043},\ref{inst:0042},\ref{inst:0048}}
\and Z.~Balog\orcit{0000-0003-1748-2926}\inst{\ref{inst:0025}}
\and C.~Barache\inst{\ref{inst:0108}}
\and A.~Barbieri\orcit{0009-0004-8303-0076}\inst{\ref{inst:0208},\ref{inst:0028},\ref{inst:0041}}
\and M.A.~Barstow\orcit{0000-0002-7116-3259}\inst{\ref{inst:0008}}
\and S.~Bartolom\'{e}\orcit{0000-0002-6290-6030}\inst{\ref{inst:0077},\ref{inst:0042},\ref{inst:0043}}
\and D.~Bashi\orcit{0000-0002-9035-2645}\inst{\ref{inst:0215},\ref{inst:0216},\ref{inst:0040}}
\and J.-L.~Bassilana\inst{\ref{inst:0218}}
\and N.~Baudeau\orcit{0009-0002-9116-3296}\inst{\ref{inst:0219}}
\and U.~Becciani\orcit{0000-0002-4389-8688}\inst{\ref{inst:0148}}
\and M.~Bellazzini\orcit{0000-0001-8200-810X}\inst{\ref{inst:0121}}
\and W.~Beordo\orcit{0000-0002-5094-1306}\inst{\ref{inst:0014},\ref{inst:0223}}
\and M.~Bernet\orcit{0000-0001-7503-1010}\inst{\ref{inst:0042},\ref{inst:0048},\ref{inst:0043}}
\and C.~Bertolotto\inst{\ref{inst:0093}}
\and S.~Bertone\orcit{0000-0001-9885-8440}\inst{\ref{inst:0014},\ref{inst:0229}}
\and L.~Bianchi\orcit{0000-0002-7999-4372}\inst{\ref{inst:0230}}
\and A.~Binnenfeld\orcit{0000-0002-9319-3838}\inst{\ref{inst:0231}}
\and T.~Boch\orcit{0000-0001-5818-2781}\inst{\ref{inst:0153}}
\and C.~Boeche\inst{\ref{inst:0028}}
\and F.~Boix Duran\orcit{0009-0000-6092-1256}\inst{\ref{inst:0043},\ref{inst:0042},\ref{inst:0048}}
\and A.~Bombrun\inst{\ref{inst:0237}}
\and D.~Bossini\orcit{0000-0002-9480-8400}\inst{\ref{inst:0208},\ref{inst:0028}}
\and S.~Bouquillon\inst{\ref{inst:0108}}
\and A.~Bragaglia\orcit{0000-0002-0338-7883}\inst{\ref{inst:0121}}
\and J.~Braine\orcit{0000-0003-1740-1284}\inst{\ref{inst:0039}}
\and L.~Bramante\inst{\ref{inst:0093}}
\and E.~Breedt\orcit{0000-0001-6180-3438}\inst{\ref{inst:0040}}
\and N.~Brouillet\orcit{0000-0002-3274-7024}\inst{\ref{inst:0039}}
\and B.~Bucciarelli\orcit{0000-0002-5303-0268}\inst{\ref{inst:0014},\ref{inst:0223}}
\and A.G.~Butkevich\orcit{0000-0002-4098-3588}\inst{\ref{inst:0014}}
\and R.~Buzzi\orcit{0000-0001-9389-5701}\inst{\ref{inst:0014}}
\and I.~Caballero\orcit{0000-0001-7675-7956}\inst{\ref{inst:0250}}
\and D.~Cabezas\inst{\ref{inst:0120}}
\and E.~Caffau\orcit{0000-0001-6011-6134}\inst{\ref{inst:0022}}
\and R.~Cancelliere\orcit{0000-0002-9120-3799}\inst{\ref{inst:0253}}
\and T.~Cantat-Gaudin\orcit{0000-0001-8726-2588}\inst{\ref{inst:0062}}
\and C.~Cantero Mitjans\orcit{0000-0003-2073-782X}\inst{\ref{inst:0041}}
\and D.~Capilla Guilarte\inst{\ref{inst:0040}}
\and R.~Carballo\orcit{0000-0001-7412-2498}\inst{\ref{inst:0257}}
\and M.I.~Carnerero\orcit{0000-0001-5843-5515}\inst{\ref{inst:0014}}
\and L.~Casamiquela\orcit{0000-0001-5238-8674}\inst{\ref{inst:0022}}
\and A.R.~Casey\orcit{0000-0003-0174-0564}\inst{\ref{inst:0260},\ref{inst:0261}}
\and M.~Castellani\orcit{0000-0002-7650-7428}\inst{\ref{inst:0087}}
\and A.~Castro-Ginard\orcit{0000-0002-9419-3725}\inst{\ref{inst:0048},\ref{inst:0042},\ref{inst:0043}}
\and V.~Cesare\orcit{0000-0003-1119-4237}\inst{\ref{inst:0266}}
\and S.~Chamarthi\inst{\ref{inst:0040}}
\and P.~Charlot\orcit{0000-0002-9142-716X}\inst{\ref{inst:0039}}
\and C.~Chaudet\orcit{0000-0003-2535-0202}\inst{\ref{inst:0095}}
\and L.~Chemin\orcit{0000-0002-3834-7937}\inst{\ref{inst:0270},\ref{inst:0153}}
\and A.~Chiavassa\orcit{0000-0003-3891-7554}\inst{\ref{inst:0001}}
\and N.~Chornay\orcit{0000-0002-8767-3907}\inst{\ref{inst:0095}}
\and D.~Chosson\orcit{0009-0009-2092-5514}\inst{\ref{inst:0033},\ref{inst:0022}}
\and M.~Chritin\inst{\ref{inst:0041}}
\and W.J.~Cooper\orcit{0000-0003-3501-8967}\inst{\ref{inst:0200},\ref{inst:0014}}
\and T.~Cornez\inst{\ref{inst:0218}}
\and A.~Couanon\inst{\ref{inst:0218}}
\and S.~Cowell\inst{\ref{inst:0040}}
\and M.~Crosta\orcit{0000-0003-4369-3786}\inst{\ref{inst:0014},\ref{inst:0283}}
\and C.~Crowley\orcit{0000-0002-9391-9360}\inst{\ref{inst:0284}}
\and C.~Dafonte\orcit{0000-0003-4693-7555}\inst{\ref{inst:0130},\ref{inst:0131}}
\and M.~Dal Ponte\orcit{0000-0003-1056-2747}\inst{\ref{inst:0028}}
\and M.~David\orcit{0000-0002-4172-3112}\inst{\ref{inst:0288}}
\and R.~De March\orcit{0000-0003-0567-842X}\inst{\ref{inst:0093}}
\and J.~De Ridder\orcit{0000-0001-6726-2863}\inst{\ref{inst:0060}}
\and G.~De Somma\orcit{0000-0002-5819-3461}\inst{\ref{inst:0291},\ref{inst:0292}}
\and R.~de Souza\orcit{0009-0007-7669-0254}\inst{\ref{inst:0293}}
\and A.~de Torres\inst{\ref{inst:0284}}
\and E.F.~del Peloso\inst{\ref{inst:0025}}
\and M.~Delbo\orcit{0000-0002-8963-2404}\inst{\ref{inst:0001}}
\and A.~Delgado\inst{\ref{inst:0129}}
\and J.-B.~Delisle\orcit{0000-0001-5844-9888}\inst{\ref{inst:0041}}
\and L.~Denglos\inst{\ref{inst:0037}}
\and T.E.~Dharmawardena\orcit{0000-0002-9583-5216}\inst{\ref{inst:0062},\ref{inst:0261},\ref{inst:0260}}
\and F.~Di Giacomo\orcit{0000-0002-9180-1019}\inst{\ref{inst:0028}}
\and C.~Diener\inst{\ref{inst:0040},\ref{inst:0305}}
\and E.~Distefano\orcit{0000-0002-2448-2513}\inst{\ref{inst:0148}}
\and C.~Dolding\orcit{0009-0003-7199-6108}\inst{\ref{inst:0026}}
\and I.~Dolgakov\orcit{0009-0009-8144-3789}\inst{\ref{inst:0045}}
\and K.~Dsilva\orcit{0000-0002-1476-9772}\inst{\ref{inst:0170},\ref{inst:0171}}
\and K.~El-Badry\orcit{0000-0002-6871-1752}\inst{\ref{inst:0311},\ref{inst:0062}}
\and H.~Enke\orcit{0000-0002-2366-8316}\inst{\ref{inst:0175}}
\and J.J.~Escribano\inst{\ref{inst:0058}}
\and P.~Esquej\inst{\ref{inst:0129}}
\and M.~Fabrizio\orcit{0000-0001-5829-111X}\inst{\ref{inst:0087},\ref{inst:0155}}
\and S.~Faes\orcit{0009-0005-3013-7774}\inst{\ref{inst:0033}}
\and J.K.~Faherty\orcit{0000-0001-6251-0573}\inst{\ref{inst:0319}}
\and S.~Faigler\orcit{0000-0002-8368-5724}\inst{\ref{inst:0320}}
\and M.~Fatovi\'{c}\orcit{0000-0003-1911-4326}\inst{\ref{inst:0321},\ref{inst:0322},\ref{inst:0291}}
\and G.~Fedorets\orcit{0000-0002-8418-4809}\inst{\ref{inst:0324}}
\and A.~Fernandez Centeno\inst{\ref{inst:0120}}
\and J.~Fern\'{a}ndez-Hern\'{a}ndez\inst{\ref{inst:0129}}
\and P.~Fernique\orcit{0000-0002-3304-2923}\inst{\ref{inst:0153}}
\and A.~Fienga\orcit{0000-0002-4755-7637}\inst{\ref{inst:0328},\ref{inst:0329}}
\and F.~Figueras\orcit{0000-0002-3393-0007}\inst{\ref{inst:0042},\ref{inst:0048},\ref{inst:0043}}
\and L.~Filipello\orcit{0009-0004-1059-5316}\inst{\ref{inst:0014},\ref{inst:0223}}
\and C.~Fouron\inst{\ref{inst:0219}}
\and M.~Gai\orcit{0000-0001-9008-134X}\inst{\ref{inst:0014}}
\and N.~Gaillard\orcit{0009-0007-9914-4109}\inst{\ref{inst:0020},\ref{inst:0338}}
\and M.~Galinier\orcit{0000-0001-7920-0133}\inst{\ref{inst:0339}}
\and A.~Garcia-Serrano\orcit{0009-0001-7124-2766}\inst{\ref{inst:0043},\ref{inst:0042},\ref{inst:0048}}
\and A.~Garofalo\orcit{0000-0002-5907-0375}\inst{\ref{inst:0121}}
\and E.~Gerlach\orcit{0000-0002-9533-2168}\inst{\ref{inst:0045}}
\and R.~Geyer\orcit{0000-0001-6967-8707}\inst{\ref{inst:0045}}
\and P.~Giacobbe\orcit{0000-0001-7034-7024}\inst{\ref{inst:0014}}
\and G.~Gilmore\orcit{0000-0003-4632-0213}\inst{\ref{inst:0040},\ref{inst:0348}}
\and S.~Girona\orcit{0000-0002-1975-1918}\inst{\ref{inst:0349}}
\and G.~Giuffrida\orcit{0000-0002-8979-4614}\inst{\ref{inst:0087}}
\and A.~Gomboc\orcit{0000-0002-0908-914X}\inst{\ref{inst:0351}}
\and A.~Gomez\orcit{0000-0002-3796-3690}\inst{\ref{inst:0130}}
\and J.~Gonz\'{a}lez-N\'{u}\~{n}ez\orcit{0000-0001-5311-5555}\inst{\ref{inst:0120},\ref{inst:0354}}
\and E.~Gosset\inst{\ref{inst:0123}}
\and M.~Granvik\orcit{0000-0002-5624-1888}\inst{\ref{inst:0159},\ref{inst:0357}}
\and V.~Gregori Barrera\inst{\ref{inst:0043},\ref{inst:0042},\ref{inst:0048}}
\and B.~Grieger\orcit{0000-0002-9420-4295}\inst{\ref{inst:0152}}
\and R.~Guerra\orcit{0000-0002-9850-8982}\inst{\ref{inst:0020}}
\and R.~Guti\'{e}rrez-S\'{a}nchez\orcit{0009-0003-1500-4733}\inst{\ref{inst:0363}}
\and S.~Harnqvist\orcit{0000-0002-6315-5531}\inst{\ref{inst:0125}}
\and M.~Haywood\orcit{0000-0003-0434-0400}\inst{\ref{inst:0022}}
\and A.~Helmi\orcit{0000-0003-3937-7641}\inst{\ref{inst:0366}}
\and S.L.~Hidalgo\orcit{0000-0002-0002-9298}\inst{\ref{inst:0016},\ref{inst:0017}}
\and T.~Hilger\orcit{0000-0003-1646-0063}\inst{\ref{inst:0045}}
\and D.~Hobbs\orcit{0000-0002-2696-1366}\inst{\ref{inst:0006}}
\and C.~Hottier\orcit{0000-0002-3498-3944}\inst{\ref{inst:0033}}
\and H.E.~Huckle\inst{\ref{inst:0026}}
\and P.~Huijse\orcit{0000-0003-3541-1697}\inst{\ref{inst:0060},\ref{inst:0374}}
\and J.~Hurtado Moreno\inst{\ref{inst:0077},\ref{inst:0042},\ref{inst:0043}}
\and M.~Illingworth\inst{\ref{inst:0125}}
\and A.~Jorissen\orcit{0000-0002-1883-4578}\inst{\ref{inst:0170},\ref{inst:0171}}
\and J.~Juaristi Campillo\inst{\ref{inst:0025}}
\and T.~Juhasz\inst{\ref{inst:0178}}
\and Z.~Kaczmarek\orcit{0009-0007-4089-5012}\inst{\ref{inst:0025}}
\and I.N.~Kallimanis\orcit{0009-0003-9842-7087}\inst{\ref{inst:0028},\ref{inst:0208}}
\and G.~Kordopatis\orcit{0000-0002-9035-3920}\inst{\ref{inst:0001}}
\and A.J.~Korn\orcit{0000-0002-3881-6756}\inst{\ref{inst:0089}}
\and \'{A}.~K\'{o}sp\'{a}l\orcit{0000-0001-7157-6275}\inst{\ref{inst:0178}}
\and Z.~Kostrzewa-Rutkowska\inst{\ref{inst:0027},\ref{inst:0133}}
\and K.~Kruszy\'{n}ska\orcit{0000-0002-2729-5369}\inst{\ref{inst:0391},\ref{inst:0392}}
\and V.~Lainey\orcit{0000-0003-1618-4281}\inst{\ref{inst:0108}}
\and S.~Lambert\orcit{0000-0001-6759-5502}\inst{\ref{inst:0394}}
\and A.F.~Lanza\orcit{0000-0001-5928-7251}\inst{\ref{inst:0148}}
\and C. F. P.~Laporte\inst{\ref{inst:0022},\ref{inst:0397}}
\and A.~Latorre\inst{\ref{inst:0042}}
\and J.-F.~Le Campion\inst{\ref{inst:0039}}
\and Y.~Lebreton\orcit{0000-0002-4834-2144}\inst{\ref{inst:0022},\ref{inst:0401}}
\and T.~Lebzelter\orcit{0000-0002-0702-7551}\inst{\ref{inst:0179}}
\and S.~Leccia\orcit{0000-0001-5685-6930}\inst{\ref{inst:0291}}
\and N.~Leclerc\orcit{0009-0001-5569-6098}\inst{\ref{inst:0033},\ref{inst:0022}}
\and I.~Lecoeur-Taibi\orcit{0000-0003-0029-8575}\inst{\ref{inst:0095}}
\and G.~Lecoutre\inst{\ref{inst:0167}}
\and S.~Liao\orcit{0000-0002-9346-0211}\inst{\ref{inst:0408},\ref{inst:0014},\ref{inst:0410}}
\and L.~Liberato\orcit{0000-0003-3433-6269}\inst{\ref{inst:0001}}
\and E.~Licata\orcit{0000-0002-5203-0135}\inst{\ref{inst:0014}}
\and T.A.~Lister\orcit{0000-0002-3818-7769}\inst{\ref{inst:0391}}
\and Z.~Liu\orcit{0009-0004-6815-5794}\inst{\ref{inst:0108}}
\and J.~L\'{o}pez-Miralles\orcit{0000-0002-6187-2713}\inst{\ref{inst:0250}}
\and C.~Loup\inst{\ref{inst:0153}}
\and M.~Madar\'{a}sz\orcit{0009-0005-4037-5506}\inst{\ref{inst:0178},\ref{inst:0418}}
\and L.~Mahy\orcit{0000-0003-0688-7987}\inst{\ref{inst:0076}}
\and K.~Makan\orcit{0000-0003-3157-1191}\inst{\ref{inst:0175}}
\and H.~Manche\inst{\ref{inst:0108}}
\and R.~Manick\orcit{0000-0001-7633-7038}\inst{\ref{inst:0033}}
\and R.G.~Mann\orcit{0000-0002-0194-325X}\inst{\ref{inst:0125}}
\and M.~Manteiga\orcit{0000-0002-7711-5581}\inst{\ref{inst:0130},\ref{inst:0131}}
\and C.P.~Marcellino\orcit{0009-0004-1508-1218}\inst{\ref{inst:0148}}
\and J.M.~Marchant\orcit{0000-0002-3678-3145}\inst{\ref{inst:0427}}
\and M.~Marconi\orcit{0000-0002-1330-2927}\inst{\ref{inst:0291}}
\and D.~Mar\'{i}n Pina\orcit{0000-0001-6482-1842}\inst{\ref{inst:0042},\ref{inst:0043},\ref{inst:0431}}
\and S.~Marinoni\orcit{0000-0001-7990-6849}\inst{\ref{inst:0087},\ref{inst:0155}}
\and D.J.~Marshall\orcit{0000-0003-3956-3524}\inst{\ref{inst:0434}}
\and J.~Mart\'{i}n Lozano\orcit{0009-0001-2435-6680}\inst{\ref{inst:0120}}
\and L.~Martin Polo\inst{\ref{inst:0120}}
\and J.M.~Mart\'{i}n-Fleitas\orcit{0000-0002-8594-569X}\inst{\ref{inst:0152}}
\and G.~Marton\orcit{0000-0002-1326-1686}\inst{\ref{inst:0178}}
\and C.~Mas\inst{\ref{inst:0041}}
\and D.~Mascarenhas\orcit{0000-0003-1574-4304}\inst{\ref{inst:0218}}
\and A.~Masip\orcit{0000-0003-1419-0020}\inst{\ref{inst:0077},\ref{inst:0042},\ref{inst:0043}}
\and S.~Massalkhi\orcit{0000-0002-7387-9787}\inst{\ref{inst:0444}}
\and T.~Mazeh\orcit{0000-0002-3569-3391}\inst{\ref{inst:0320}}
\and J.~Meichsner\orcit{0000-0002-9900-7864}\inst{\ref{inst:0045}}
\and J.~Merc\orcit{0000-0001-6355-2468}\inst{\ref{inst:0447},\ref{inst:0016}}
\and S.~Messina\orcit{0000-0002-2851-2468}\inst{\ref{inst:0148}}
\and Sz.~M\'{e}sz\'{a}ros\orcit{0000-0001-8237-5209}\inst{\ref{inst:0178},\ref{inst:0451}}
\and N.R.~Millar\inst{\ref{inst:0040}}
\and A.~Mints\orcit{0000-0002-8440-1455}\inst{\ref{inst:0175}}
\and D.~Mohamed\inst{\ref{inst:0454}}
\and A.~Mohandasan\orcit{0000-0001-5182-0330}\inst{\ref{inst:0167}}
\and D.~Molina\orcit{0000-0003-4814-0275}\inst{\ref{inst:0048},\ref{inst:0042},\ref{inst:0043}}
\and R.~Molinaro\orcit{0000-0003-3055-6002}\inst{\ref{inst:0291}}
\and L.~Moln\'{a}r\orcit{0000-0002-8159-1599}\inst{\ref{inst:0178},\ref{inst:0461}}
\and G.~Monari\orcit{0000-0002-6863-0661}\inst{\ref{inst:0153}}
\and M.~Mongui\'{o}\orcit{0000-0002-4519-6700}\inst{\ref{inst:0042},\ref{inst:0464}}
\and A.~Montero\inst{\ref{inst:0120}}
\and L.~Monti\orcit{0000-0002-2087-0535}\inst{\ref{inst:0121}}
\and S.~Moreira\orcit{0009-0008-5421-9979}\inst{\ref{inst:0156},\ref{inst:0157}}
\and D.~Morris\orcit{0000-0002-1952-6251}\inst{\ref{inst:0125}}
\and N.~Mowlavi\orcit{0000-0003-1578-6993}\inst{\ref{inst:0041}}
\and R.~Mudimadugula\inst{\ref{inst:0175}}
\and T.~Muraveva\orcit{0000-0002-0969-1915}\inst{\ref{inst:0121}}
\and C.~Murphy\inst{\ref{inst:0020}}
\and I.~Musella\orcit{0000-0001-5909-6615}\inst{\ref{inst:0291}}
\and Z.~Nagy\orcit{0000-0002-3632-1194}\inst{\ref{inst:0178}}
\and B.~O'Brien\orcit{0009-0004-2026-9952}\inst{\ref{inst:0125}}
\and A.~Ogden\inst{\ref{inst:0040}}
\and J.~Oliveira\inst{\ref{inst:0250}}
\and C.~Ordenovic\inst{\ref{inst:0001}}
\and O.~Orenstein\orcit{0009-0008-5052-6226}\inst{\ref{inst:0320},\ref{inst:0481}}
\and I.~Ortiz de Landaluce\orcit{0000-0003-4899-1184}\inst{\ref{inst:0058}}
\and C.~Pagani\orcit{0000-0001-5477-4720}\inst{\ref{inst:0008}}
\and I.~Pagano\orcit{0000-0001-9573-4928}\inst{\ref{inst:0148}}
\and J.~Palacios Calatayud\inst{\ref{inst:0120}}
\and L.~Palaversa\orcit{0000-0003-3710-0331}\inst{\ref{inst:0322}}
\and L.~Pallas-Quintela\orcit{0000-0001-9296-3100}\inst{\ref{inst:0130},\ref{inst:0131}}
\and M.~Pawlak\orcit{0000-0002-5632-9433}\inst{\ref{inst:0006}}
\and S.~Payne-Wardenaar\inst{\ref{inst:0025}}
\and S.~Pearson\inst{\ref{inst:0027}}
\and A.~Penttil\"{a}\orcit{0000-0001-7403-1721}\inst{\ref{inst:0159}}
\and X.~P\'{e}rez-Couto\orcit{0000-0001-5797-252X}\inst{\ref{inst:0130},\ref{inst:0131}}
\and S.~Perina\orcit{0000-0001-6189-3883}\inst{\ref{inst:0014}}
\and J.~Phillips\inst{\ref{inst:0040}}
\and M.~Pinamonti\orcit{0000-0002-4445-1845}\inst{\ref{inst:0014}}
\and F.-X.~Pineau\orcit{0000-0002-2335-4499}\inst{\ref{inst:0153}}
\and E.~Plachy\orcit{0000-0002-5481-3352}\inst{\ref{inst:0178}}
\and G.~Plum\inst{\ref{inst:0500}}
\and A.~Polidoro\inst{\ref{inst:0218}}
\and D.~Pourbaix$^\dagger$\orcit{0000-0002-3020-1837}\inst{\ref{inst:0170},\ref{inst:0503}}
\and A.~Pr\v{s}a\orcit{0000-0002-1913-0281}\inst{\ref{inst:0504}}
\and L.~Pulone\orcit{0000-0002-5285-998X}\inst{\ref{inst:0087}}
\and M.~Rainer\orcit{0000-0002-8786-2572}\inst{\ref{inst:0506}}
\and C.M.~Raiteri\orcit{0000-0003-1784-2784}\inst{\ref{inst:0014}}
\and P.~Ramos\orcit{0000-0002-5080-7027}\inst{\ref{inst:0508},\ref{inst:0042},\ref{inst:0043}}
\and M.~Ramos-Lerate\orcit{0009-0005-4677-8031}\inst{\ref{inst:0058}}
\and M.~Ratajczak\orcit{0000-0002-3218-2684}\inst{\ref{inst:0392}}
\and P.~Re Fiorentin\orcit{0000-0002-4995-0475}\inst{\ref{inst:0014}}
\and C.~Reyl\'{e}\orcit{0000-0003-2258-2403}\inst{\ref{inst:0167}}
\and L.~Rimoldini\orcit{0000-0002-0306-585X}\inst{\ref{inst:0095}}
\and C.~Rios Diaz\inst{\ref{inst:0129}}
\and V.~Ripepi\orcit{0000-0003-1801-426X}\inst{\ref{inst:0291}}
\and A.~Riva\orcit{0000-0002-6928-8589}\inst{\ref{inst:0014}}
\and H.-W.~Rix\orcit{0000-0003-4996-9069}\inst{\ref{inst:0062}}
\and G.~Rixon\orcit{0000-0003-4399-6568}\inst{\ref{inst:0040}}
\and N.~Robichon\orcit{0000-0003-4545-7517}\inst{\ref{inst:0022}}
\and C.~Robin\inst{\ref{inst:0218}}
\and M.~Romero-G\'{o}mez\orcit{0000-0003-3936-1025}\inst{\ref{inst:0042},\ref{inst:0048},\ref{inst:0043}}
\and N.~Rowell\orcit{0000-0003-3809-1895}\inst{\ref{inst:0125}}
\and D.~Ruz Mieres\orcit{0000-0002-9455-157X}\inst{\ref{inst:0040}}
\and K.A.~Rybicki\orcit{0000-0002-9326-9329}\inst{\ref{inst:0392}}
\and G.~Sadowski\orcit{0000-0002-3411-1003}\inst{\ref{inst:0170},\ref{inst:0171}}
\and A.~S\'{a}ez N\'{u}\~{n}ez\orcit{0009-0001-6078-0868}\inst{\ref{inst:0043},\ref{inst:0042},\ref{inst:0048}}
\and A.~Sagrist\`{a} Sell\'{e}s\orcit{0000-0001-6191-2028}\inst{\ref{inst:0025}}
\and L.~Sairam\orcit{0000-0001-8102-3033}\inst{\ref{inst:0040}}
\and J.~Saiz Santos\inst{\ref{inst:0129}}
\and V.~Sanchez Gimenez\orcit{0000-0003-1797-3557}\inst{\ref{inst:0043},\ref{inst:0042},\ref{inst:0048}}
\and N.~Sanna\orcit{0000-0001-9275-9492}\inst{\ref{inst:0051}}
\and T.~Santana-Ros\orcit{0000-0002-0143-9440}\inst{\ref{inst:0541},\ref{inst:0042}}
\and M.~Sarasso\orcit{0000-0001-5121-0727}\inst{\ref{inst:0014}}
\and M.~Sch\"{o}lch\orcit{0009-0001-3227-2145}\inst{\ref{inst:0042},\ref{inst:0048},\ref{inst:0043}}
\and M.~Schultheis\orcit{0000-0002-6590-1657}\inst{\ref{inst:0001}}
\and E.~Sciacca\orcit{0000-0002-5574-2787}\inst{\ref{inst:0148}}
\and D.~S\'{e}gransan\orcit{0000-0003-2355-8034}\inst{\ref{inst:0041}}
\and M.~Semczuk\orcit{0000-0002-8191-8918}\inst{\ref{inst:0042},\ref{inst:0048},\ref{inst:0043}}
\and E.~Serpell\orcit{0009-0005-2537-1793}\inst{\ref{inst:0553}}
\and S.~Shahaf\orcit{0000-0001-9298-8068}\inst{\ref{inst:0554}}
\and A.~Siebert\orcit{0000-0001-8059-2840}\inst{\ref{inst:0153},\ref{inst:0556}}
\and L.~Siltala\orcit{0000-0002-6938-794X}\inst{\ref{inst:0159},\ref{inst:0558}}
\and E.~Slezak\inst{\ref{inst:0001}}
\and R.L.~Smart\orcit{0000-0002-4424-4766}\inst{\ref{inst:0014},\ref{inst:0200}}
\and O.N.~Snaith\orcit{0000-0003-1414-1296}\inst{\ref{inst:0500},\ref{inst:0563},\ref{inst:0564}}
\and E.~Solano\orcit{0000-0003-1885-5130}\inst{\ref{inst:0363}}
\and T.~Soler-Terricabras\orcit{0009-0004-1989-9754}\inst{\ref{inst:0042},\ref{inst:0048},\ref{inst:0043}}
\and F.~Solitro\inst{\ref{inst:0093}}
\and D.~Souami\orcit{0000-0003-4058-0815}\inst{\ref{inst:0022},\ref{inst:0571}}
\and E.~Spitoni\orcit{0000-0001-9715-5727}\inst{\ref{inst:0572}}
\and F.~Spoto\orcit{0000-0001-7319-5847}\inst{\ref{inst:0573}}
\and L.A.~Squillante\orcit{0009-0007-6460-9279}\inst{\ref{inst:0093}}
\and I.A.~Steele\orcit{0000-0001-8397-5759}\inst{\ref{inst:0427}}
\and H.~Steidelm\"{u}ller\inst{\ref{inst:0045}}
\and M.~Stuhlinger\inst{\ref{inst:0120}}
\and L.~Szabados\orcit{0000-0002-2046-4131}\inst{\ref{inst:0178}}
\and M.~Szil\'{a}gyi\orcit{0000-0002-3648-433X}\inst{\ref{inst:0178}}
\and F.~Taris\inst{\ref{inst:0108}}
\and M.B.~Taylor\orcit{0000-0002-4209-1479}\inst{\ref{inst:0581}}
\and R.~Teixeira\orcit{0000-0002-6806-6626}\inst{\ref{inst:0293}}
\and T.~Tepper-Garcia\orcit{0000-0002-1081-883X}\inst{\ref{inst:0009}}
\and L.~Tolomei\orcit{0000-0002-3541-3230}\inst{\ref{inst:0093}}
\and N.~Tonello\orcit{0000-0003-0550-1667}\inst{\ref{inst:0349}}
\and F.~Torra\orcit{0000-0002-8429-299X}\inst{\ref{inst:0129},\ref{inst:0042},\ref{inst:0043}}
\and G.~Torralba Elipe\orcit{0000-0001-8738-194X}\inst{\ref{inst:0130},\ref{inst:0590},\ref{inst:0131}}
\and M.~Trabucchi\orcit{0000-0002-1429-2388}\inst{\ref{inst:0208},\ref{inst:0028},\ref{inst:0041}}
\and E.~Trentin\orcit{0000-0002-3899-566X}\inst{\ref{inst:0291}}
\and M.~Tsantaki\orcit{0000-0002-0552-2313}\inst{\ref{inst:0051}}
\and C.~Turon\orcit{0000-0003-1236-5157}\inst{\ref{inst:0022}}
\and A.~Ulla\orcit{0000-0001-6424-5005}\inst{\ref{inst:0598},\ref{inst:0599}}
\and N.~Unger\orcit{0000-0003-3993-7127}\inst{\ref{inst:0041}}
\and M.~van Leeuwen\orcit{0000-0001-9698-2392}\inst{\ref{inst:0040}}
\and O.~Vanel\orcit{0000-0002-7898-0454}\inst{\ref{inst:0033},\ref{inst:0022}}
\and A.~Vecchiato\orcit{0000-0003-1399-5556}\inst{\ref{inst:0014}}
\and M.~Dirk\orcit{0009-0000-5181-7924}\inst{\ref{inst:0605},\ref{inst:0014}}
\and D.~Vicente\orcit{0000-0002-1584-1182}\inst{\ref{inst:0349}}
\and E.~Villar\orcit{0009-0004-9526-4224}\inst{\ref{inst:0133},\ref{inst:0042},\ref{inst:0043}}
\and S.~Voutsinas\inst{\ref{inst:0125}}
\and M.~Weiler\inst{\ref{inst:0043},\ref{inst:0042},\ref{inst:0048}}
\and M.~Wicker\orcit{0009-0006-7642-0943}\inst{\ref{inst:0392}}
\and \L{}.~Wyrzykowski\orcit{0000-0002-9658-6151}\inst{\ref{inst:0392},\ref{inst:0617}}
\and A.~Yoldas\inst{\ref{inst:0040}}
\and J.~Zorec\orcit{0000-0003-1257-6915}\inst{\ref{inst:0619}}
\and S.~Zucker\orcit{0000-0003-3173-3138}\inst{\ref{inst:0620},\ref{inst:0320}}
\and A.~\v{Z}upi\'{c}\orcit{0009-0002-0811-2931}\inst{\ref{inst:0130},\ref{inst:0131}}
}
\institute{
\and Universit\'{e} C\^{o}te d'Azur, Observatoire de la C\^{o}te d'Azur, CNRS, Laboratoire Lagrange, Bd de l'Observatoire, CS 34229, 06304 Nice Cedex 4, France\label{inst:0001}
\and Departamento de F\'{i}sica, Universidad T\'{e}cnica Federico Santa Mar\'{i}a, Vicu\~{n}a Mackenna 3939, San Joaqu\'{i}n, Santiago de Chile, Chile\label{inst:0003}
\and Institut f\"ur Astrophysik und Geophysik, Georg-August-Universit\"at G\"ottingen, Friedrich-Hund-Platz 1, 37077 G\"ottingen, Germany\label{inst:0004}
\and Department of Physics and Astronomy, Johns Hopkins University, Baltimore, MD 21218, USA\label{inst:0005}
\and Lund Observatory, Division of Astrophysics, Department of Physics, Lund University, Box 118, 22100 Lund, Sweden\label{inst:0006}
\and School of Physics and Astronomy, University of Leicester, University Road, Leicester LE1 7RH, United Kingdom\label{inst:0008}
\and Sydney Institute for Astronomy, School of Physics, University of Sydney, NSW 2006, Australia\label{inst:0009}
\and Centre d’Etudes et de Recherche de Grasse (CERGA), ACRI-ST, Avenue Nicolas Copernic, Grasse, 06130, Provence-Alpes-C\^{o}te-d’Azur, France\label{inst:0011}
\and School of Physics, University of New South Wales, Sydney, NSW 2052, Australia\label{inst:0012}
\and INAF - Osservatorio Astrofisico di Torino, via Osservatorio 20, 10025 Pino Torinese (TO), Italy\label{inst:0014}
\and IAC - Instituto de Astrofisica de Canarias, Via L\'{a}ctea s/n, 38200 La Laguna S.C., Tenerife, Spain\label{inst:0016}
\and Department of Astrophysics, University of La Laguna, Via L\'{a}ctea s/n, 38200 La Laguna S.C., Tenerife, Spain\label{inst:0017}
\and European Space Agency (ESA), European Space Astronomy Centre (ESAC), Camino bajo del Castillo, s/n, 28692 Villanueva de la Ca\~{n}ada, 28692 Madrid, Spain\label{inst:0020}
\and LIRA, Observatoire de Paris, Universit\'{e} PSL, Sorbonne Universit\'{e}, Universit\'{e} Paris Cit\'{e}, CY Cergy Paris Universit\'{e}, CNRS, 5 Place Jules Janssen, 92190 Meudon, France\label{inst:0022}
\and French-Chilean Laboratory for Astronomy, IRL 3386, CNRS and U. de Chile, Casilla 36-D, Santiago, Chile\label{inst:0023}
\and Astronomisches Rechen-Institut, Zentrum f\"{u}r Astronomie der Universit\"{a}t Heidelberg, M\"{o}nchhofstr. 12-14, 69120 Heidelberg, Germany\label{inst:0025}
\and Mullard Space Science Laboratory, University College London, Holmbury St Mary, Dorking, Surrey RH5 6NT, United Kingdom\label{inst:0026}
\and Leiden Observatory, Leiden University, Einsteinweg 55, 2333 CC Leiden, The Netherlands\label{inst:0027}
\and INAF - Osservatorio astronomico di Padova, Vicolo Osservatorio 5, 35122 Padova, Italy\label{inst:0028}
\and European Space Agency (ESA), European Space Research and Technology Centre (ESTEC), Keplerlaan 1, 2201AZ Noordwijk, The Netherlands\label{inst:0030}
\and Department of Theoretical Physics and Astrophysics, Faculty of Science, Masaryk University, Kotl\'{a}\v{r}sk\'{a} 2, 611 37 Brno, Czechia\label{inst:0031}
\and UNIDIA, Observatoire de Paris, Universit\'{e} PSL, CNRS, 5 Place Jules Janssen, 92190 Meudon, France\label{inst:0033}
\and Univ. Grenoble Alpes, CNRS, IPAG, 38000 Grenoble, France\label{inst:0035}
\and CNES Centre Spatial de Toulouse, 18 avenue Edouard Belin, 31401 Toulouse Cedex 9, France\label{inst:0037}
\and Laboratoire d'astrophysique de Bordeaux, Univ. Bordeaux, CNRS, B18N, all{\'e}e Geoffroy Saint-Hilaire, 33615 Pessac, France\label{inst:0039}
\and Institute of Astronomy, University of Cambridge, Madingley Road, Cambridge CB3 0HA, United Kingdom\label{inst:0040}
\and Department of Astronomy, University of Geneva, Chemin Pegasi 51, 1290 Versoix, Switzerland\label{inst:0041}
\and Institut de Ci\`{e}ncies del Cosmos (ICCUB), Universitat  de  Barcelona  (UB), Mart\'{i} i  Franqu\`{e}s  1, 08028 Barcelona, Spain\label{inst:0042}
\and Institut d'Estudis Espacials de Catalunya (IEEC), c. Esteve Terradas 1, 08860 Castelldefels (Barcelona), Spain\label{inst:0043}
\and Institut d'Estudis Catalans (IEC), c. del Carme 47, 08001 Barcelona, Spain\label{inst:0044}
\and Lohrmann Observatory, Technische Universit\"{a}t Dresden, Mommsenstra{\ss}e 13, 01062 Dresden, Germany\label{inst:0045}
\and Departament de F\'{i}sica Qu\`{a}ntica i Astrof\'{i}sica (FQA), Universitat de Barcelona (UB), c. Mart\'{i} i Franqu\`{e}s 1, 08028 Barcelona, Spain\label{inst:0048}
\and INAF - Osservatorio Astrofisico di Arcetri, Largo Enrico Fermi 5, 50125 Firenze, Italy\label{inst:0051}
\and Nicolaus Copernicus Astronomical Center, Polish Academy of Sciences, ul. Bartycka 18, 00-716 Warsaw, Poland\label{inst:0054}
\and Telespazio UK S.L. for European Space Agency (ESA), European Space Astronomy Centre (ESAC), Camino bajo del Castillo, s/n, 28692 Villanueva de la Ca\~{n}ada, 28692 Madrid, Spain\label{inst:0058}
\and Institute of Astronomy, KU Leuven, Celestijnenlaan 200D, 3001 Leuven, Belgium\label{inst:0060}
\and Department of Astrophysics/IMAPP, Radboud University, P.O.Box 9010, 6500 GL Nijmegen, The Netherlands\label{inst:0061}
\and Max Planck Institute for Astronomy, K\"{o}nigstuhl 17, 69117 Heidelberg, Germany\label{inst:0062}
\and European Space Agency (ESA, retired), European Space Research and Technology Centre (ESTEC), Keplerlaan 1, 2201AZ Noordwijk, The Netherlands\label{inst:0067}
\and Deutsches Zentrum f\"{u}r Astrophysik, Postplatz 1, 02826 G\"{o}rlitz, Germany\label{inst:0074}
\and Royal Observatory of Belgium, Ringlaan 3, 1180 Brussels, Belgium\label{inst:0076}
\and DAPCOM Data Services, Vilabella, 5-7, 08500 Vic, Barcelona, Spain\label{inst:0077}
\and INAF - Osservatorio Astronomico di Roma, Via Frascati 33, 00078 Monte Porzio Catone (Roma), Italy\label{inst:0087}
\and Observational Astrophysics, Division of Astronomy and Space Physics, Department of Physics and Astronomy, Uppsala University, Box 524, 751 20 Uppsala, Sweden\label{inst:0089}
\and ALTEC S.p.a, Corso Marche, 79,10146 Torino, Italy\label{inst:0093}
\and Sednai S\`{a}rl, Geneva, Switzerland\label{inst:0094}
\and Department of Astronomy, University of Geneva, Chemin d'Ecogia 16, 1290 Versoix, Switzerland\label{inst:0095}
\and Gaia DPAC Project Office, ESAC, Camino bajo del Castillo, s/n, Urbanizaci\'{o}n Villafranca del Castillo, Villanueva de la Ca\~{n}ada, 28692 Madrid, Spain\label{inst:0101}
\and LTE, Observatoire de Paris, Universit\'{e} PSL, Sorbonne Universit\'{e}, Universit\'{e} de Lille, LNE, CNRS, 61 avenue de l'Observatoire, Paris, 75014, France\label{inst:0108}
\and Serco Gesti\'{o}n de Negocios for European Space Agency (ESA), European Space Astronomy Centre (ESAC), Camino bajo del Castillo, s/n, 28692 Villanueva de la Ca\~{n}ada, 28692 Madrid, Spain\label{inst:0120}
\and INAF - Osservatorio di Astrofisica e Scienza dello Spazio di Bologna, via Piero Gobetti 93/3, 40129 Bologna, Italy\label{inst:0121}
\and CRAAG - Centre de Recherche en Astronomie, Astrophysique et G\'{e}ophysique, Route de l'Observatoire Bp 63 Bouzareah 16340 Algiers, Algeria\label{inst:0122}
\and Institut d'Astrophysique et de G\'{e}ophysique, Universit\'{e} de Li\`{e}ge, 19c, All\'{e}e du 6 Ao\^{u}t, B-4000 Li\`{e}ge, Belgium\label{inst:0123}
\and Research Center in Applied Mathematics, CRMA. Sidi Abdellah Scientific and Technological Hub, Algeria\label{inst:0124}
\and Institute for Astronomy, University of Edinburgh, Royal Observatory, Blackford Hill, Edinburgh EH9 3HJ, United Kingdom\label{inst:0125}
\and Starion for European Space Agency (ESA), European Space Astronomy Centre (ESAC), Camino bajo del Castillo, s/n, 28692 Villanueva de la Ca\~{n}ada, 28692 Madrid, Spain\label{inst:0129}
\and Universidade da Coru\~{n}a (UDC), Department of Computer Science and Information Technologies, Campus de Elvi\~{n}a s/n, 15071, A Coru\~{n}a, Galicia, Spain\label{inst:0130}
\and CIGUS CITIC, Centre for Information and Communications Technologies Research, Universidade da Coru\~{n}a, Campus de Elvi\~{n}a s/n, 15071 A Coru\~{n}a, Galicia, Spain\label{inst:0131}
\and ATG Europe for European Space Agency (ESA), European Space Astronomy Centre (ESAC), Camino bajo del Castillo, s/n, 28692 Villanueva de la Ca\~{n}ada, 28692 Madrid, Spain\label{inst:0133}
\and Department of Physics, Section of Astrophysics, Astronomy and Mechanics, National and Kapodistrian University of Athens, University Campus Zografos, GR 15784, Athens, Greece\label{inst:0139}
\and Donald Bren School of Information and Computer Sciences, University of California, Irvine, CA 92697, USA\label{inst:0146}
\and Instituto de Astrof\'{i}sica e Ci\^{e}ncias do Espa\c{c}o, Faculdade de Ci\^{e}ncias, Universidade de Lisboa, Campo Grande, 1749-016 Lisboa, Portugal\label{inst:0147}
\and INAF - Osservatorio Astrofisico di Catania, via S. Sofia 78, 95123 Catania, Italy\label{inst:0148}
\and Dipartimento di Fisica e Astronomia "Ettore Majorana", Universit\`{a} di Catania, Via S. Sofia 64, 95123 Catania, Italy\label{inst:0149}
\and Aurora Technology for European Space Agency (ESA), European Space Astronomy Centre (ESAC), Camino bajo del Castillo, s/n, 28692 Villanueva de la Ca\~{n}ada, 28692 Madrid, Spain\label{inst:0152}
\and Universit\'{e} de Strasbourg, CNRS, Observatoire astronomique de Strasbourg, UMR 7550,  11 rue de l'Universit\'{e}, 67000 Strasbourg, France\label{inst:0153}
\and Space Science Data Center - ASI, Via del Politecnico SNC, 00133 Roma, Italy\label{inst:0155}
\and Universidade de Lisboa - Faculdade de Ci\^{e}ncias, Campo Grande, 1749-016 Lisboa, Portugal\label{inst:0156}
\and LIP, Laboratory for Instrumentation and Experimental Particle Physics, Av. Prof. Gama Pinto 2, Lisbon 1649-003, Portugal\label{inst:0157}
\and Department of Physics, University of Helsinki, P.O. Box 64, 00014 Helsinki, Finland\label{inst:0159}
\and Finnish Geospatial Research Institute FGI, Vuorimiehentie 5, 02150 Espoo, Finland\label{inst:0160}
\and Universit\'{e} Marie et Louis Pasteur, CNRS, Observatoire des Sciences de l’Univers THETA Franche-Comt\'{e} Bourgogne, Institut UTINAM, Observatoire de Besan\c{c}on, BP~1615, 25010 Besan\c{c}on Cedex, France\label{inst:0167}
\and HE Space Operations BV for European Space Agency (ESA), European Space Research and Technology Centre (ESTEC), Keplerlaan 1, 2201AZ Noordwijk, The Netherlands\label{inst:0168}
\and Dpto. de Inteligencia Artificial, UNED, c/ Juan del Rosal 16, 28040 Madrid, Spain\label{inst:0169}
\and Institut d'Astronomie et d'Astrophysique, Universit\'{e} Libre de Bruxelles CP 226, Avenue Franklin Roosevelt 50, 1050 Brussels, Belgium\label{inst:0170}
\and Brussels Laboratory of the Universe (BLU-ULB), Universit\'{e} libre de Bruxelles, Brussels, Belgium\label{inst:0171}
\and Aurora Technology for European Space Agency (ESA), European Space Astronomy Centre (ESAC), Camino bajo del Castillo, s/n, 28692 Villanueva de la Ca\~{n}ada, 28692 Madrid, Spain\label{inst:0174}
\and Leibniz Institute for Astrophysics Potsdam (AIP), An der Sternwarte 16, 14482 Potsdam, Germany\label{inst:0175}
\and Institute of Astronomy and Physics, Inner Mongolia University, Hohhot 010021, People's Republic of China\label{inst:0176}
\and Konkoly Observatory, HUN-REN Research Centre for Astronomy and Earth Sciences, MTA Centre of Excellence, H-1121, Konkoly Thege Mikl\'os \'ut 15-17, Budapest, Hungary\label{inst:0178}
\and University of Vienna, Department of Astrophysics, T\"{u}rkenschanzstra{\ss}e 17, A1180 Vienna, Austria\label{inst:0179}
\and Universidad Complutense de Madrid, Av. Complutense, s/n, Moncloa - Aravaca, 28040 Madrid, Spain\label{inst:0180}
\and Main Astronomical Observatory, National  Academy of Sciences of Ukraine, 27 Akademika Zabolotnoho St, 03143 Kyiv, Ukraine\label{inst:0183}
\and Institute of Astronomy, V.N.Karazin Kharkiv National University, Svobody sq. 4, 61022, Kharkiv, Ukraine\label{inst:0184}
\and CENTRA - Centro de Astrof\'{i}sica e Gravita\c{c}\~{a}o, IST, Universidade de Lisboa, 1049-001 Lisboa, Portugal\label{inst:0188}
\and Centre for Astrophysics Research, University of Hertfordshire, College Lane, AL10 9AB, Hatfield, United Kingdom\label{inst:0200}
\and Department of Physics and Astronomy G. Galilei, University of Padova, Vicolo dell'Osservatorio 3, 35122, Padova, Italy\label{inst:0208}
\and Astrophysics Group, Cavendish Laboratory, University of Cambridge, JJ Thomson Avenue, Cambridge CB3 0HE, United Kingdom\label{inst:0215}
\and Department of Physics, Bar-Ilan University, Ramat Gan 5290002, Israel\label{inst:0216}
\and Thales Services for CNES Centre Spatial de Toulouse, 18 avenue Edouard Belin, 31401 Toulouse Cedex 9, France\label{inst:0218}
\and Telespazio for CNES Centre Spatial de Toulouse, 18 avenue Edouard Belin, 31401 Toulouse Cedex 9, France\label{inst:0219}
\and University of Turin, Department of Physics, Via Pietro Giuria 1, 10125 Torino, Italy\label{inst:0223}
\and University of Maryland, College Park, MD, USA\label{inst:0229}
\and EURIX S.r.l., Corso Vittorio Emanuele II 61, 10128, Torino, Italy\label{inst:0230}
\and Institute of Physics, Ecole Polytechnique F\'ed\'erale de Lausanne (EPFL), Observatoire de Sauverny, 1290 Versoix, Switzerland\label{inst:0231}
\and bombrunbecker GmbH, Bergstr. 6, 69120 Heidelberg, Germany\label{inst:0237}
\and SSC Space for European Space Agency (ESA), European Space Astronomy Centre (ESAC), Camino bajo del Castillo, s/n, 28692 Villanueva de la Ca\~{n}ada, 28692 Madrid, Spain\label{inst:0250}
\and University of Turin, Department of Computer Sciences, Corso Svizzera 185, 10149 Torino, Italy\label{inst:0253}
\and Dpto. de Matem\'{a}tica Aplicada y Ciencias de la Computaci\'{o}n, Univ. de Cantabria, ETS Ingenieros de Caminos, Canales y Puertos, Avda. de los Castros s/n, 39005 Santander, Spain\label{inst:0257}
\and Monash University, 10 College Walk, Monash University, Clayton, VIC 3800, Australia\label{inst:0260}
\and Center for Computational Astrophysics, Flatiron Institute, 162 Fifth Ave, New York, NY 10010, USA\label{inst:0261}
\and IRA, Medicina Radio Astronomical Station, INAF, Via Fiorentina 3513, 40059, Medicina (BO), Italy\label{inst:0266}
\and Universidad Andres Bello, Facultad de Ciencias Exactas, Departamento de Ciencias F\'{\i}sicas - Instituto de Astrof\'{\i}sica, Fernandez Concha 700, Las Condes, Santiago, Chile\label{inst:0270}
\and University of Turin, Mathematical Department "G.Peano", Via Carlo Alberto 10, 10123 Torino, Italy\label{inst:0283}
\and HE Space Operations BV for European Space Agency (ESA), European Space Astronomy Centre (ESAC), Camino bajo del Castillo, s/n, 28692 Villanueva de la Ca\~{n}ada, 28692 Madrid, Spain\label{inst:0284}
\and University of Antwerp, Onderzoeksgroep Toegepaste Wiskunde, Middelheimlaan 1, 2020 Antwerp, Belgium\label{inst:0288}
\and INAF - Osservatorio Astronomico di Capodimonte, Via Moiariello 16, 80131, Napoli, Italy\label{inst:0291}
\and Istituto Nazionale di Fisica Nucleare (INFN) -- Sezione di Napoli, Complesso Universitario di Monte Sant'Angelo, Edificio G, Via Cinthia, 80126 Napoli, Italy\label{inst:0292}
\and Instituto de Astronomia, Geof\`{i}sica e Ci\^{e}ncias Atmosf\'{e}ricas, Universidade de S\~{a}o Paulo, Rua do Mat\~{a}o, 1226, Cidade Universitaria, 05508-900 S\~{a}o Paulo, SP, Brazil\label{inst:0293}
\and State Secretariat for Education, Research and Innovation (SERI), Switzerland\label{inst:0305}
\and Department of Astronomy, California Institute of Technology, 1200 E. California Blvd., Pasadena, CA 91125, USA\label{inst:0311}
\and Department of Astrophysics, American Museum of Natural History, New York, NY, USA\label{inst:0319}
\and School of Physics and Astronomy, Tel Aviv University, Tel Aviv 6997801, Israel\label{inst:0320}
\and Dipartimento di Fisica "Ettore Pancini'', Universit\`{a} di Napoli Federico II, Via Cintia 80126, Naples, Italy\label{inst:0321}
\and Ru{\dj}er Bo\v{s}kovi\'{c} Institute, Bijeni\v{c}ka cesta 54, 10000 Zagreb, Croatia\label{inst:0322}
\and Finnish Centre for Astronomy with ESO, University of Turku, FI-20014 Turku, Finland\label{inst:0324}
\and Universit\'{e} C\^{o}te d'Azur, Observatoire de la C\^{o}te d'Azur, CNRS, Laboratoire G\'{e}oazur, Bd de l'Observatoire, CS 34229, 06304 Nice Cedex 4, France\label{inst:0328}
\and IMCCE, Observatoire de Paris, Universit\'{e} PSL, CNRS, Sorbonne Universit{\'e}, Univ. Lille, 77 av. Denfert-Rochereau, 75014 Paris, France\label{inst:0329}
\and Forest, Nature and Landscape Unit, KU Leuven, Celestijnenlaan 200E, 3001 Leuven-Heverlee, Belgium\label{inst:0338}
\and Istituto di Astrofisica e Planetologia Spaziali, Istituto Nazionale di Astrofisica, via del Fosso del Cavaliere, 100, Rome, Italy\label{inst:0339}
\and Institute of Astrophysics, FORTH, Crete, Greece\label{inst:0348}
\and Barcelona Supercomputing Center (BSC), Pla\c{c}a Eusebi G\"{u}ell 1-3, 08034-Barcelona, Spain\label{inst:0349}
\and Center for Astrophysics and Cosmology, University of Nova Gorica, Vipavska 13, 5000 Nova Gorica, Slovenia\label{inst:0351}
\and Escola de Enxe\~{n}ar\'{i}a de Telecomunicaci\'{o}n, Universidade de Vigo, Campus Lagoas-Marcosende, 36310 Vigo, Galicia, Spain\label{inst:0354}
\and Asteroid Engineering Laboratory, Lule\aa{} University of Technology, Box 848, 981 28 Kiruna, Sweden\label{inst:0357}
\and Departamento de Astrof\'{i}sica, Centro de Astrobiolog\'{i}a (CSIC-INTA), ESA-ESAC. Camino Bajo del Castillo s/n. 28692 Villanueva de la Ca\~{n}ada, Madrid, Spain\label{inst:0363}
\and Kapteyn Astronomical Institute, University of Groningen, Landleven 12, 9747 AD Groningen, The Netherlands\label{inst:0366}
\and Millennium Institute of Astrophysics, Nuncio Monse\~{n}or Sotero Sanz 100, Of. 104, Providencia, Santiago, Chile\label{inst:0374}
\and Las Cumbres Observatory, 6740 Cortona Drive Suite 102, Goleta, CA 93117, USA\label{inst:0391}
\and Astronomical Observatory, University of Warsaw, Al. Ujazdowskie 4, 00-478 Warszawa, Poland\label{inst:0392}
\and SYRTE, Observatoire de Paris, Universit\'{e} PSL, CNRS, Sorbonne Universit\'{e}, LNE, 61 avenue de l'Observatoire 75014 Paris, France\label{inst:0394}
\and Kavli IPMU (WPI), UTIAS, The University of Tokyo, Kashiwa, Chiba 277-8583, Japan\label{inst:0397}
\and Universit\'{e} Rennes, CNRS, IPR (Institut de Physique de Rennes) - UMR 6251, 35000 Rennes, France\label{inst:0401}
\and Shanghai Astronomical Observatory, Chinese Academy of Sciences, 80 Nandan Road, Shanghai 200030, People's Republic of China\label{inst:0408}
\and University of Chinese Academy of Sciences, No.19(A) Yuquan Road, Shijingshan District, Beijing 100049, People's Republic of China\label{inst:0410}
\and Department of Experimental Physics, Institute of Physics, University of Szeged, D\'{o}m t\'{e}r 9, 6720 Szeged, Hungary\label{inst:0418}
\and Astrophysics Research Institute, Liverpool John Moores University, 146 Brownlow Hill, Liverpool L3 5RF, United Kingdom\label{inst:0427}
\and Institut f\"{u}r Theoretische Astrophysik, Zentrum f\"{u}r Astronomie der Universit\"{a}t Heidelberg, M\"{o}nchhofstr. 12-14, 69120 Heidelberg, Germany\label{inst:0431}
\and Institut de Recherche en Astrophysique et Plan\'{e}tologie (IRAP), CNRS, CNES, Universit\'{e} de Toulouse, France\label{inst:0434}
\and Quasar Science Resources, S.L. for European Space Agency (ESA), European Space Astronomy Centre (ESAC), Camino bajo del Castillo, s/n, 28692 Villanueva de la Ca\~{n}ada, 28692 Madrid, Spain\label{inst:0444}
\and Astronomical Institute, Faculty of Mathematics and Physics, Charles University, V Hole\v{s}ovi\v{c}k{\'a}ch 2, 180 00 Prague, Czech Republic\label{inst:0447}
\and ELTE E\"{o}tv\"{o}s Lor\'and University, Gothard Astrophysical Observatory, 9700, Szombathely, Szent Imre H. st. 112, Hungary\label{inst:0451}
\and SII for CNES Centre Spatial de Toulouse, 18 avenue Edouard Belin, 31401 Toulouse Cedex 9, France\label{inst:0454}
\and Institute of Physics and Astronomy, ELTE E\"{o}tv\"{o}s Lor\'and University, H-1117, P\'azm\'any P\'eter s\'et\'any 1A, Budapest, Hungary\label{inst:0461}
\and Dribia Data Research S.L., Pg. de Gr\`acia, 55, 3r 4a, 08007 Barcelona\label{inst:0464}
\and Department of Computer Science and Applied Mathematics, Weizmann Institute of Science, Rehovot 7610001, Israel\label{inst:0481}
\and GEPI, Observatoire de Paris, Universit\'{e} PSL, CNRS, 5 Place Jules Janssen, 92190 Meudon, France\label{inst:0500}
\and F.R.S.-FNRS, Rue d'Egmont 5, 1000 Brussels, Belgium\label{inst:0503}
\and Villanova University, Department of Astrophysics and Planetary Science, 800 E Lancaster Avenue, Villanova PA 19085, USA\label{inst:0504}
\and INAF - Osservatorio Astronomico di Brera, via E. Bianchi, 46, 23807 Merate (LC), Italy\label{inst:0506}
\and National Astronomical Observatory of Japan, 2-21-1 Osawa, Mitaka, Tokyo 181-8588, Japan\label{inst:0508}
\and Departamento de F\'{\i}sica, Ingenier\'{\i}a de Sistemas y Teor\'{\i}a de la Se\~{n}al, Universidad de Alicante, Carr. San Vicente del Raspeig, s/n, 03690 San Vicente del Raspeig, Alicante, Spain\label{inst:0541}
\and Telespazio Germany for European Space Agency (ESA), European Space Operations Centre (ESOC), Robert-Bosch Strasse 5, 64293 Darmstadt, Germany\label{inst:0553}
\and Department of Particle Physics and Astrophysics, Weizmann Institute of Science, Rehovot 7610001, Israel\label{inst:0554}
\and Centre de Donn\'{e}es Astronomique de Strasbourg, Strasbourg, France\label{inst:0556}
\and Department of Systems Innovation, University of Tokyo, Tokyo, 113-8656, Japan\label{inst:0558}
\and Research Software Engineering, Newcastle University, Newcastle upon Tyne,  NE4 5TG, England, United Kingdom\label{inst:0563}
\and Astrophysics Group, Department of Physics and Astronomy, University of Exeter, Exeter EX4 4QL, United Kingdom\label{inst:0564}
\and naXys, Department of Mathematics, University of Namur, Rue de Bruxelles 61, 5000 Namur, Belgium\label{inst:0571}
\and INAF - Osservatorio Astronomico di Trieste, via G.B. Tiepolo 11, 34143, Trieste, Italy\label{inst:0572}
\and Harvard-Smithsonian Center for Astrophysics, 60 Garden St., MS 15, Cambridge, MA 02138, USA\label{inst:0573}
\and H H Wills Physics Laboratory, University of Bristol, Tyndall Avenue, Bristol BS8 1TL, United Kingdom\label{inst:0581}
\and Escuela Superior de Ingenier\'{i}a y Tecnolog\'{i}a - Universidad Internacional de la Rioja, Spain\label{inst:0590}
\and Applied Physics Department, Universidade de Vigo, 36310 Vigo, Spain\label{inst:0598}
\and Centro de Investigaci\~{o}n Mari\~{n}a, Universidade de Vigo, CIM/GEOMA, 36310 Vigo, Galicia, Spain\label{inst:0599}
\and University of Hertfordshire, Hertfordshire, United Kingdom\label{inst:0605}
\and Astrophysics Division, National Centre for Nuclear Research, Pasteura 7, 02-093, Warsaw, Poland\label{inst:0617}
\and Sorbonne Universit\'{e}, CNRS, UMR7095, Institut d'Astrophysique de Paris, 98bis bd. Arago, 75014 Paris, France\label{inst:0619}
\and Department of Earth and Planetary Sciences, Tel Aviv University, Tel Aviv 6997801, Israel\label{inst:0620}
}
\vfill
   
   \date{Received ; accepted }

 
  \abstract
   {The astrometry of {\it Gaia}'s fourth Data Release (GDR4) represents a major improvement, enabling a direct measurement of the parallax and the determination of the geometry of the Large Magellanic Cloud (LMC), a cornerstone of the distance scale.}
   {We assess the quality of GDR4 astrometry for $\sim$6 million LMC stars, aiming to measure its average parallax, reveal its 3D structure, and quantify how the 3D distribution of stars varies among stellar populations.}
   {We determine precise, internally consistent average parallaxes using stars with large numbers of visibility periods ($> 42$), thus averaging over scan-angle systematics. We construct parallax maps for the full sample and separately for young and old populations, and compare the resulting 3D geometry with that inferred from a kinematic model, detached eclipsing binaries (DEBs), classical Cepheids, and long-period variables (LPVs).}
   {We find three parallax regimes, corresponding to the external leading disc, a compression region of steep parallax gradient, and the internal and trailing regions. The smoothed all-population map resolves the off-centred stellar bar and the inclined disc, yielding inclinations in the range $i\sim 39 - 44^{\circ}$ and orientations $\theta\sim 139 - 157^{\circ}$, depending on the fitted radius. The \Gaia parallax map agrees closely with literature distances of $20$ DEBs, with a median offset of $\varpi_{\mathrm{map}} - \varpi_{\mathrm{DEBs}} = +0.95\,\mu\mathrm{as}$ (root-mean-square difference, RMS$= 1.53\,\mu$as). The parallax of the kinematic-centre from the model fit to GDR4 data is 21.06 $\pm$ 1.01 $\mu$as. Comparisons with photometric-distance maps yield RMS differences of $0.69\,\mu$as (all-population vs. LPVs) and $0.53\,\mu$as (young-population vs. Cepheids).}
   {Although designed and built to measure Milky Way parallaxes, GDR4 measures extragalactic parallaxes across different LMC regions with $\sim1\,\mu$as uncertainty, using only the 5.5-year nominal mission data. These measurements clearly delineate the LMC bar, reveal larger parallaxes in the northern-arm region, and suggest a warped disc geometry. They also show that either a single parallax or a simple inclined plane do not adequately represent the LMC as a whole. This direct extragalactic cartography, at the microarcsecond level, opens new pathways for exploring our Local Group environment.}

   \keywords{Galaxies: Magellanic Clouds - catalogs - astrometry - parallaxes - proper motions}

   \maketitle
    
\section{Introduction}

The distance to the Large Magellanic Cloud (LMC) is a cornerstone of the extragalactic distance scale \citep[e.g.][]{H0DN}. The most commonly adopted distance is based on 20 late-type detached eclipsing binary (DEB) systems, being 49.59 $\pm$ 0.09 (statistical) $\pm$ 0.54 (systematic) kpc \citep{2019Natur.567..200P}. Independent verifications of the geometric DEB distance are crucial. Recent LMC distance estimates using the tip of the red giant branch (TRGB) method \citep{CruzReyes2026} and RR Lyrae stars \citep{2023ApJ...944...88L,Muraveva2025,Lengen2026b}, both anchored to \Gaia parallaxes and based on \Gaia photometry, are consistent with the DEB distance within the quoted uncertainties. However, until now, a direct trigonometric parallax measurement of the LMC had remained out of reach, as the typical parallax uncertainties for individual LMC sources were comparable to the expected parallax signal \citep{2021A&A...649A...7G,2021A&A...649A...4L,2021A&A...649A...2L}.

The LMC's importance for the distance scale derives from its richness in standard candles of various types, which are observed at a very similar distance, readily revealing the famous Leavitt law \citep[period-luminosity relations, cf.][]{Leavitt1908,Leavitt1912}. Paired with an accurate geometric distance, the absolute brightnesses of standard candles are calibrated and, in turn, used to measure distances to more distant objects and/or the Hubble constant. Geometric corrections that account for the line-of-sight distribution of the DEBs are typically applied to reduce dispersion \citep[e.g.][]{2021ApJ...908L...6R, Breuval2022}. However, the 20 DEBs sparsely sample a relatively small part of the LMC's area, requiring extrapolation when applied to areas not sampled or to different stellar populations. 

There is substantial literature discussing the line-of-sight geometry of the LMC. Previous maps have relied primarily on relative distances inferred from the period--luminosity relations of variable stars \citep[e.g.][]{2017AcA....67....1J,Ripepi22}, from the brightness of red clump stars \citep[e.g.][]{2026ApJ..1003....9O}, or from stellar kinematics \citep[e.g.][]{jimenez-arranz25a}. While photometric methods can provide precise relative distances, they depend on assumptions about extinction and stellar population properties. Kinematic methods, on the other hand, rely on assumptions about the dynamical state of the LMC, such as its velocity field and disc geometry.

The LMC is a key laboratory for stellar astrophysics and the study of stellar populations. Its proximity allows its stellar populations to be resolved across different regions of the galaxy, including the tilted and (likely) non-rotating bar \citep[e.g.][]{jimenez-arranz24a,rathore25,jimenez-arranz25b}, spiral arms \citep[e.g.][]{2021A&A...649A...7G,jimenez-arranz23a}, and warped outer disc \citep[e.g.][]{choi18,jimenez-arranz25a,2026ApJ..1003....9O}. However, the LMC is complex: its structure varies with position and with the age of the population used to trace it \citep[e.g.][]{2019MNRAS.490.1076E,2021A&A...649A...7G,2025A&A...703L...1A}. Classical Cepheids \citep[$\sim 30$--$600$ Myr, cf.][]{Anderson2016rotation} trace the bar, spiral arms, and star-forming regions, and reveal line-of-sight distance variations of approximately $5$--$7$ kpc across the LMC  \citep[$\sim 2$--$3\,\mu$as in parallax, see e.g.][]{2016ApJ...832..176I,Ripepi22}. Older populations do not necessarily follow the same structure. RR~Lyrae stars have a smoother and more extended, ellipsoidal-like distribution \citep[e.g.][]{2014MNRAS.438.2440D, 2017AcA....67....1J, 2021MNRAS.504....1C}. These differences show that the line-of-sight structure of the LMC can not be fully represented by a simple inclined plane or assumed to be the same for all stellar populations.

The fourth \Gaia data release (\Gaia DR4) represents a significant step forward in our ability to measure the parallaxes of stars in the LMC. Compared to \Gaia DR3 \citep{gaiadr3summary}, which was based on 34 months of observations, \Gaia DR4 includes 66 months of data, nearly doubling the observational time baseline. The increased number of observations and improved temporal coverage are expected to reduce the random parallax uncertainties by approximately 30\% compared to DR3, corresponding to an improvement in precision by a factor of $\sim 1.4$. Together with improvements in the astrometric calibration and the treatment of systematic errors, this increased precision opens up new possibilities for investigating the line-of-sight structure of the LMC directly from trigonometric parallaxes.

Here, we exploit the improved astrometric capabilities of \Gaia DR4 to investigate the three-dimensional structure of the LMC. Section~\ref{sec:data} describes the data and the selection criteria applied to obtain the most reliable parallaxes. Section~\ref{sect:LMC_3D} provides a detailed view of how the average parallax varies across the face of the LMC. Section~\ref{sect:global_struct} presents an inclined-plane fit to the data and the comparison with a kinematic model for the LMC disc. Section~\ref{sec:comparison} compares our results with the structures traced by DEBs (Sect.~\ref{sec:debs}), classical Cepheids (Sect.~\ref{sec:cepheids}), and long-period variables (LPVs, Sect.~\ref{sec:lpvs}). In Section~\ref{sect:geometry_maps}, the 3D geometry of the LMC disc is presented. Finally, Sect.~\ref{sect:Conclu} presents our discussion and conclusions. As part of \Gaia DR4, the LMC is also addressed in two other articles. \citet[][hereinafter LL26]{DR4-DPACP-207} derive a parallax bias correction as a function of position, magnitude, and colour, using several reference samples (e.g. quasars, star clusters, LMC, SMC); this correction is the starting point of the present work. \citet{DR4-DPACP-203} study the kinematics and dynamics of a larger and more spatially extended sample of LMC stars, carrying out a similar analysis for the SMC, M31, and M33. Our work is complementary to both: it provides a much more detailed analysis of the parallax bias in the LMC than \citetalias{DR4-DPACP-207}, albeit over a more restricted area and magnitude-depth than \citet{DR4-DPACP-203}.

\section{Assembling the most reliable LMC parallax data}\label{sec:data}

This work primarily makes use of the \Gaia DR4 astrometric data, as well as the magnitudes and colours of stars in the LMC region. In particular, we have employed the parallaxes of individual stars, subtracting the corresponding zero point bias derived by \citetalias{DR4-DPACP-207}. This work also illustrates how astrometric solutions relying on a large number of visibility periods mitigate the remaining parallax systematics on small angular scales, not modelled by the larger-scale corrections of \citetalias{DR4-DPACP-207}.

\subsection{Data description and sample selection}\label{sec:data_description}

\begin{figure}
\centering
\includegraphics[width=0.45\textwidth]{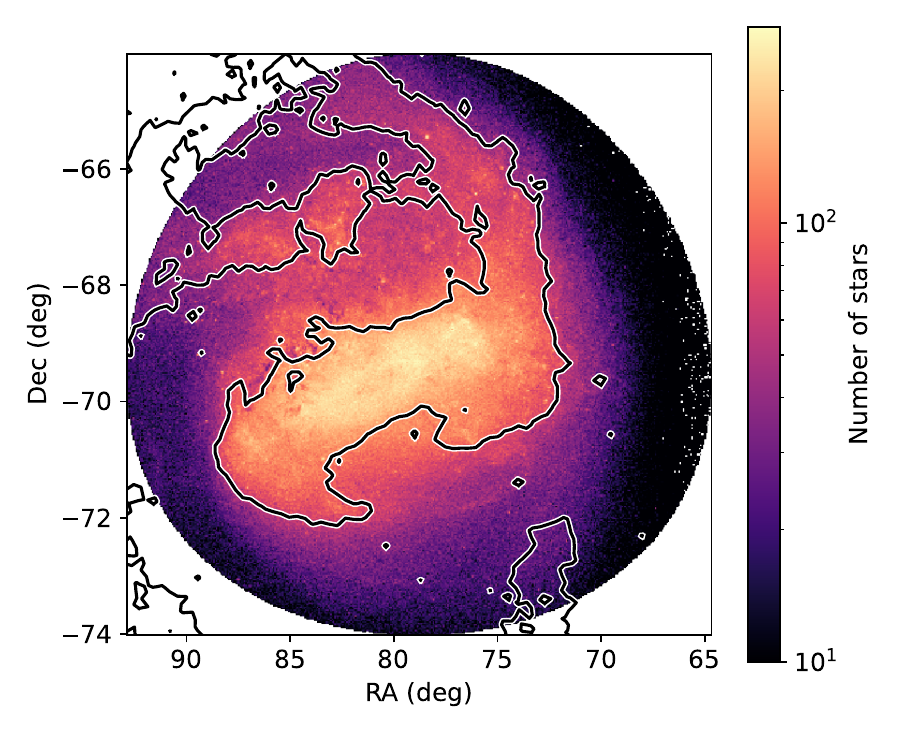}
\caption{Stellar density map of the \Gaia LMC sample used in this study \citepalias[see][for further details about the membership selection]{DR4-DPACP-207}, after applying the basic quality cuts. The density contours correspond to the spatially more extended clean LMC sample from \cite{DR4-DPACP-203} -- see Sect.~4.2 of \citet{jimenez-arranz23a} for details.}
\label{fig:LMCdensity}
\end{figure}

To study the parallaxes of LMC stars, we adopted the sample of candidate members constructed by \citetalias{DR4-DPACP-207}\footnote{An alternative LMC clean sample is provided in \cite{DR4-DPACP-203}, based on a neural network classification of stars belonging to the LMC and the Small Magellanic Cloud (SMC). This sample is available in the \Gaia archive, in the table \texttt{gaiadr4.lmc\_smc\_members}.}. This sample contains $13\,677\,640$ sources selected inside a circular area centred at ($\alpha_C$, $\delta_C$) = (78.77\degr, $-$69.01\degr), with a radius of 5.0\degr, and based on a linear regression of proper motion versus position \citepalias[see Eq. C.1 in][]{DR4-DPACP-207}. The radius of 5.0\degr\ was chosen to compare the results of this work against the global parallax correction done in \citetalias{DR4-DPACP-207}, while the proper motion and position selection was designed to keep Galactic foreground contamination below $1\%$ \citepalias[see Appendix C in][]{DR4-DPACP-207}. We cross-matched the sample with the \texttt{gaia\_source} table using \texttt{source\_id} to obtain the astrometric and photometric parameters used in our analysis. This resulted in 13\,675\,533 sources, forming the initial sample for our analysis.

Throughout the analysis, we used bias-corrected \Gaia parallaxes, defined as
\begin{equation}\label{eq:biasCorrection}
\varpi_{\rm corr}=\varpi-Z\,,
\end{equation}
where $Z$ is the \texttt{tentative\_parallax\_bias} given in the 
\texttt{gaia\_source} table. Parallax uncertainties, $\sigma_\varpi$, were rescaled following \citetalias{DR4-DPACP-207}.

To remove sources with potentially unreliable astrometry or photometry, we applied the following additional quality cuts:
\begin{equation}\label{eq:2}
\begin{aligned}
\texttt{unreliable\_g\_photometry} & == \texttt{False},\\
\texttt{unreliable\_astrometry} & == \texttt{False},\\
\texttt{ipd\_frac\_multi\_peak} &< 10,\\
\texttt{phot\_g\_mean\_mag} &< 20,\\
\texttt{blended} &= 0.\\
\end{aligned}
\end{equation}

The restriction to $G < 20$ was introduced because systematic errors appear to increase rapidly for faint sources \citepalias{DR4-DPACP-207}. To remove the potential foreground stars still present in the sample, we also discarded sources with radial velocity measurements inconsistent with the LMC population \citep[with a median systemic velocity of $\sim$265 km\,s$^{-1}$, see Fig. B.6 in][]{DR4-DPACP-203}, outside the range of $100 \leq \texttt{radial\_velocity} \leq 400\,\mathrm{km\,s^{-1}}$, while keeping all sources without a radial velocity measurement. This cut removes 785 stars without measurably changing the summary statistics of the parallax and parallax uncertainty distributions (mean, median, standard deviation, and skewness). The resulting sample (henceforth, the Basic sample) contains 7\,068\,021  candidate LMC members and forms the basis of our analysis. The spatial distribution of this sample is shown in Fig.~\ref{fig:LMCdensity}. The sample traces the LMC bar and part of the disc, while the density contours from the LMC clean sample of \cite{DR4-DPACP-203} reach larger angular separations \citep[see Sect.~4.2 of][for details on the computation of the contours]{jimenez-arranz23a}. These contours allows us to indicate the location of the northern arms and the stellar arm in the south, and up to what extent these features are included in our sample.

\begin{figure}
\centering
\includegraphics[width=1\linewidth]{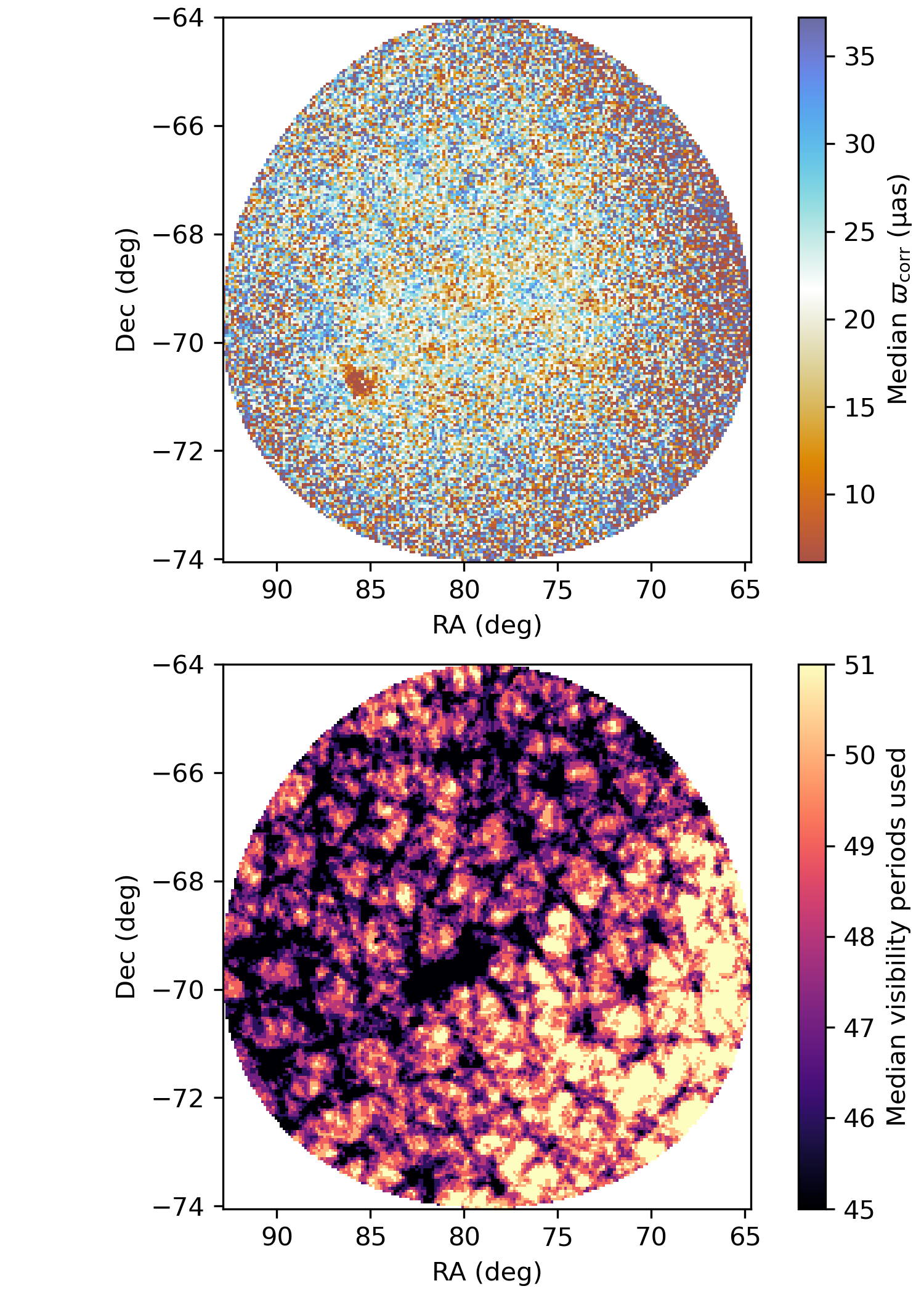} 
\caption{\textit{Top:} Median values of the bias-corrected parallax in the LMC region. A remaining chequerboard pattern is present at the microarcsecond level. \textit{Bottom:} Median values of the visibility periods used in the astrometric solution in the same LMC region. The colour scale in each panel extends from the 10th to the 90th percentiles. Both panels were generated using the Basic sample (see Sect.\,\ref{sec:data_description}) and identical spatial bins.}  \label{fig:LMCpatterns}
\end{figure}

\subsection{Refined selection based on the number of visibility periods}\label{sect:refinedselection}

We sought to further improve upon the selection above to reduce known systematics of the astrometric solution, specifically with respect to spatial fluctuations (chequerboard or waffle pattern) and trends of parallax as a function of magnitude. The bias correction applied in Eq.~(\ref{eq:biasCorrection}) removes the main dependencies of the DR4 parallax bias on magnitude ($G$), colour (effective wavenumber $\nu_{\rm eff}$) and position. This correction is essential for the LMC: without it, the median parallax of the LMC sample would be an unphysical $-34$~$\mu$as. However, as detailed in \citetalias{DR4-DPACP-207}, the correction does not remove small-scale ($\lesssim$ 10\degr) bias variations, which (depending on sky location) could have an amplitude exceeding 10~$\mu$as for faint ($G>19$~mag) sources at low ecliptic latitudes, $|\beta| <$ 45\degr. Statistics of the remaining parallax systematics are characterised in that study by means of angular covariance functions estimated using quasars (on scales from a few to several tens of degrees) and the Magellanic Clouds (on scales below a few degrees). The amplitude of these variations increases steeply for $G\gtrsim 19$~mag and varies over the sky as a consequence of \textit{Gaia}'s scanning law. The angular covariance functions make it possible to estimate the root mean square (RMS) systematic uncertainty of the DR4 parallaxes as a function of magnitude and position for individual sources and samples following the recipes in \citetalias{DR4-DPACP-207}. 

The LMC's ecliptic latitude $\beta\simeq -84$\degr\ is 
very well sampled by the scanning law, benefiting from more epochs and different scanning directions \citep{2023A&A...674A..25H} than the ecliptic region. This strongly dampens the amplitude of the angular covariance function in the LMC area, resulting in an estimated RMS amplitude of $\simeq\,$3~$\mu$as at $G=19$~mag for the systematics on an angular scale of about 1\degr. Despite this low amplitude, the LMC's high stellar density across several degrees on the sky (Fig.~\ref{fig:LMCdensity}) allows us to examine the remaining small-scale pattern in detail, as shown in the upper panel of Fig.~\ref{fig:LMCpatterns}.

Consistent with the findings in \citetalias{DR4-DPACP-207}, we find that the chequerboard pattern is stronger for faint sources (see Fig.~\ref{fig:sky_plots}). The strength of the pattern also appears to depend on several other parameters, not explored in that paper. One such correlation is with the number of visibility periods used in the astrometric solution, \texttt{visibility\_periods\_used} ($N_{\rm VPU}$), displayed in the lower panel of Fig.~\ref{fig:LMCpatterns} for the full sample, and Fig.~\ref{fig:sky_plots} for the faint sources. As discussed in \citet{2023A&A...674A..25H}, the temporal distribution of \Gaia observations for a specific source is quite  complex, often with several observations in a single day followed by a longer gap before the next series of observations. Essentially, $N_{\rm VPU}$ is the number of distinct groups of observing epochs, or `visibility periods', that contributed to the astrometric solution of the sources. Visibility periods are separated by gaps of at least four days. The relevance of this quantity for the chequerboard pattern can be understood from the way the observations are made. In a visibility period, the geometry of the observations, such as the direction of scanning and the parallax factor, is roughly constant. A high $N_{\mathrm{VPU}}$ therefore means that the astrometric parameters of the source were computed using many different geometric configurations. This tends to even out some of the uncalibrated instrumental effects that are at the root of the parallax bias. On the other hand, sources within a small ($\lesssim$ 0.5\degr) patch of the sky tend to be observed in roughly the same visibility periods, and therefore obtain similar biases in their solutions. As a measure of the robustness of the astrometric parameters, $N_{\rm VPU}$ is more relevant than the total number of observations. This is true not least in crowded areas, where an increasing fraction of faint sources are disfavoured by the on-board observing strategy of \Gaia \citep[e.g.][]{2023A&A...669A..55C} or discarded in the subsequent on-ground processing owing to blended images. This loss of observations is not random but depends, at least partly, on the scan angle and could lead to the loss of whole visibility periods for some sources. This will not only increase their parallax uncertainties, but also make the solutions more susceptible to systematic errors.

\begin{figure}
\centering
\includegraphics[width=\columnwidth]{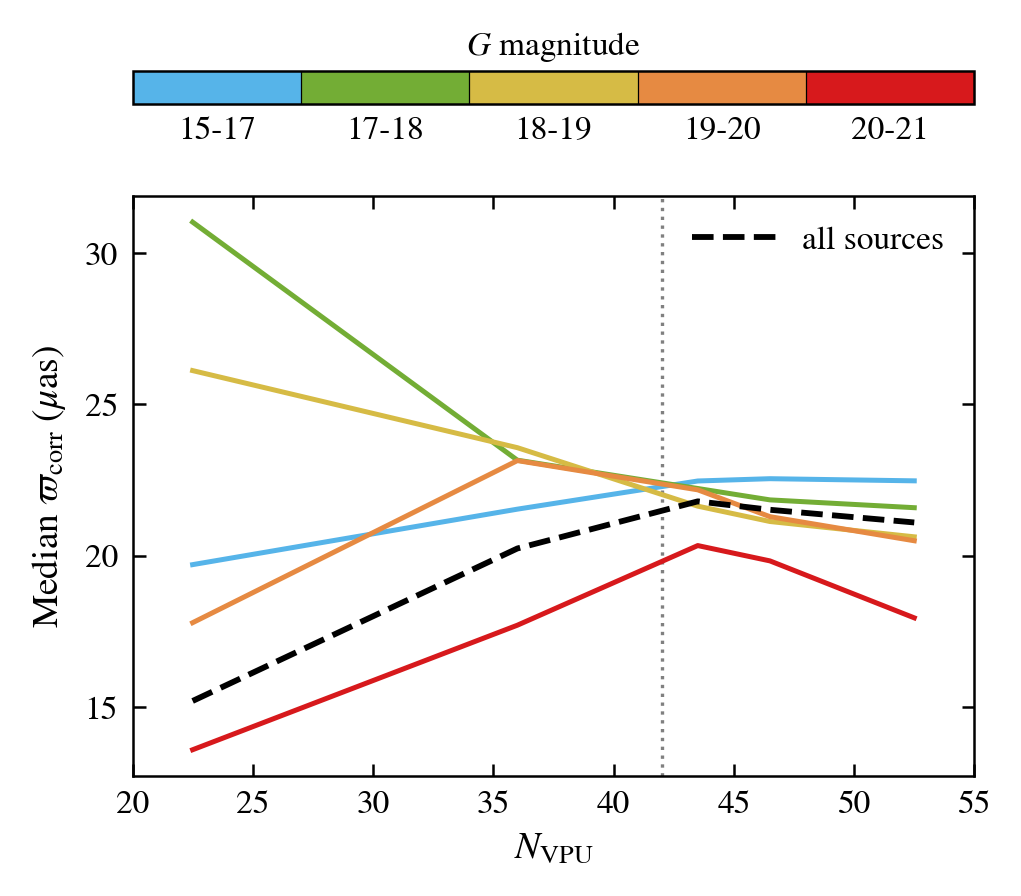}
\caption{Median $\varpi_{\rm corr}$ for the sample of \citetalias{DR4-DPACP-207} as a function of the number of visibility periods used in the astrometric solution, for all stars (dashed black curve) and five $G$-magnitude bins. The value is stable for more than about 42 visibility periods and $G<20$~mag, with a remaining dispersion of around 1~$\mu$as. The vertical dotted line is located at $N_{\rm VPU} = 42$. }
\label{fig:VPTrend}
\end{figure}

Fig.~\ref{fig:VPTrend} shows the median bias-corrected parallax as a function of $N_{\rm VPU}$ for the initial LMC sample (13 million sources), before the cuts listed in Eq.~(\ref{eq:2}) and divided into magnitude bins. A large dispersion in the median bias-corrected parallax is found for faint magnitudes and low $N_{\rm VPU}$, while at larger numbers of VPU the trend stabilises. From $N_{\rm VPU}>42$, the value of the median bias-corrected parallax is stable, and the dispersion for different magnitude bins is of the order of 1 $\mu$as. 

\begin{figure}
\includegraphics[width=\columnwidth]{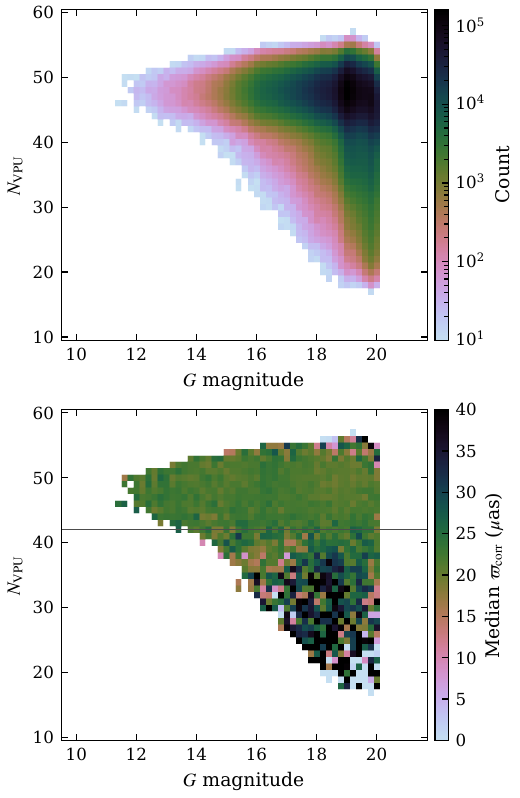}
\caption{Distribution of sources in the Basic sample as a function of magnitude ($G$) and the number of visibility periods used ($N_{\rm VPU}$). Top panel: Number of sources per bin. Bottom panel: Median bias-corrected parallax, $\varpi_{\mathrm{corr}}$. Both panels show only bins containing at least 10 sources. The horizontal line marks $N_{\rm VPU}=42$.}
\label{fig:comparison}
\end{figure}

The bottom panel of Fig.~\ref{fig:comparison} shows the median bias-corrected parallax of the Basic sample as a function of $G$ and $N_{\rm VPU}$. Although the median parallaxes are reasonably consistent for $N_{\rm VPU}\gtrsim 40$, except for the faintest sources, there is considerable scatter at smaller $N_{\rm VPU}$ with systematic variations depending on $G$. Based on this plot and the preceding discussion, we adopt the additional cut
\begin{equation}\label{eq:vpu}
N_{\rm VPU} > 42,
\end{equation}
which removes approximately 12\% of the sources. The remaining sources form the VPU sample, which has a narrower overall parallax distribution (see Fig.~\ref{fig:plxerror_vs_gmag}), and a weaker chequerboard pattern (see Fig.~\ref{fig:sky_plots}), 
and therefore constitutes our refined selection sample. Appendix~\ref{app:vpu_stats} provides a more detailed analysis of the difference between the Basic and VPU samples in terms of the parallax distributions and the improvement in the parallax fluctuations across the LMC area. 

The cut in Eq.~(\ref{eq:vpu}) was optimised for the LMC, made possible by its favourable location not far from the south ecliptic pole, and cannot be used as a general quality criterion on \Gaia DR4 parallaxes. There are in fact virtually no sources with $N_\text{VPU}>42$ at ecliptic latitude $|\beta|<35$\degr.

\subsection{Corrected parallaxes and uncertainty estimates} \label{sect:lmc_global}

The mean and median parallax of the Basic (VPU) samples are $21.7\,\mu$as and $21.7\,\mu$as ($21.3\,\mu$as and $21.5\,\mu$as), respectively, with a standard deviation of $184\,\mu$as ($163\,\mu$as). The VPU cut reduced skewness from $0.026$ to $0.015$, indicating that the VPU sample is slightly more symmetric than the Basic one. Table\,\ref{tab:parallax_global} presents the statistics of the Basic and VPU samples, as well as for the Old and Young samples (defined in Sect.~\ref{sect:LMC_3D_populations}). The number of stars, mean and median bias-corrected parallax, standard deviation $\varpi_{\rm corr}$, median $\sigma_{\varpi}$ and the skewness of each sample are listed. The median values of the four samples agree well within uncertainties.

\begin{table*}[]
    \centering
    \caption{Global parallax information for the samples considered in this work.}
    \begin{tabular}{lccccccc}
        \toprule
       Sample & $N_{\rm stars}$ & mean $\varpi_{\rm corr}$ & median $\varpi_{\rm corr}$ & stddev $\varpi_{\rm corr}$ & median $\sigma_{\varpi}$ & median rescaled $\sigma_{\varpi}$ & skewness  \\
        & & ($\mu$as) & ($\mu$as) & ($\mu$as) & ($\mu$as) & ($\mu$as)& \\
       \midrule
       Initial  & 13\,675\,533  & 19.4 & 21.0 & 404 & 195 & 238& -0.032  \\
       Basic  & 7\,068\,021 & 21.7 & 21.7 & 184 & 125 & 151 & 0.026 \\
       VPU    & 6\,241\,697 & 21.3 & 21.5 & 163 & 120 & 146 & 0.015 \\
       Young  & 1\,955\,135 & 22.5 & 22.1 & 181 & 142 & 173 & 0.053 \\
       Old    & 4\,261\,992 & 20.7 & 21.2 & 153 & 115 & 140 & 0.015 \\

       \bottomrule
    \end{tabular}
    \label{tab:parallax_global}
\end{table*}

\section{The first direct 3D map of the LMC}\label{sect:LMC_3D}

We investigated the three-dimensional parallax structure of the LMC using spatial averages; specifically, weighted mean parallaxes derived from samples of stars. This step required both spatial binning, for which we employed Voronoi bins of variable size, and the computation of the weighted mean parallax per bin, following the method of \citetalias{DR4-DPACP-207}. In practice, the covariance of the parallaxes  sets an uncertainty floor of about $1\,\mu$as (i.e., about $5\%$ of the LMC's parallax), as described in detail in the following. This approach yielded the optimal compromise between spatially resolving parallax differences across the face of the LMC and achieving sufficient accuracy to faithfully investigate variations quantitatively.

\subsection{Parallax map using the weighted mean}

\begin{figure*}[th]
\centering
\includegraphics[width=0.85\textwidth]{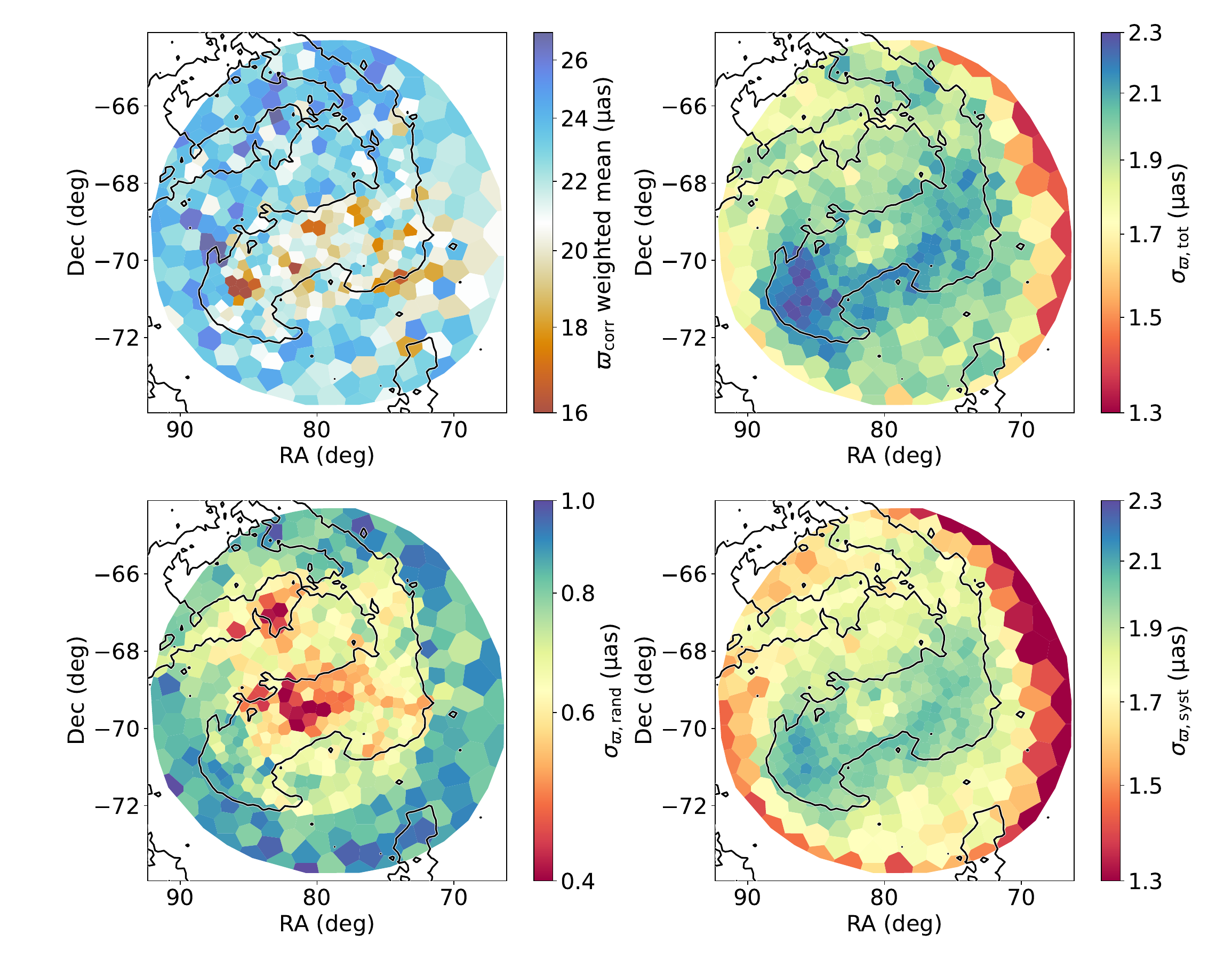}
\caption{Voronoi-binned weighted average parallax map. Maps of the weighted mean bias-corrected parallax (top left panel), and total, random and systematic parallax uncertainties (top right and bottom panels, respectively).  The contours correspond to the density of LMC sources from \cite{DR4-DPACP-203} as in Fig.~\ref{fig:LMCdensity}. Variations across the LMC's face are clearly visible alongside fluctuations on the $\sim 1$\degr\ scale related to the chequerboard pattern. Variations in local weighted mean parallax are the sum of real structure and systematics.}
\label{fig:LMC_smoothpar_AllStars}
\end{figure*}

Based on the analysis presented in Sect.~\ref{sect:lmc_global}, we mapped the parallax variation across the LMC using a Voronoi tessellation of different angular size and number of sources per bin (see Appendix~\ref{app:voronoi}). In each cell, we applied an outlier rejection criterion by computing its median bias-corrected parallax and rejecting stars whose parallaxes differed from this median by more than three times their individual rescaled parallax uncertainties. Clipping was applied once, without iteration. Sigma clipping removed 26\,910 sources from the original VPU sample. Figure~\ref{fig:LMC_smoothpar_AllStars} shows the resulting map with the weighted mean parallax per cell and the total uncertainty (top panels, respectively), and the systematic and random uncertainties (bottom panels). The contours on top of the maps are the density of sources in the sample of \cite{DR4-DPACP-203}, which covers a larger angular separation for LMC sources, recovering the bar and the spiral features (see their Fig. 4).  

\subsection{Smoothed parallax maps} \label{sec:smoothed_maps} 

The selection criteria described in Sect.\,\ref{sec:data} were developed to remove sources with poor astrometry and foreground stars. The additional selection criterion of $N_{\rm VPU} > 42$ of Sect.\,\ref{sect:refinedselection} further improved consistency among parallaxes as a function of magnitude and selected stars with the highest quality measurements. However, the angular covariance remains unchanged within the uncertainties (Appendix \ref{app:angular_covariance}), showing that spatially correlated parallax systematics persist at comparable levels in the Basic and VPU samples. As a result, the fluctuations seen in any of the Voronoi-binned maps are a combination of both true variations in local mean parallax and spurious, small-scale fluctuations with an RMS of $\sim 3\,\mu$as on a scale of $\sim 1\,$\degr\ (Sect.\,\ref{sect:refinedselection}). While each individual bin's weighted mean and uncertainties were accurately calculated by propagating statistical and systematic uncertainties following \citetalias{DR4-DPACP-207}, the covariance among bins must also be considered when investigating spatial variations.

To obtain an accurate picture of local parallax variations taking into account these systematics, we smoothed the binned maps of each stellar sample, propagated the uncertainties via covariance matrices, and added the large-angle covariance. These smoothed maps were used to both quantify the weighted average parallax at a given location, namely, for the kinematic or photometric centres, and to determine the statistical significance of local variations relative to the mean. 

\begin{figure*}
\centering
\includegraphics[width=0.85\textwidth]{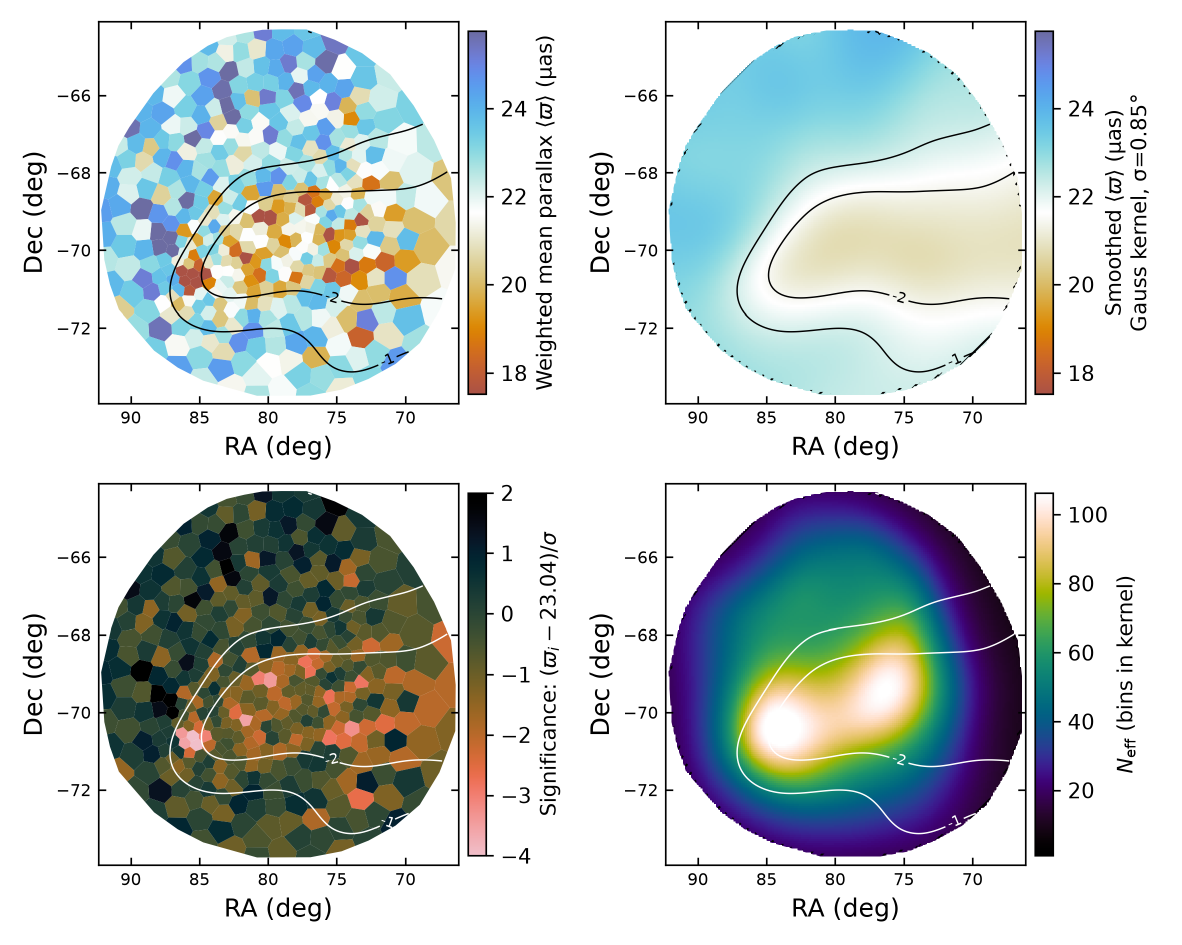}
\caption{Local parallax variations across the LMC based on the VPU sample. Top left: Same map as the top left panel in Fig.~\ref{fig:LMC_smoothpar_AllStars}, but including the significance contours of the map. Top right: Parallax map smoothed by a Gaussian kernel truncated at $3\sigma$, with $\sigma=0.85\,$\degr, and weighted according to area. Bottom left: Local significance of variation relative to the mean. Contours shown here in all panels represent significance contours derived from this map. Bottom right: Number of effective bins in the smoothing kernel. Since bin size depends on stellar density, $N_{\rm eff}$ roughly traces stellar density across the LMC, clearly showing its stellar bar and northern arm features.}
\label{fig:significance_map}
\end{figure*}

The smoothing procedure employed a Gaussian kernel, truncated at $3\sigma$, and selected the appropriate smoothing scale by minimising Stein’s unbiased risk estimate \citep[SURE,][]{Stein1981,Luisier2010}. Using the VPU sample, SURE minimisation indicated an optimal $\sigma_{\rm smooth} = 0.85$\degr, matching the expected scale of the chequerboard pattern. We apply this smoothing length uniformly to all samples to facilitate comparisons.
 
The smoothing kernel weights were assigned according to the area included, leading to a variable effective number of bins considered at any given location, $N_{\mathrm{eff}}$. We added the covariance contribution among bins as the low-resolution term $S_A$ described in Appendix E of \citetalias{DR4-DPACP-207}, computed for $G=19$\,mag and $\beta=-90$\degr. We fitted the dependence of the covariance term using a Gaussian, which yielded satisfactory results for separations $\lesssim 25$\degr. Variations of these parameters have negligible impact at $\vert \beta \vert > 45$\degr. This large-angle covariance contribution was propagated in the uncertainty calculation of the smoothed map. In practice, this procedure resulted in an uncertainty floor of $\sim 1\,\mu$as at any location of the LMC's disc. The significance of variations relative to the mean was estimated based on the smoothed map, again accounting for covariance. This (differential) comparison benefits from the positive correlation between local and mean parallax, which yields a slightly smaller uncertainty on the difference between two points compared to the quadratic sums of their uncertainties predicted from the smoothed map.

Figure\,\ref{fig:significance_map} illustrates the results of this procedure for the VPU sample. Each panel features contours indicating the 1, and 2$\sigma$ significance levels of local parallax deviations from the mean. Both the Voronoi-binned and smoothed maps clearly reveal the LMC bar's smaller parallax compared to the closer North-Eastern (towards the top left corner) Warp region. The East-West orientation of the LMC bar is clearly apparent, and the LMC bar seems to extend all the way to the Western edge of the area considered. The Eastern edge of the LMC bar is sharply delineated. Figure\,\ref{fig:significance_map} illustrates as well the reduced spatial resolution of the smoothed map compared to the binned map, which exhibits clear evidence of the chequerboard pattern no longer present in the smoothed map. The binned maps show a striking difference in local parallax between two nodes of bins, separated by about $1\,$\degr\ near $(\alpha, \delta)$ = (86\degr, --70.5\degr), which suggests an unusually large $\sim 8\,\mu$as difference. This curious feature, which occurs on the angular scale of the known chequerboard pattern, is suppressed by smoothing. However, the $2\sigma$ (relative to the mean) contour nearly coincides with this feature, delineating the Eastern tip of the LMC bar, where the spatial density of stars varies abruptly. We surmise that the difference between these two bin nodes is thus a combination of the real 3D geometry of the LMC, amplified by the systematics of the scanning law (see Fig.~\ref{fig:sky_plots}). 

\subsection{Substructure of the LMC geometry and parallax of its centre}

\begin{figure}
\centering
\includegraphics[width=0.95\columnwidth]{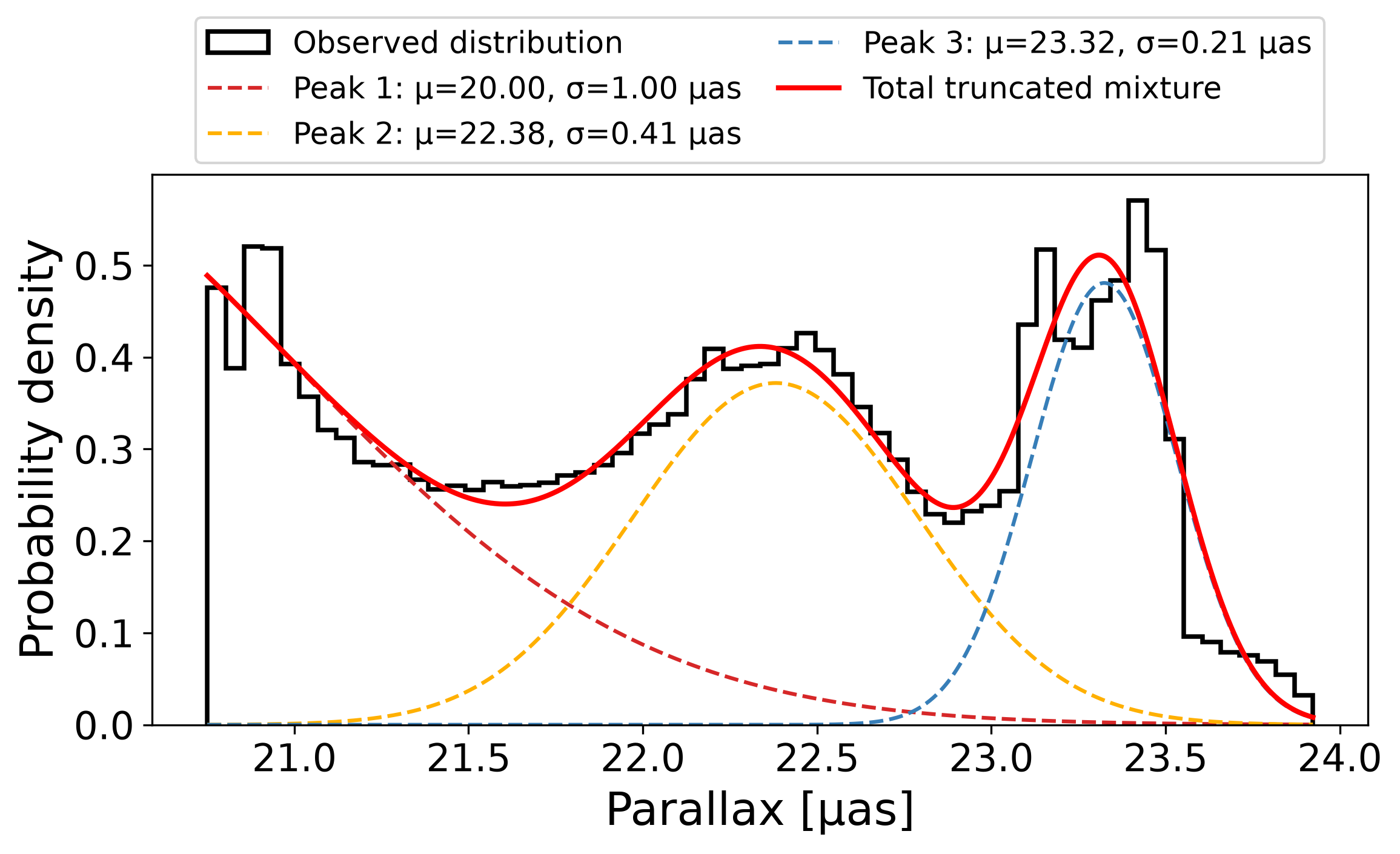} 
\caption{Smoothed parallax distribution of all populations. Three different regimes are visible. A truncated Gaussian mixture model was fitted, recovering the centres and widths for each peak as in the legend box.}\label{fig:hist_pop}
\end{figure}

\begin{figure*}
\centering
\includegraphics[width=0.65\textwidth]{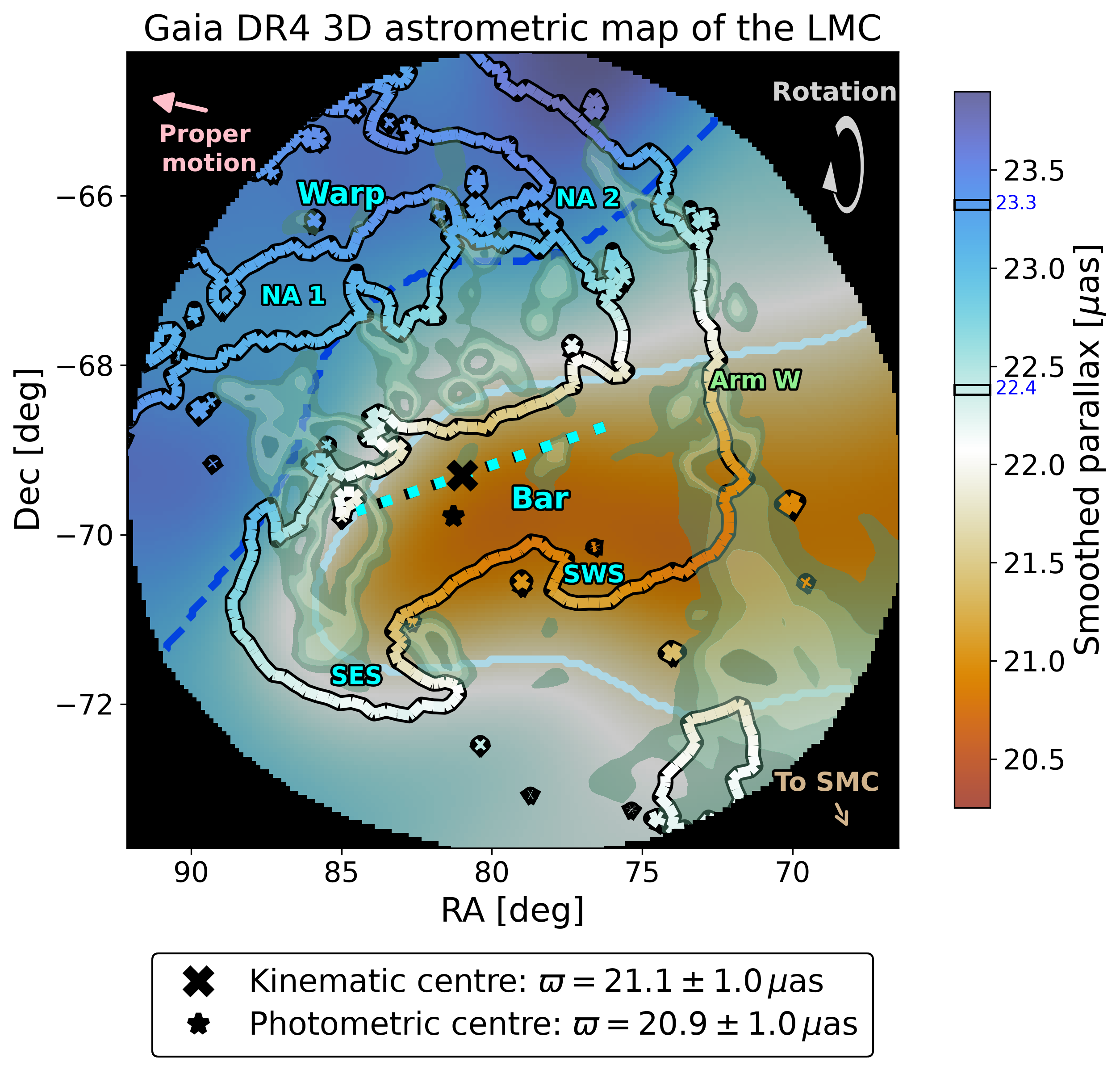}
\caption{Smoothed parallax map of the VPU sample containing all populations, also used as a colour map to the LMC's stellar contours. The second and third peaks in the parallax distribution identified in Fig.~\ref{fig:hist_pop} are indicated in the colour bar by black rectangles and in the parallax map as a continuous light blue line and a dashed darker blue line, respectively. The labels of different morphological features as the bar, the warp, the Northern Arm 1 (NA 1), the Northern Arm 2 (NA 2), the Southern East Structure (SES) and the Southern West Structure (SWS) and the gaseous Arm W are shown. The black cross and the starred symbol indicate the kinematic centre from \cite{DR4-DPACP-203} and the photometric centre from \cite{deVaucouleurs72}, respectively. The bar's major axis and extent are marked by a dashed cyan line. The H\,I gas intensity of \cite{HICol2016} is shown by transparent green contours. }
\label{fig:smoothed_map_pop} 
\end{figure*}

The smoothed parallax distribution of the LMC, presented in Fig.~\ref{fig:hist_pop}, shows three recognisable peaks, corresponding to the significance boundaries in Fig.~\ref{fig:significance_map}. A three-component Gaussian fit has been performed, leading to the assignment of the different areas of the galaxy to one of the components through a maximum a posteriori classification. 

The result of the three-component spatial classification can be seen in Fig.~\ref{fig:smoothed_map_pop} as the two boundaries marked in the colorbar, separating the three parallax regimes. The first regime corresponds to the parallaxes down to 23.3~$\mu$as, the second goes from this value down to 22.4~$\mu$as, and the third regime covers the smaller parallaxes. Moving from East to West (left to right), these three regimes correspond to 1) the closer side of the LMC in the North-eastern warped disc; 2) a cliff-like steep transition towards the more internal regions, and 3) the more distant LMC's bar region and West external side of the disc towards the SMC. 

This picture is in agreement with previous works based on different distance proxies. In fact, it has long been known that the LMC is dynamically unsettled \citep{deVaucouleurs72}, although the observed asymmetries are complicated by the 3D perspective \citep[e.g.,][]{Vasiliev21}. Modern studies have only added to this picture: \cite{Subramanian2013} and \cite{2026ApJ..1003....9O} used red clump stars to reveal that the LMC disc is warped; the LMC's outer stellar envelope shows that its periphery is tidally disturbed \citep[see e.g.,][]{Mackey18, Belokurov19, 2021A&A...649A...7G, cullinane22, Navarrete23, jimenez-arranz23a,jimenez-arranz25a}; the LMC's outer disk is asymmetric and distorted, with the leading edge compressed and the trailing edge more extended \citep{choi18}; and so forth. Our parallax map reveals many of these morphological features and signatures of perturbation, for the first time, through a direct parallax cartography, within the inner 5\degr\ from the LMC centre.

Fig.~\ref{fig:smoothed_map_pop} shows the smoothed parallax map,  also used as a colour map to the stellar density contours of Fig.~\ref{fig:LMCdensity}. Notably, the shape of the different stellar non-axisymmetric features \citep[see Fig. 13 in][]{Ripepi22} follows the parallax geometry in different areas. The curvature of the South Eastern Structure (SES) matches that of the parallax contours in a relatively steep region of the LMC cliff between the disc and the bar. Moreover, the Northern Arm 1 (NA 1) follows a large region of relatively constant parallax, whereas the Northern Arm 2 (NA 2) is located along the eastern side of a shallow valley linking the external disc to the bar region. The location and extent of the bar's major axis, marked by a cyan dashed line in Fig.~\ref{fig:smoothed_map_pop}, is placed slightly northwards with respect to what seems to be a further region towards the photometric centre. It is important to note that the parallax difference between the two centres is within our measurement errors. Nevertheless, it is worth pointing out that the location of the bar's major axis is close t to the parallax steep change, or cliff, as other stellar density and gaseous substructures.

A rigorous distance to an extended 3D object in the near field is a singular, well-defined quantity when we consider the object's centre of mass, or barycentre.
For an isolated, dynamically relaxed galaxy, the `centre' defined by kinematic modelling, density contours or photometric isophote fitting generally coincides, within the measurement uncertainties. This reflects the fact that a system in dynamical equilibrium settles into a configuration where the mass distribution and the velocity field share a common symmetry axis, such that independent observational tracers converge on the same dynamical centre, i.e. the barycentre. But when a galaxy undergoes a strong interaction with an external perturber, these symmetries can break down, and the barycentre (defined as the gravitational potential minimum of the total system) is more difficult to establish \citep[see, for example, Fig.~10 of][]{2021A&A...649A...7G}. Given the extraordinary complexity of the LMC-SMC-Milky Way interaction, we refrain from attempting to refine the barycentre's 3D coordinates at this time using simulations of increasing sophistication. Instead, we have employed the disc model fit by \cite{DR4-DPACP-203} to the available kinematic data as a proxy for the LMC's barycentre. The corresponding kinematic centre at $(\alpha,\delta) = (80.98^\circ,-69.30^\circ)$ is marked by a white cross in Fig.~\ref{fig:smoothed_map_pop} and is at a parallax of 21.06 $\pm$ 1.01 $\mu$as. Additionally, the photometric centre of \cite{deVaucouleurs72} is marked by a white star symbol, is at a parallax of 20.87 $\pm$ 1.00 $\mu$as.

Additionally, it is interesting to discuss the location of the H\,I gas with respect to our parallax map. The intensity contours of the neutral hydrogen gas from \cite{HICol2016} are shown in Fig.~\ref{fig:smoothed_map_pop} as transparent green contours. Two spatial correlations with the parallax map are noteworthy. First, a significant part of the H\,I gas substructures are located along the steep cliff connecting the external North East disc and the bar. Second, the gaseous feature known as Arm W is distributed along a gentle ridge crossing from North to South. The ridge starts northwards on the leading border (with respect to the galaxy rotation) of the Northern Arm 2. It then follows southwards, reaching the central valley and the external region towards the Magellanic Bridge and the SMC. This ridge could define the western counterpart of the eastern cliff region, although our current uncertainties in parallax do not allow us to significantly conclude on a fourth geometric feature in the western trailing region of the disc.

In summary, the geometric substructure found in the parallax map of the LMC and illustrated in Fig.~\ref{fig:smoothed_map_pop} reveals a complex galaxy system. Its stellar and gaseous components present clear signatures of external perturbations due to the interaction with the Milky Way and the SMC. Moreover, the compression indicated by the contours on the eastern side (i.e. direction of motion) appears to be real, arising from ram pressure confinement by an external hot corona \citep{tepp19}. To conclude, the possible correlations of the observed perturbations with the LMC geometry open new paths for exploring its dynamical state and evolution.

\subsection{Dissecting the 3D LMC map in stellar populations}
\label{sect:LMC_3D_populations}

The separation between the young and the old populations was based on the colour-magnitude diagram (see Fig.~\ref{fig:CMD_young_old}), and motivated by the location of the stellar populations identified in \cite{2021A&A...649A...7G}. In particular, we traced a simple diagonal separating the red giant branch from the blue-loop stars for the bright sources, given by $G = -4.32(G_{\rm BP}-G_{\rm RP}) + 22.3$, and then selected red clump and RR Lyrae stars (i.e., sources with
$G_{\rm BP}-G_{\rm RP} \geq 0.4$ mag) for stars fainter than $G=18.5$ as part of the old population. These selections were performed on the VPU sample and their numbers reported in Table~\ref{tab:parallax_global}. Since the number of stars in the young population is significantly smaller than in the old population, a new Voronoi tessellation was performed in each sample. The aim is to have a homogeneous level of random uncertainties across the LMC area in each sample, considering the increasing number density towards the centre. Appendix~\ref{app:pop_stats} presents the Voronoi maps for the weighted mean parallax, as well as the associated random, systematic and total uncertainties in each sample. In both cases, the total uncertainties are of the order of $\sim$1 $\mu$as. 

\begin{figure}[!htbp]
    \centering
\includegraphics[width=\columnwidth]{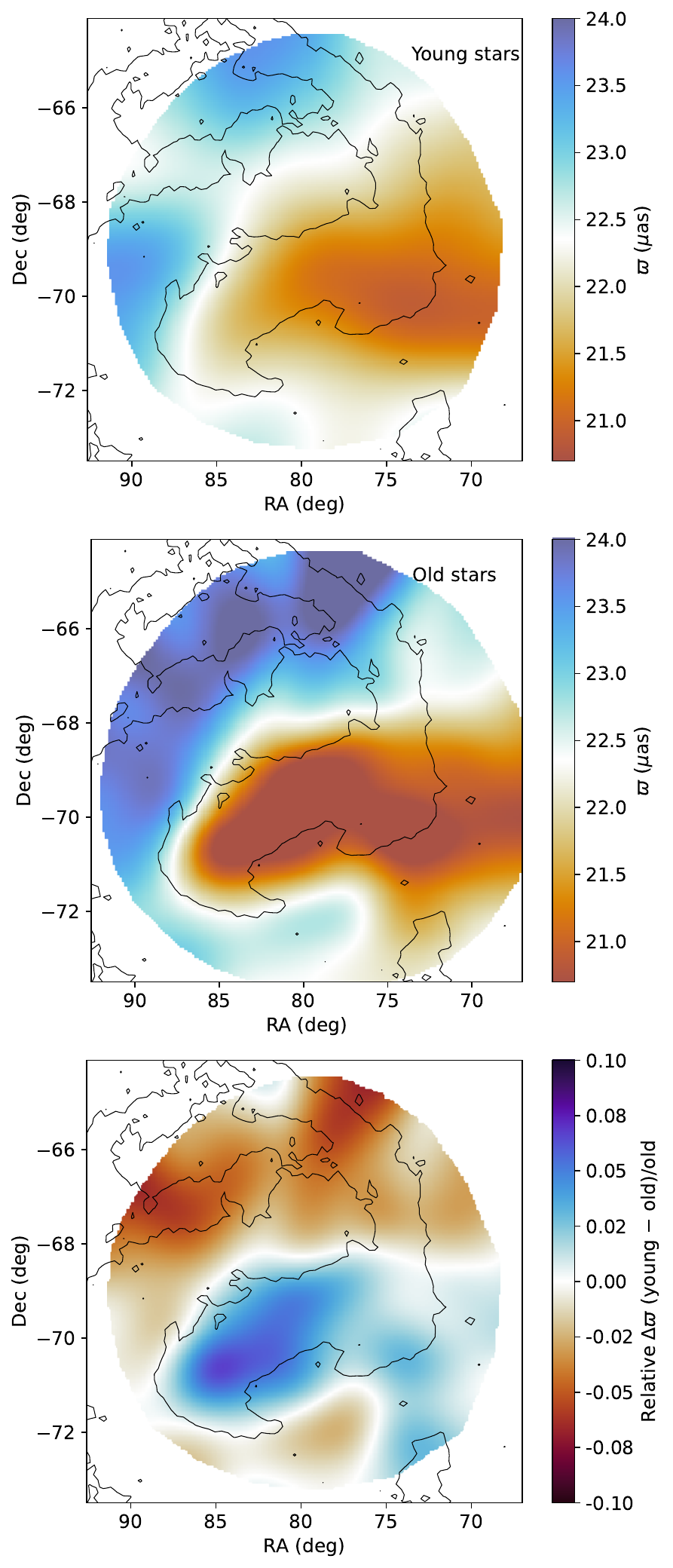}
    \caption{Smoothed parallax map for young (top panel) and old (middle panel) populations. The smoothing applied was a Gaussian kernel of $\sigma$ = 0.85 deg for both populations. The contours correspond to the density of LMC stars (see  Fig. \ref{fig:LMCdensity}). The young population exhibits a narrower range of parallaxes than the old population. The bottom panel shows the parallax relative difference with respect to the parallaxes of the old population.}
    \label{fig:smoothed_old_young}
\end{figure}

Figure~\ref{fig:smoothed_old_young} shows the smoothed weighted mean parallax map for the young (top panel) and old (middle panel) populations, applying the 3$\sigma$ truncated Gaussian kernel with $\sigma$ = 0.85\degr (see Sect.~\ref{sec:smoothed_maps}). The parallax map of the young population is smoother than that of the old population, and more closely resembles that found from the kinematic model (Sec.~\ref{sec:kinematic_model}). In the old population, the bar region stands out with a smaller parallax compared to the outer spiral features towards the north. The same parallax difference between the centre and the northern side is recovered in the young population, although less prominently. The weighted-mean parallax of the young population, at the central region, is larger than in the old population by 0.60 $\mu$as, while the discrepancy is much larger at the location of the northern spiral feature, of about $-$1.8 $\mu$as (parallax of young minus old population).  This suggests that the older population may trace a different line-of-sight distribution in the northern region. However, the parallax distributions remain consistent within the uncertainties. The bottom panel shows the relative bias-corrected parallax difference between the young and old populations, illustrating these variations across the bar and northern arms.

\subsection{From parallaxes to a distance map} \label{sec:distance}

\par We computed the distances from the smoothed parallax map by adopting a probabilistic model similar to those presented in the series \citet{Astraatmadja2016, BailerJonesDR2, BailerJoneseDR3, BailerJonesDR3}, with the exception that we do not adopt a prior based on previous knowledge of the system. Instead, we only imposed the physical constraint that distances must be non-negative. The details of the distance estimates are provided in Appendix~\ref{app:distances}. 

\begin{figure}
    \centering    
    \includegraphics[width=0.98\linewidth]{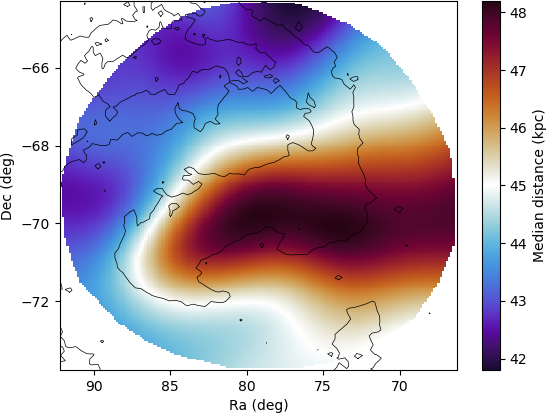}\\
    \includegraphics[width=0.5\textwidth]{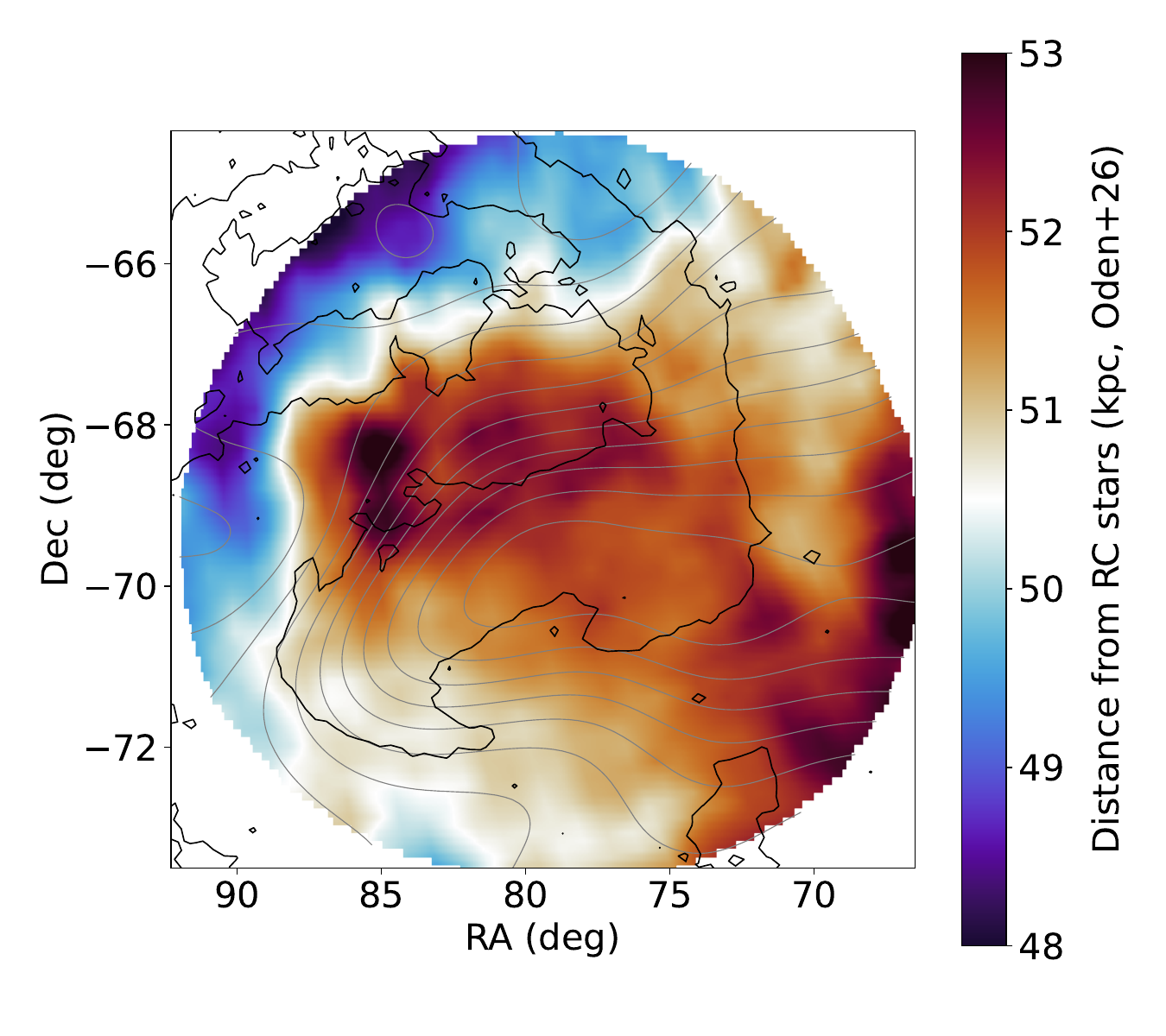}
    \caption{Map of median distances. Top panel: Map computed using the parallax map from all LMC stellar populations, and 
    the Bayesian approach described in Appendix~\ref{app:distances}. Bottom panel: Red clump stars distance map from \cite{2026ApJ..1003....9O}, in the same region as the \Gaia maps. The grey contours correspond to the smoothed parallax map for all LMC stellar populations. In both panels, the black contours are the stellar density as in Fig.~\ref{fig:LMCdensity}.} 
    \label{fig_map_distances}
\end{figure}

The resulting map is shown in the top panel of Fig.~\ref{fig_map_distances}, where the most distant regions ($\sim$48~kpc) contain the bar location, while the nearest regions ($\sim$43~kpc) correspond to the warp area, confirming the spatial distribution inferred from the previous parallax maps (e.g., Fig.~\ref{fig:smoothed_map_pop}), due to the inclined geometry of the LMC disc. In particular, the comparison with the maps in Fig.~\ref{fig:smoothed_old_young} suggests a better agreement with the distribution of smoothed parallaxes of the old population, as evidenced by the discrepancy with its younger counterpart in the region with $(\alpha, \delta)\approx(75$\degr, $-$66.5\degr), where a spiral arm emerges from the bar. This distance map is qualitatively similar to the distance map derived based on red clump stars in \cite{2026ApJ..1003....9O}, shown in the bottom panel of Fig.~\ref{fig_map_distances}, for the same area as in the \Gaia VPU sample. In this map, a more distant feature is recovered north of the LMC bar, at $(\alpha, \delta)$ = (85.0\degr, $-$68.0\degr), which is not recovered with the \Gaia parallaxes. This area is close to the 30 Dor region and therefore could be more affected by extinction, which is not the case for distances derived based on parallax. 

\section{Global structure of the LMC}\label{sect:global_struct}

\subsection{Inclination and orientation angles of the disc}
\label{sect_angles}\label{sec:parallaxplane}

\begin{table*}[t]
\centering
\caption{Parameters of a plane fitted to the bias-corrected parallaxes in the LMC.}
\footnotesize
\begin{tabular}{cccccccc}
\hline\hline
\noalign{\smallskip}
$R_{\rm max}$ [deg] & $N_{\rm acc}$ & $a$ [${\mu}$as] & $b$ [${\mu}$as] & $c$ [$\mu$as] & $i$ [deg] & $\theta$ [deg] & Reduced $\chi^{2}$ \\
\noalign{\smallskip}
\hline
\noalign{\smallskip}
1 &  34 & $+15.1 \pm 13.1$ & $+10.4 \pm 13.6$ & $+20.98 \pm 0.99$ & $41.1 \pm 20.7$ & $145.3 \pm 41.7$ & 2.1 \\
2 & 135 & $+18.3 \pm 10.2$ & $+8.0 \pm 10.5$  & $+21.37 \pm 0.98$ & $43.1 \pm 14.8$ & $156.6 \pm 29.6$ & 1.3 \\
3 & 262 & $+18.5 \pm 8.5$  & $+9.3 \pm 8.6$   & $+21.72 \pm 0.96$ & $43.6 \pm 11.9$ & $153.4 \pm 23.6$ & 1.2 \\
4 & 364 & $+16.2 \pm 7.6$  & $+8.9 \pm 7.6$   & $+21.95 \pm 0.95$ & $40.0 \pm 11.7$ & $151.2 \pm 23.5$ & 1.2 \\
5 & 430 & $+13.4 \pm 7.1$  & $+11.8 \pm 7.1$  & $+22.04 \pm 0.94$ & $39.0 \pm 11.1$ & $138.6 \pm 23.1$ & 4.5 \\

\hline
\end{tabular}\label{tab:LMC_gradients}
\tablefoot{$R_\text{max}$ is the maximum radius from the dynamical centre used in the fit.  $N_{\text{acc}}$ is the number of map positions used in the fit (adding more positions to the fit does not help to reduce the uncertainties, because they are correlated). $a$, $b$, $c$ are the fitted coefficients in Eq.~(\ref{eq:plane_model}), with $c=$  mean parallax at the centre, $i=$ the inclination of the fitted plane and $\theta=$ the position angle of its line of nodes.}
\end{table*}

The parallax map in Fig.~\ref{fig:LMC_smoothpar_AllStars} suggests a gradient in parallax (or distance) across the LMC area. To quantify this, we fitted an inclined plane model to the smoothed VPU parallaxes evaluated at the  Voronoi-bin positions,

\begin{equation}
ax_i + by_i + cz_i = \varpi_{\mathrm{corr},i},
\label{eq:plane_model}
\end{equation}
where $\varpi_{\mathrm{corr},i}$ is the smoothed, bias-corrected parallax at the $i$th map point and $(x_i,y_i,z_i)$ are its rectangular coordinates on the unit sphere. The axes are oriented such that the dynamical centre from \citet{2026ApJ..1003....9O}, $(\alpha_{\rm C}, \delta_{\rm C}) =
(80.6^\circ, -69.8^\circ)$, is at $(x,y,z) = (0,0,1)$, with $x$ increasing along $\alpha$ and $y$ along $\delta$. Thus, $c$ is the fitted parallax at the dynamical centre, and $a$, $b$ are the local eastward and northward parallax gradients. A series of unweighted least-squares fits were made, diving the map in increasing angular radii $R_\text{max}$ from the centre.  The uncertainties on the fitted parameters were estimated using the covariance matrix of the map. Results are shown in Table~\ref{tab:LMC_gradients}. The gradients have been converted to the inclination of the fitted plane and the position angle of the line of the nodes, using the relations.

\begin{equation}
i=\arctan\frac{\sqrt{a^2+b^2}}{c}\,, \quad \theta={\rm atan2}(b,-a)\, .
\end{equation}
Both the position angle $\theta$ and the inclination $i$ are reasonably consistent as a function of radius (see Table~\ref{tab:LMC_gradients}). The position angle agrees within the $1\sigma$ uncertainties with the value $\theta\simeq142^\circ$ reported by \citet{2026ApJ..1003....9O}. Our inclination estimates are higher than their value of $i\simeq 25$\degr, although the difference is only about $1.4\, \sigma$ at the largest radius.

We emphasise that the smoothed map (Fig. ~\ref{fig:significance_map}) appears to be more complex than a single inclined plane. This could explain the increase in the fitted central parallax ($c$) with increasing radius. Moreover, differences in the 3D spatial distribution of the various stellar populations are expected. This could also be the source of the differences in the derived angles with respect to previous analysis in the literature with a different selection function. This trend could, however, also reflect remaining systematics in the bias-corrected parallaxes. We note that the residual RMS systematics in the LMC area are estimated to be about 1\,$\mu$as (Table~6 of \citetalias{DR4-DPACP-207}) and could be larger within a smaller area. The variation of the fitted central parallax with radius is therefore consistent with the expected level of systematics. 

\smallskip
In summary, the fitted parameters should therefore be interpreted as the approximate description of the overall  orientation of the LMC, which a perturbed system in the broader environment of the Local Group.

\subsection{Comparison with a kinematical 3D model}\label{sec:kinematic_model} 

\begin{figure*}[t]
    \centering
    \includegraphics[width=1\linewidth]{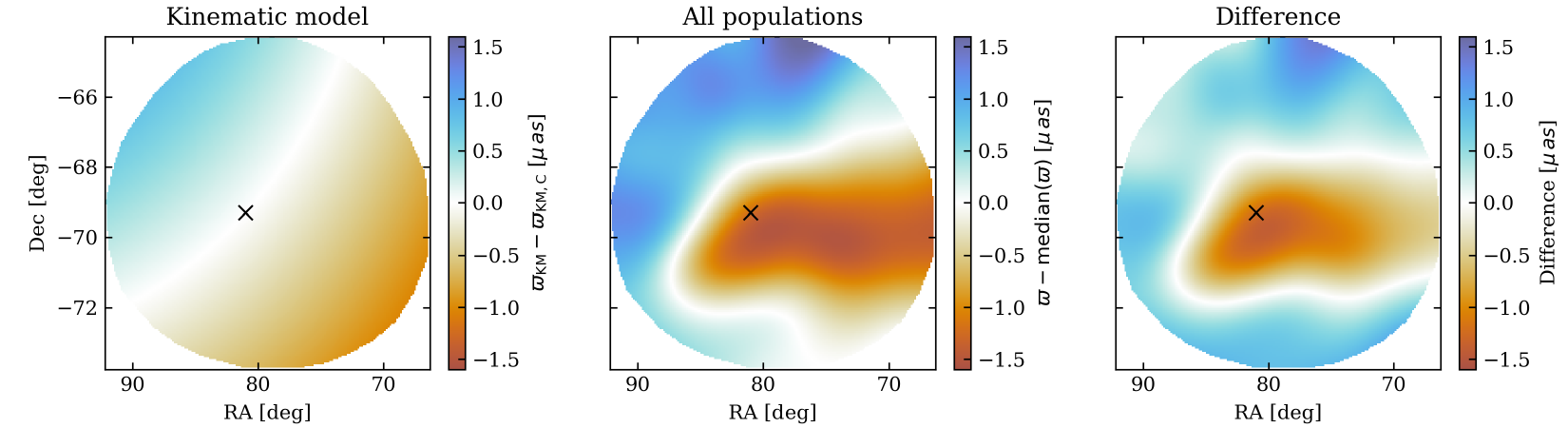}
    \caption{Comparison with the kinematic model results of \cite{DR4-DPACP-203}. The left panel shows the model parallax minus the value at the rotational centre (indicated by a cross in all panels). The middle panel shows the smoothed parallax map for all stars, minus the median value. The right panel shows the difference between the two, in the sense of measured parallax minus model parallax.}
    \label{fig:Model_Map}
\end{figure*}
We can make a direct comparison of the parallax maps with the inclination and orientation of the LMC derived from kinematic models. \cite{DR4-DPACP-203} fit a model of a flat rotating disc to the measured proper motions and radial velocities of stars in the LMC from \Gaia DR4. They fix the distance to the centre of the LMC at the \cite{2019Natur.567..200P} value of $49.5\,$kpc (corresponding to $\varpi=20.2\,\mu\text{as}$), so they cannot provide new insight about the distance to the LMC. They do, however, determine an inclination and orientation of the LMC based on the kinematics alone.

The kinematic model from \cite{DR4-DPACP-203} has an inclination of $28.5^{+5.7}_{-2.8}$ deg, and a position angle of the line of nodes of $138^{+7}_{-7}$ deg, where the quoted uncertainties are systematic due to modelling assumptions\footnote{The value quoted in the \cite{DR4-DPACP-203} paper is the position angle of the receding node, which is $180$\degr\ away from the position angle of the line-of-nodes as defined here (i.e., ${\sim}\,318$\degr). The geometrical model here does not contain any information about the sense of rotation of the disc, while it is an essential part of the kinematic model.}. The position angle of the line-of-nodes is therefore consistent within the uncertainties with those found by fitting a plane to the parallax map, as shown in Table~\ref{tab:LMC_gradients}. The inclination found for the kinematic model, like that found from standard candles \citep[e.g.,][]{Ripepi22,2026ApJ..1003....9O}, is smaller than that found using the parallaxes.

In Fig.~\ref{fig:Model_Map} we show a comparison between the parallax determined from the kinematic model and the smoothed map for all populations shown in Fig.~\ref{fig:significance_map}. It is the trend across the map that is the key comparison here, as the absolute value is not a product of the kinematic modelling. We therefore consider the difference between the parallax taken from the kinematic model $\varpi_{\rm KM}$ and the parallax at its rotational centre, $\varpi_{\rm KM, C}$, and the difference between the smoothed parallax map and the median. The same general trend appears across the galaxy, with higher parallaxes (smaller distances) to the North-East side of the galaxy, with differences of order $1\,\mu$as that vary across the LMC.

\section{Comparing geometries from parallax and distance indicators}\label{sec:comparison}

\smallskip

For the purpose of comparing the parallax geometry with other distance and structure indicators,  we use literature distances to DEBs, \Gaia observations of Cepheids and literature LPV stars. The DEB distance moduli ($\mu$) measured by \citet{2019Natur.567..200P} were converted into parallaxes using $\varpi_{\rm DEB}=10^{(10-\mu)/5}\,\mathrm{mas}$, with the corresponding uncertainties obtained through standard error propagation, for analysis in Sect~\ref{sec:debs}. The Cepheid analysis described in Sect.~\ref{sec:cepheids} used periods and photometry from the \Gaia DR4 SOS Cepheid catalogue \citep{DR4-DPACP-275} and astrometry from the \texttt{gaia\_source} table. The initial sample contained 4\,630 classical Cepheids within $10$\degr\ of $(\alpha,\delta)$=(81.28\degr,$-$69.78\degr)\footnote{Of these, 4\,460 lie within the $5$\degr\ region covered by the parallax map.}. From this sample, we retained fundamental-mode and first-overtone Cepheids with valid periods and intensity-averaged $G$, $G_{\rm BP}$, and $G_{\rm RP}$ magnitudes. The corresponding LPV analysis in Sect.~\ref{sec:lpvs} used the ATLAS-based LMC catalogue of \citet{hey25}, containing 51\,238 stars. All reported periods and their associated amplitudes were included (one to three per star; 122\,751 periods in total), together with the catalogue's Wesenheit magnitudes.

\subsection{Assessment from LMC DEBs}
 \label{sec:debs} 

We validated the \Gaia DR4 local parallax maps of the LMC against the distances derived from the DEBs published by \cite{2019Natur.567..200P} using the smoothed parallax map based on all populations. For each DEB, we identified the nearest grid point in each parallax map (matched in $\alpha$,$\delta$) and extracted the corresponding local parallax and its uncertainty. In order to compare the distance of each DEB with the spatially resolved map, we did not consider the LMC inclined-disc geometry correction adopted by \cite{2019Natur.567..200P} to derive the barycentric distance of the LMC. 

\begin{figure}[!htbp]
    \centering
    \includegraphics[width=\linewidth]{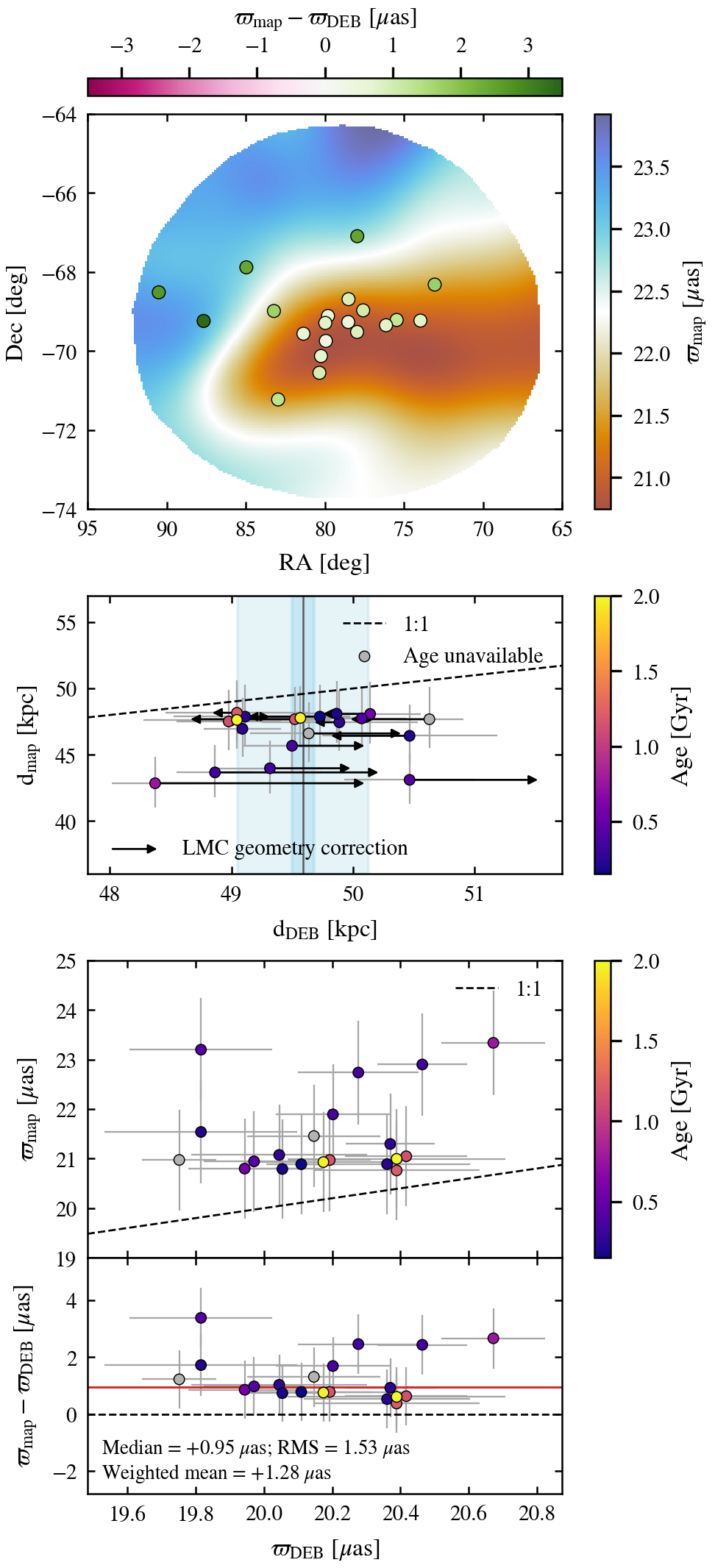}
    \caption{Comparison between the parallax map based on all LMC stellar populations and the DEB distances from \citet{2019Natur.567..200P}. Top: Parallax map and DEB positions. Second: uncorrected DEB and map-based distances, with arrows showing the change from the LMC geometry correction adopted by \citet{2019Natur.567..200P}, while the blue shaded bands indicate the LMC distance based on DEBs. Third: uncorrected $\varpi_{\rm DEB}$ versus $\varpi_{\rm map}$. Bottom: $\varpi_{\rm map}-\varpi_{\rm DEB}$ residuals. The median (red horizontal line) and inverse-variance weighted mean residuals are indicated. In the second and third panels, DEBs are coloured by age; black points indicate no age estimates.}
    \label{fig:debs_NicolasDistribution}
\end{figure}

The upper panel of Fig.~\ref{fig:debs_NicolasDistribution} shows the spatial distribution of the local parallax together with the position of each DEB. The middle panel compares the distance of each DEB with the distance obtained using the procedure described in Sect.~\ref{sec:distance}, rather than directly from the local map. The lower panel compares the DEB-derived parallax with the local map parallax and shows the corresponding residuals, defined as the local map parallax minus the DEB-derived parallax. In the middle panel, an arrow indicates the shift produced by the LMC geometry correction, allowing a direct visual assessment of its effect. In the distance and parallax panels, the DEB points are coloured by age (from Table~7 of \citealt{2018ApJ...860....1G}); the two systems without an age estimate are shown in black. The residual panels additionally report the median and the weighted mean offset computed over the full DEB sample, providing a quantitative estimate of the systematic difference between the DEBs and \textit{Gaia}-based parallax scales for each stellar population map. We considered the smooth map in this comparison to mitigate the effect of the chequerboard pattern. However, we also present the comparison with the Voronoi, unsmoothed map in the appendix (Fig. \ref{fig:debs_NicolasDistribution_smooth}) that has a higher spatial resolution.  

The smoothed \Gaia map for all populations is consistent with most of the DEB parallaxes except for four of them (lower panel). The median offset between the \Gaia map and DEB parallaxes (over the 20 DEBs) is $+0.95~\mu$as, while the inverse-variance weighted mean is $+1.28~\mu$as. However, the dispersion in the measurements is rather low (RMS of $+1.53~\mu$as). Conversely, using the Voronoi map (Fig. \ref{fig:debs_NicolasDistribution_smooth}) for all LMC stellar populations results in a median offset of $+0.41~\mu$as and an inverse-variance weighted mean of $+0.58~\mu$as. Those values are lower, but the dispersion in the measurements is high (RMS of $+2.29~\mu$as). Besides, the distance-based comparison using the methodology of Sect.~\ref{sec:distance} based on the smoothed map provides a median distance to the 20 DEBs of $47.01$ kpc, compared to 49.55 kpc for the median of the distances of DEBs uncorrected for LMC geometry (i.e. -5\% of difference). Considering the Voronoi map, this translates into a median distance of $48.49$ kpc (difference of -2\%). In the middle panel of Fig.~\ref{fig:debs_NicolasDistribution}, the arrows show, interestingly, the impact of the geometry model of the LMC of \citet{2002AJ....124.2639V} used in \citet{2019Natur.567..200P}. The DEBs with the largest discrepancy are not necessarily the systems with the largest ages, but seem to be correlated with the position on the LMC. DEBs located in the bar of the LMC tend to have a better agreement with the \Gaia parallax map than the DEBs at larger angular separations from the LMC, particularly those at the north-eastern side of the LMC disc. 

\subsection{Assessment from LMC Cepheids} \label{sec:cepheids} 
We traced the line-of-sight structure of the LMC using Cepheid photometric distances and compared them with our parallax maps. This comparison tests whether the two methods recover similar large-scale distance variations. We include both fundamental-mode and first-overtone Cepheids to increase the sample size and reduce the impact of small-number statistics.

For each Cepheid, we computed the \Gaia Wesenheit magnitude as $W_G=G-1.9\times(G_{\rm BP}-G_{\rm RP})$ and fitted a linear period--Wesenheit relation, $W_G=\alpha \log_{10}(P/\mathrm{day})+\beta$, independently for fundamental-mode and first-overtone Cepheids. Each star is weighted by their total uncertainties $\sigma_{\rm tot}^2=\sigma_{W_G}^2+\sigma_{\rm IS}^2$, where $\sigma_{W_G}$ was obtained by propagating the photometric uncertainties and $\sigma_{\rm IS}=0.086\,\mathrm{mag}$ is the adopted intrinsic dispersion associated with the instability strip \citep{2025A&A...702A.235K}. We applied iterative $5\,\sigma$ clipping about the median residual, using each source's total uncertainty, for up to three iterations before refitting the relation to the retained sample. Of the $4\,041$ Cepheids passing the initial selection criteria, $3\,914$ remained: $2\,249$ fundamental-mode and $1\,665$ first-overtone Cepheids. 

We then used the residuals, $\Delta W_G=W_G-W_{G,\rm fit}$, from the fit for each pulsation mode to estimate relative distances. Assuming these residuals were entirely due to distance differences, we converted them into parallaxes using $\varpi_{\rm Cep}=\varpi_{\rm LMC}10^{-\Delta W_G/5}$, adopting the DEB-based LMC distance. For comparison with the smoothed map, we also assigned each Cepheid the parallax at the nearest map point, denoted as $\varpi_{\rm map}$.

\begin{figure*}[ht!]
    \centering
    \includegraphics[width=1\linewidth]{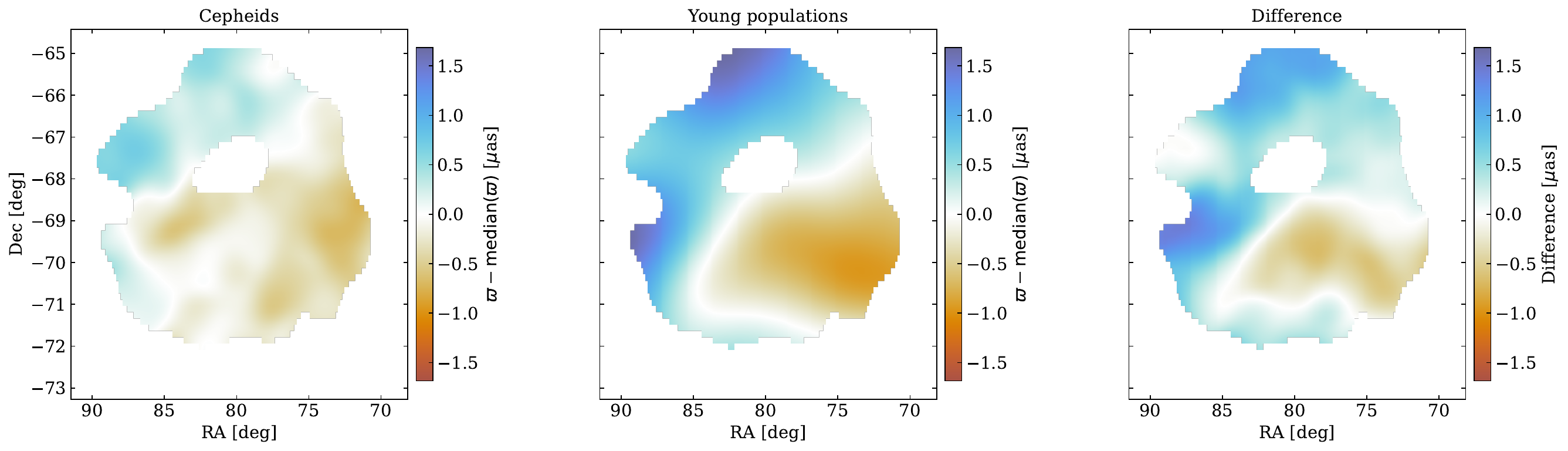}
    \caption{Parallax structure of the LMC inferred from Cepheid period--Wesenheit residuals (left) and the young-stars map (middle). Both maps are smoothed and expressed as $\varpi - \mathrm{median}(\varpi)$ over the same sky region. The right panel shows their difference (\Gaia minus Cepheids).}
\label{fig:cepheid_parallax_difference}
\end{figure*}

We computed $S_{\rm Cep}=\varpi_{\rm Cep} - \mathrm{median}(\varpi_{\rm Cep})$ and $S_{\rm map}=\varpi_{\rm map} - \mathrm{median}(\varpi_{\rm map})$. These quantities describe the relative spatial structure of the Cepheid parallaxes and the smoothed parallax map. We then calculated the differences, $S_{\rm map}-S_{\rm Cep}$, and averaged them on a grid with 0.15\degr\ spacing in ($\alpha, \delta$), using inverse-variance weights based on the combined uncertainties and a Gaussian kernel with $\sigma=0.30$\degr. To limit the contribution of regions with sparse Cepheid coverage, we restricted the comparison to pixels within the region containing 90\% of the smoothed Cepheid density. Figure~\ref{fig:cepheid_parallax_difference} shows the relative Cepheid map $S_{\mathrm{Cep}}$, the relative \Gaia young-star parallax map $S_{\mathrm{map}}$, and the smoothed difference map.   Both maps show a similar large-scale pattern. However, the parallax variations are larger in the \Gaia young-star map. This is reflected in the difference map, which shows positive residuals in the northern and eastern regions and negative residuals across the central region.

The Pearson correlation coefficient between the left and central panels of Fig.~\ref{fig:cepheid_parallax_difference} is $r=0.77$, and the RMS of the smoothed differences shown in the right panel is $0.53\,\mu\mathrm{as}$.  With the all-populations map, the Pearson correlation coefficient increases to $r=0.78$ and the RMS difference to $0.88\,\mu\mathrm{as}$. 

\subsection{Assessment from LMC Long Period Variables}
\label{sec:lpvs}
LPVs are solar-like oscillators \citep{Mosser13,Stello14}. In absolute magnitude space, the term LPV is typically associated with stars spanning from about 2 magnitudes below the red giant branch tip to roughly 3 magnitudes above it.  Because they are so luminous, their oscillation amplitudes are large enough (millimagnitudes) that they can be measured from ground-based photometry \citep[][]{KjeldsenBedding95}. However, unlike smaller stars like the Sun, they oscillate only in a few, low radial-order, modes.  The strong link between their pulsation frequencies and intrinsic stellar properties such as luminosity means they show clear period-luminosity relations for each radial order, making them powerful distance indicators, like Cepheids. Unlike Cepheids, however, they are extremely common, and in the LMC over 50\,000 LPVs have been detected \citep{Wood00,KissBedding03,2009AcA....59..239S,hey25}.
Recently, \citet{DR4-DPACP-254}
reported over 4 million LPV candidates from \Gaia DR4 data, including over 100\,000 in the LMC.  However, due to the relatively long \Gaia cadence, they did not report oscillations below 35 days. 

We first took the \citet{hey25} catalogue of Wesenheit magnitudes and pulsation periods, and adjusted the magnitudes according to our smoothed parallax map (Fig.~\ref{fig:significance_map}, top right), but found no evidence of the period-luminosity relations becoming narrower (more precise) as a result\footnote{Analogously, \citet{Anderson2024osargs} found no reduction in the scatter of period-Wesenheit relations for small amplitude LPVs when applying geometric corrections.}. This suggests that other factors dominate the observed widths of the relations. 

\begin{figure*}
    \centering
    \includegraphics[width=1\linewidth]{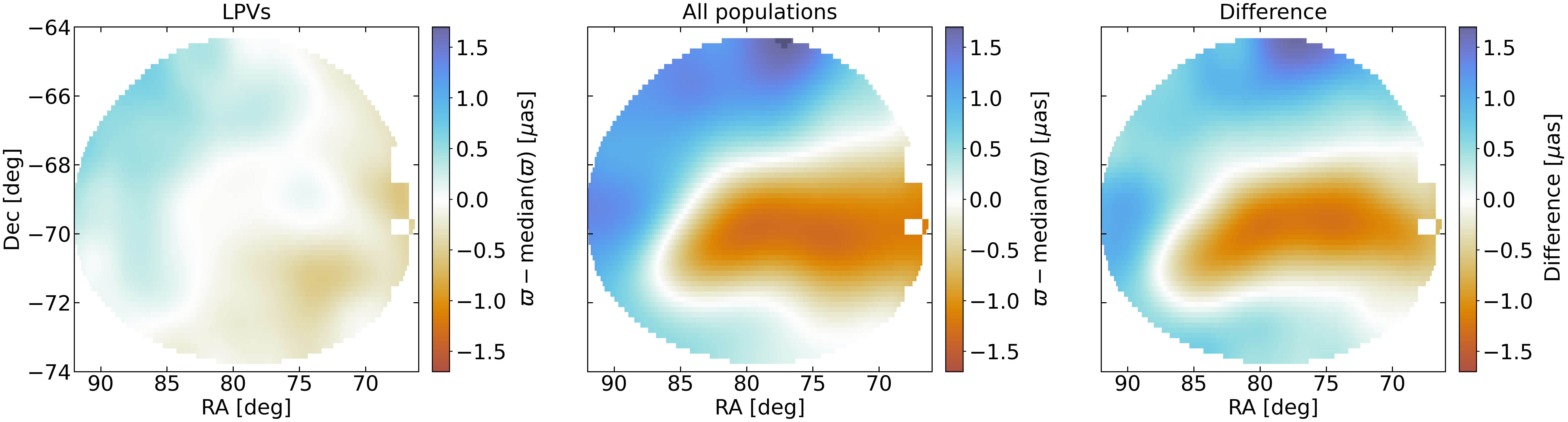}
    \caption{As in Fig.~\ref{fig:cepheid_parallax_difference}, but for LPVs and the parallax map for all populations. }
\label{fig:lpv_parallax_difference}
\end{figure*}

Secondly, we performed the opposite experiment, using the Wesenheit magnitudes of each star, to infer a relative parallax correction across the LMC field, similar to what we did for the Cepheids in the previous section.  Here though, we followed the approach of \citet{hey23}
to infer probabilistic distances using all oscillation periods and their amplitudes matched to the fitted period-luminosity relations from \citet{hey25}. Also, this time we used the all-populations map as the most relevant for comparison. The result is shown in Fig.~\ref{fig:lpv_parallax_difference} (left panel). Similarly to the Cepheid-based map (Fig.~\ref{fig:cepheid_parallax_difference}, left panel) the variation in the LPV-inferred parallax is much smaller than for the \Gaia parallax-based map (middle panel), although we do see some "dipole" tilt from the LPVs, which resembles the kinematic model in Fig.~\ref{fig:Model_Map} (left panel) and the geometry suggested by RR Lyrae stars \citep{Lengen2026b}.  The RMS difference between the LPV- and all-population maps is $0.69\,\mu\mathrm{as}$.

\section{3D spatial maps of the LMC}\label{sect:geometry_maps}
\begin{figure}
\centering
\includegraphics[width=\columnwidth]{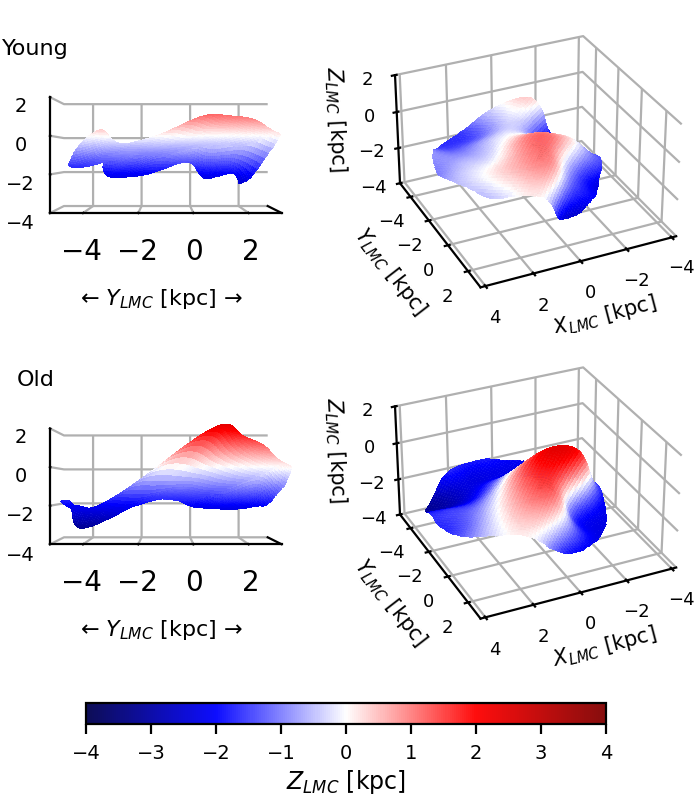}
\caption{Comparison of the 3D disc morphology between the young (top panels) and the old (bottom panels) populations in the intrinsic LMC frame. In each row, the panels show an edge-on view and an oblique top-down view (elevation = 30\degr; rotated 65$^\circ$). In both populations, the disc appears warped and corrugated.}
\label{fig:3dproj}
\end{figure}

In order to compare the 3D morphology between the young and the old populations, we derive their Cartesian coordinates in the LMC frame ($X_{\rm LMC}, Y_{\rm LMC}, Z_{\rm LMC}$), adopting central coordinates $(\alpha_C,\delta_C)=(80.6^\circ,-69.8^\circ)$, $\varpi$ = 21.8 $\mu$as, and an inclination and position angle of 28.5\degr\ and 138\degr, respectively, from the kinematic model from \cite{DR4-DPACP-203}. The 3D distribution of the young and the old populations is presented in Fig.~\ref{fig:3dproj} for both an edge-on projection and an oblique top-down view (elevation=30\degr), rotated by 65\degr azimuthally. Each panel is colour-coded by $Z_{\rm LMC}$, marking disc regions above (red) and below (blue) the LMC inclined plane. The edge-on projections show that the disc is warped (see also Fig.~\ref{fig:smoothed_map_pop}) such that the region around the bar is predominantly above the disc plane (positive $Z_{\rm LMC}$), while it bends towards negative $Z_{\rm LMC}$ in the outer regions. This S-shaped warp is more prominent in the older disc, where the downward vertical displacement reaches up to 3.5 kpc compared to $\sim$ 2 kpc in the younger counterpart. However, we caution against over-interpreting this apparent discrepancy in their vertical extent, as their parallax distributions remain consistent within uncertainties (see bottom panel in Fig.~\ref{fig:smoothed_old_young}). Finally, both the edge-on and top-down perspectives show the disc to be twisted and corrugated, which could be signatures of tidal interactions such as with the nearby SMC \citep{choi18,2022ApJ...927..153C}. Our maps resemble the same inner warped disc recovered in \cite{2026ApJ..1003....9O}, as shown in their Fig. 12 and 14, in which a variation of $\Delta Z \approx$ 3 kpc is reported for the inner 7\degr, although the amplitude of the vertical distortion is less prominent in our maps, particularly in the one based on the young population.

Vertical distortions in the LMC disc are most likely due to the interaction history of the galaxy, both with the SMC and with the Milky Way. In fact, the LMC's total mass of $1-1.5\times 10^{11}$ M$_\odot$ is a significant fraction (10$-$15\%) of the Milky Way mass, and thus their mutual interaction is very strong, particularly given the small impact parameter. This mutual interaction has produced as well a perturbation on the Galactic stellar halo, and a strong recoil response in the LMC is expected \citep{GaravitoCamargo2019, Erkal21, Petersen2021, Conroy2021, wake}. \cite{Besla+2012}, for example, used an N-body$+$hydrodynamic simulation of the Magellanic Cloud system, which included the mutual interaction of the LMC and SMC. The simulations reproduced the off-centred bar, the warped disc and the asymmetric outer structure. Our results add a new piece of evidence on the LMC warped disc through the direct measurements of \Gaia\ parallaxes.

\section{Discussion and conclusions} \label{sect:Conclu}

This work presents, for the first time, the 3D geometry of the LMC from direct astrometric measurements.
The construction of the parallax map was made possible primarily by the reduction of the parallax systematics in \Gaia DR4. For the LMC, the \Gaia DR3 angular covariance model implied a systematic uncertainty of approximately $7\,\mu$as on the mean parallax \citep{2021A&A...649A...2L}, while in DR4 it is $\sim 1\,\mu$as. This represents an improvement of roughly an order of magnitude. \Gaia DR4 benefits from nearly twice as many observations, new calibrations and improved instrument models, together with a new correction for the parallax bias. 

We showed that selecting stars based on the number of visibility periods ($N_{\rm VPU}>42$) improves the consistency of LMC parallax estimates as a function of magnitude. This selection could help to reduce the parallax uncertainties of star clusters as well as construct parallax maps of other nearby galaxies located close to the south ecliptic pole, such as the SMC, and identify high-quality samples for the calibration of distance indicators such as Cepheids, LPVs, or RR Lyrae stars. 

\Gaia DR4 measures an average parallax of the LMC of $21.5 \pm 1.0\,\mu$as, i.e., within a relative uncertainty of about $5\%$ dominated by angular covariance. This measurement is obtained from rather simple data selections and shown to be robust against further down-selection. In kpc, this corresponds to about $46.7\pm 2.3\,$kpc. In addition, we have employed the disc model fit by \cite{DR4-DPACP-203} to the available Gaia DR4 kinematic data as a proxy for the LMC's barycentre. The parallax of the corresponding kinematic centre is found at 21.06 $\pm$ 1.01 $\mu$as.

\Gaia DR4 parallaxes provide a direct view of the three-dimensional structure of the LMC.  The local mean parallaxes reach an uncertainty floor of about $1\,\mu$as, with bar-related deviations from the overall mean exceeding $2\sigma$ (see Fig.~\ref{fig:significance_map}). In this framework, three significant parallax regimes are found, corresponding to 1) the closer side of the LMC in the North-eastern warped disc; 2) a cliff-like steep transition towards the more internal regions of the galaxy; and 3) the further-away LMC's bar region and West external side of the disc in the direction of the Magellanic Bridge and the SMC. The morphology of the stellar density and the distribution of the H\,I gas seem to correlate with the revealed LMC geometry in several regions, opening new paths of exploration of the LMC dynamics and its history of interaction with the Milky Way and the SMC.

The orientation of the LMC's disc found from parallaxes is consistent with that found for a kinematic model by \cite{DR4-DPACP-203} using \Gaia DR4 proper motions and radial velocities, but the inclination of ${\sim}41$\degr\ is around $12$\degr\ greater than that of the kinematic model. However, we emphasise that the LMC’s geometry appears to be more complex than a single inclined plane. Therefore, the fitted parameters of a plane should be interpreted as the overall orientation of a much more complex system.

The well known distance of the LMC measured by DEBs agrees with our independent measurement based on the smoothed VPU sample to within $1\sigma$, corroborating the systematic uncertainty of $1\,\mu$as. The comparison with DEBs reveals offsets of 5\% and 2\% for the smoothed and Voronoi maps, respectively, with the \Gaia maps yielding shorter distances. The ages of the DEBs cannot explain these differences. This work highlights the potential of \Gaia-based distance maps, but further investigation is needed to understand the origin of these discrepancies.

The parallax map of young stars broadly reproduces the geometry traced by Cepheids, with an RMS parallax difference of $0.53\,\mu$as between the two maps (see Fig.~\ref{fig:cepheid_parallax_difference}). It is also similar to that inferred from the kinematic model (Sec.~\ref{sec:kinematic_model}).

Furthermore, the \Gaia DR4 parallax of the LMC agrees to within $1\sigma$ with both the TRGB \citep[$20.4\pm0.4\,\mu$as]{CruzReyes2026} and RR Lyrae \citep[$20.7\pm0.2\,\mu$as]{Lengen2026b} distances determined using the joint absolute RR Lyrae and type-II Cepheids calibration and resulting globular cluster distances based on \Gaia DR3 astrometry and photometry \citep{Lengen2026a}. Moreover, our comparison with the LPVs population yields an overall tilt in the parallax map similar to the kinematic model, with no clear evidence of higher-order variations. The RMS parallax difference between the LPV-based map and that of the \Gaia map for all LMC stellar populations is $0.69\,\mu$as (as shown in Fig.~\ref{fig:lpv_parallax_difference}).

It is important to highlight that, despite all the improvements, the uncertainty due to angular covariance still dominates the error budget, indicating that there is room for progress. Preliminary tests of \Gaia DR5 astrometry have begun, and we continue working to reduce the residual systematics, confident that further improvements will be achieved.

The \Gaia mission, primarily designed to build a 3D cartography of the Milky Way, is already going beyond the Galactic frontiers thanks to the \Gaia DR4 nominal mission data. This work illustrates \Gaia's capabilities to produce, for the first time, a direct extragalactic cartography at the microarcsecond level, opening new pathways of exploration of our Local Group environment.

\begin{acknowledgements}
This work presents results from the European Space Agency (ESA) space mission {\it Gaia}. {\it Gaia} data are being processed by the {\it Gaia} Data Processing and Analysis Consortium (DPAC). Funding for the DPAC is provided by national institutions, in particular the institutions participating in the {\it Gaia} Multilateral Agreement (MLA). The {\it Gaia} mission website is \url{https://www.cosmos.esa.int/gaia}. The {\it Gaia} archive website is \url{https://archives.esac.esa.int/gaia}. The detailed list of acknowledgements for the {\it Gaia} mission and data processing can be found in \citet{DR4-DPACP-297} and at \url{https://gea.esac.esa.int/archive/documentation/GDR4/Miscellaneous/sec_acknowl}. Instructions for how to acknowledge the use of {\it Gaia} data are given at \url{https://www.cosmos.esa.int/web/gaia-users/credits}.
This research made use of the NASA/IPAC Extragalactic Database, which is funded by the National Aeronautics and Space Administration and operated by the California Institute of Technology. This research has used NASA's Astrophysics Data System, the VizieR catalogue access tool (CDS, Strasbourg, France).
ARB thanks Lohan Dalle-Cazaux for the use of his Fourrier analysis routines during the intial analysis of this paper. RIA is funded by zukunft.niedersachsen, the joint science funding program of the Lower Saxony Ministry of Science and Culture and the Volkswagen Foundation.
DS is supported by the Australian Research Council (DP250104267).
OJA acknowledges funding from ``Swedish National Space Agency 2023-00154 David Hobbs The GaiaNIR Mission'' and ``Swedish National Space Agency 2023-00137 David Hobbs The Extended Gaia Mission.''
EP, RD and SK were supported in part by the Italian Space Agency (ASI) through contract ASI-INAF 2025-10-HH.0 to the National Institute for Astrophysics (INAF). 
\end{acknowledgements}


\bibliographystyle{aa}  
\bibliography{refs} 

\begin{appendix}

\section{The improvement in parallax in the VPU sample} \label{app:vpu_stats}

\begin{figure}[h!]
\centering
\includegraphics[width=\columnwidth]{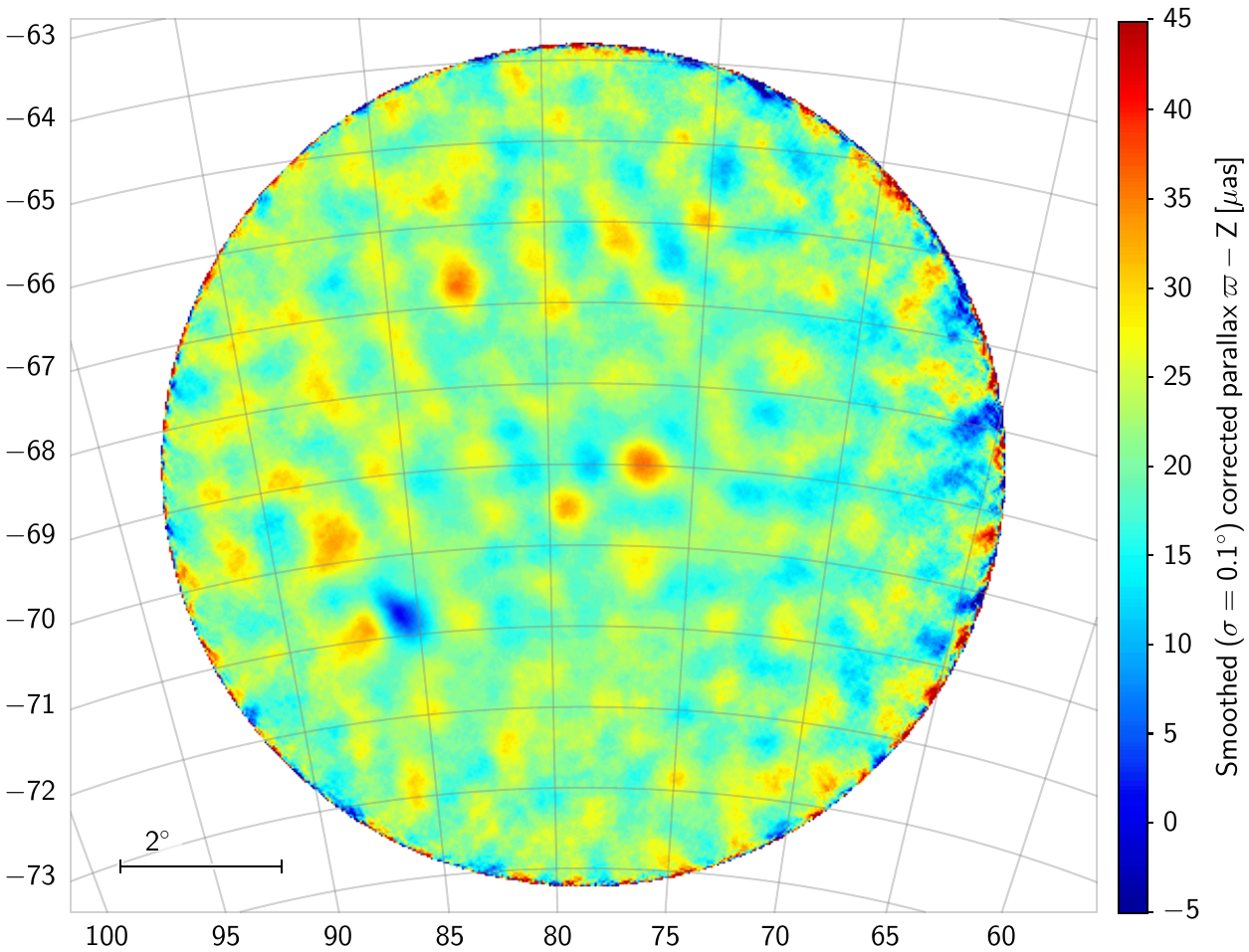}\\
\includegraphics[width=\columnwidth]{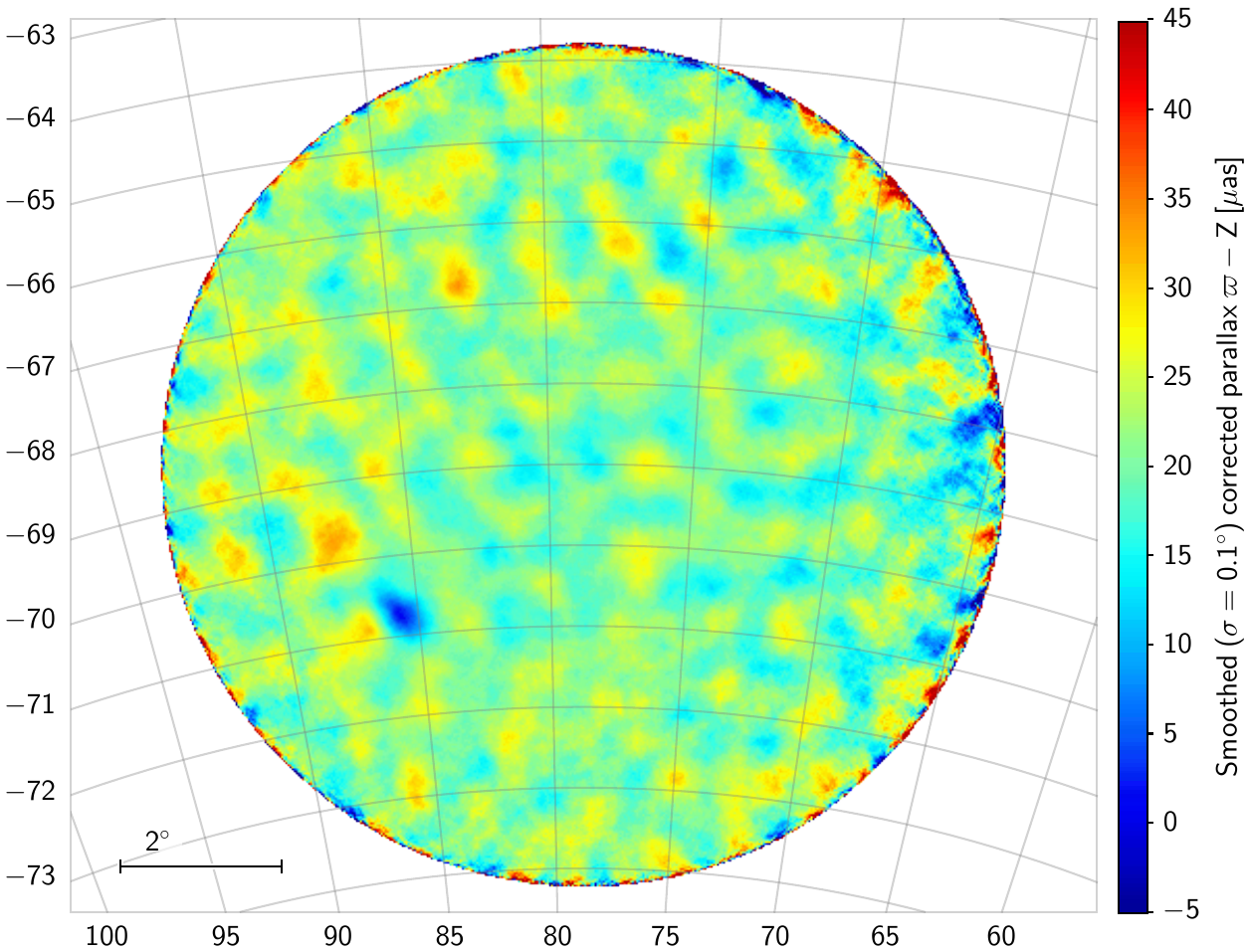}\\
\includegraphics[width=\columnwidth]{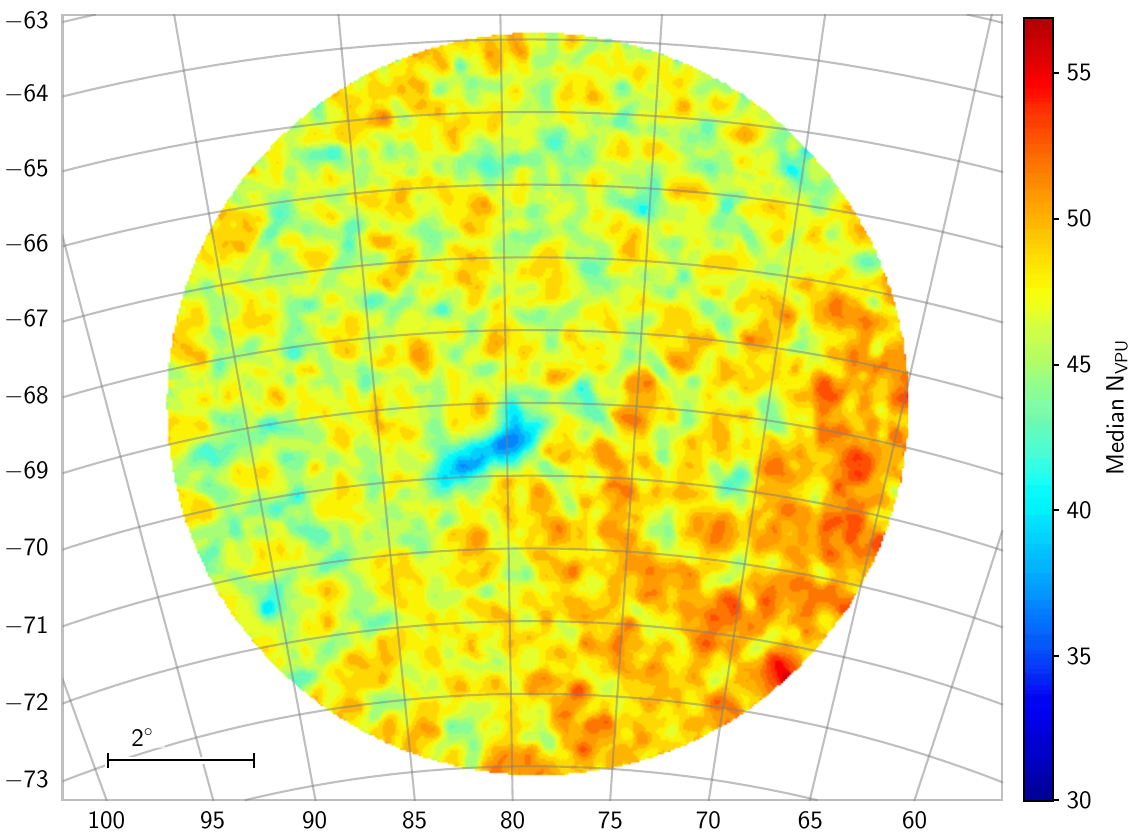}\\
\caption{Bias-corrected parallaxes for sources in the magnitude range 18$\leq$ $G$ $\leq$20. Top panel: Sample selected based on only quality cuts (see Eq.~\ref{eq:2}). Middle panel: Subsample obtained after applying the minimum VPU cut (see Eq.~\ref{eq:vpu}). Some of the remaining systematics are reduced in the central regions of the LMC. Bottom panel: Median N$_{\rm VPU}$ for the faint sources in the basic sample. The central regions tend to have lower N$_{\rm VPU}$ values.}
\label{fig:sky_plots}
\end{figure}

\begin{figure}[htpb]
    \centering
        \includegraphics[width=1\linewidth]{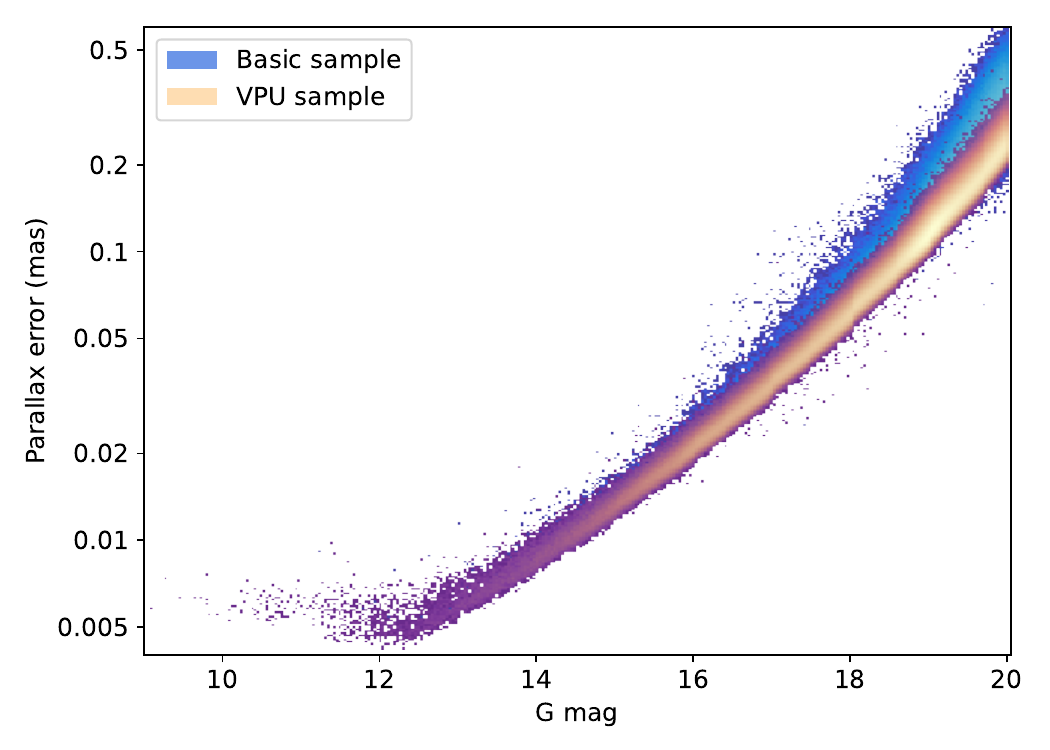}\\
            \includegraphics[width=1\linewidth]{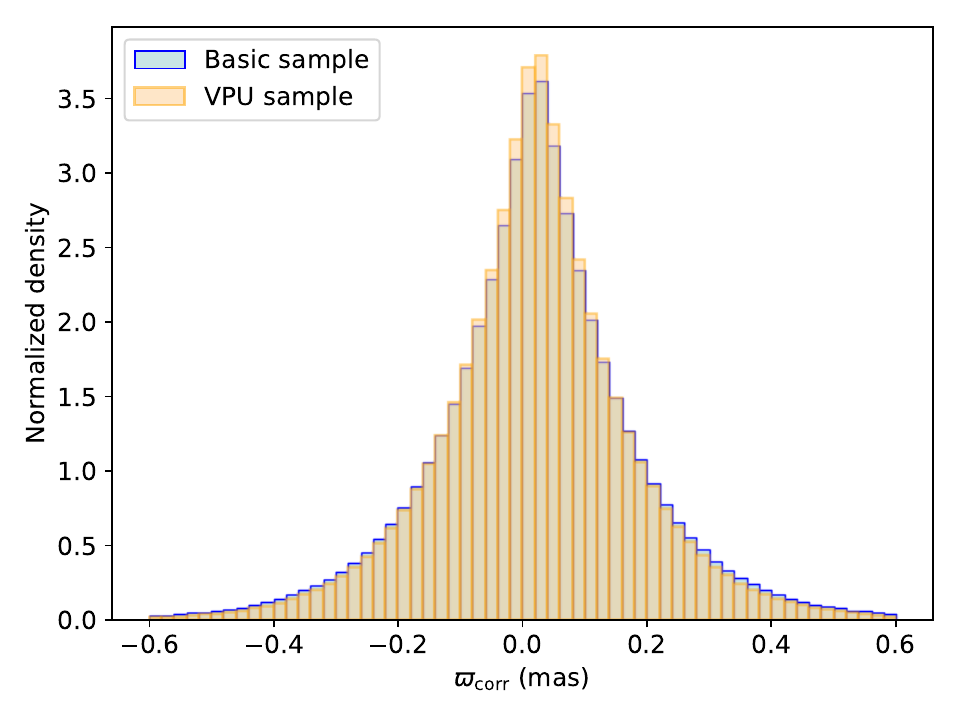}
    \caption{Top panel: Logarithmic parallax error vs mean $G-$band magnitude for the Basic (blue) and VPU (cream) samples. The $N_{\mathrm{VPU}} > 42$ selection selects stars with smaller parallax uncertainties, particularly at fainter magnitudes. Bottom panel: Histograms of the bias-corrected parallax distributions for the Basic and VPU samples, normalised by area. The VPU sample (88\% of the Basic sample) is slightly more peaked and exhibits narrower wings, consistent with smaller parallax uncertainties. }
    \label{fig:plxerror_vs_gmag}
\end{figure}

Figure~\ref{fig:sky_plots} shows the sky distribution of the bias-corrected parallax (smoothed with a Gaussian beam of width $\sigma = 0.1 $\degr) of the faint sources ($18 \leq G \leq 20$ mag) in the LMC area for the Basic sample (top panel), the refined selection, the VPU sample (middle panel), and the median N$_{\rm VPU}$ for the faint sources in the Basic sample (bottom panel). Overall, some of the fluctuations in the bias-corrected parallax are suppressed by the VPU selection compared to the Basic sample. Towards the centre of the LMC, the VPU sample provides a smoother map of the parallaxes, although at some positions, particularly on the east side, some of the fluctuations remained in the map. The variations are less pronounced than in the original LMC sample of \citetalias{DR4-DPACP-207}, see their Fig. 13. Quantitatively, the VPU $>$ 42 cut selects stars with smaller parallax uncertainties (as shown in the top panel of Fig.\,\ref{fig:plxerror_vs_gmag}), which become more numerous around $G>14$\,mag. The smaller parallax errors of stars with higher $N_{\rm VPU}$ are expected as described above. The VPU cut further shows a slightly more peaked and narrower (corrected) parallax distribution shown in the bottom panel of Fig.\,\ref{fig:plxerror_vs_gmag}, confirming the higher parallax quality of stars with greater  $N_{\rm VPU}$ and lower parallax uncertainties.

The angular covariance function $V(\theta)$ \citepalias[see Appendix E in][]{DR4-DPACP-207} remains essentially unchanged between the two samples, as the cut does not introduce additional spatially-correlated systematic error (see the analysis in Appendix~\ref{app:angular_covariance}).

\section{Voronoi tessellation of the LMC area} \label{app:voronoi}

\begin{figure}
\centering
\includegraphics[width=\columnwidth]{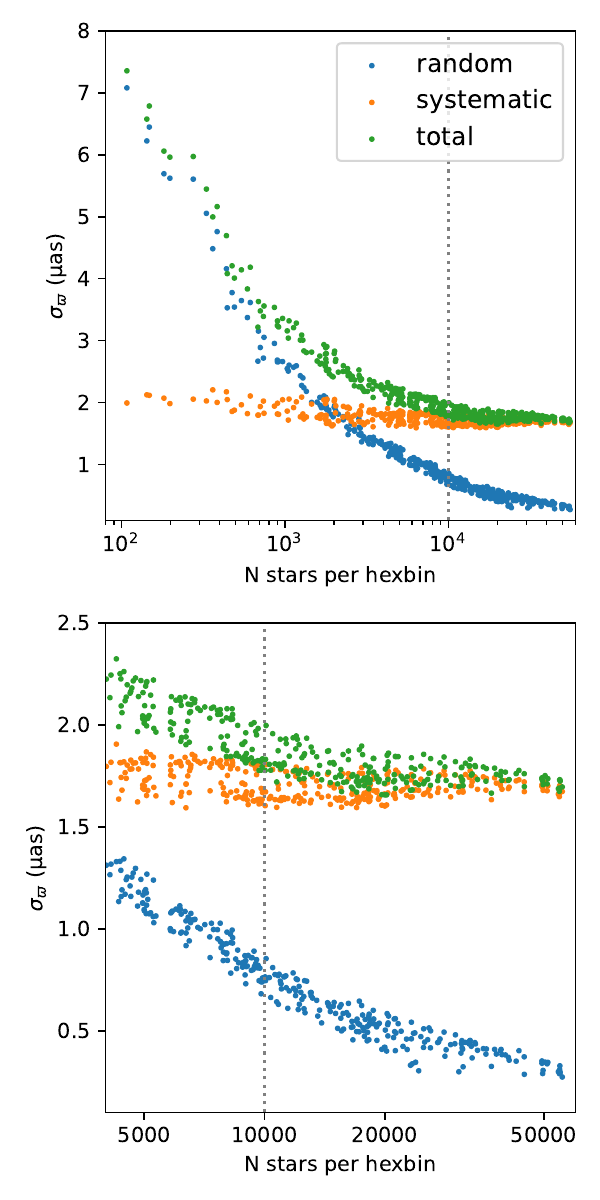}
\caption{Systematic (orange), random (blue), and total (green) parallax uncertainties as a function of the number of stars, $N$, per hexagonal bin. The top panel shows the full range and the bottom panel a zoom-in. The vertical dashed line marks N = 10\,000 stars.}
\label{fig:Nstars_sigma}
\end{figure}

In the following, we used weighted mean parallaxes to determine the parallax of each region of the LMC. They were derived for the different subsamples using Eq. 15 of \citetalias{DR4-DPACP-207}.  Computing the uncertainty of the weighted mean requires accounting for the angular covariance, but constructing a single $M\times M$ covariance matrix for all stars in the sample would be prohibitively expensive. We therefore performed the calculations within smaller regions. To determine an appropriate subsample size, we divided the LMC into hexagonal bins and examined how the systematic and random uncertainties varied with the number of sources per bin. Figure~\ref{fig:Nstars_sigma} shows the random, systematic, and total parallax uncertainties in each bin as a function of the number of stars per bin, $N$. As expected, the systematic uncertainty is independent of $N$, whereas the random uncertainty decreases with increasing $N$. The bottom panel of  Fig.~\ref{fig:Nstars_sigma} shows that beyond 10\,000 sources the random component contributes only marginally to the total uncertainty. Since the systematic uncertainty, driven by the angular covariance, already dominates the total error budget at 10\,000 stars per bin, we adopted this sample size to estimate the weighted mean parallax of the LMC. Section \ref{sec:smoothed_maps} addresses the covariance between the different regions.

\begin{figure}
\centering
\includegraphics[width=\columnwidth]{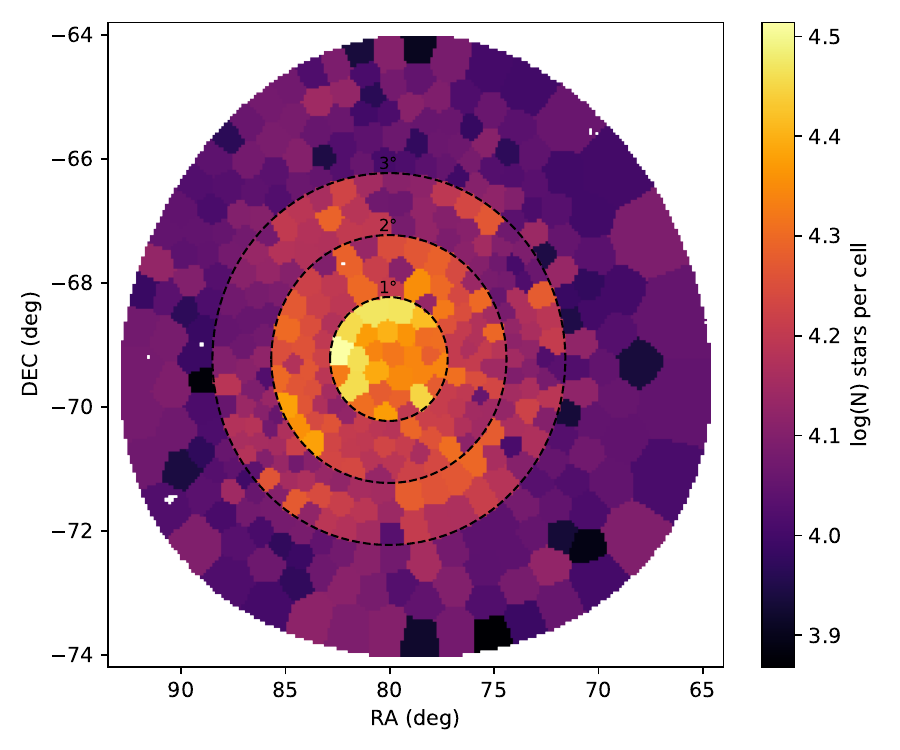}
\caption{Map of the Voronoi tessellation. The four rings defined are shown as black dashed circles. Inside each, a different number of target sources per cell were defined: [10\,000, 12\,000, 15\,000, 20\,000] sources from the outermost to the innermost ring.}
\label{fig:Nstars_Voronoi}
\end{figure}

Based on this, we defined the LMC tessellation bins with a target number of at least 10\,000 sources. Since the source density increases steeply towards the centre of the LMC, requiring all bins to contain the same number of sources would result in very small bins in the central regions. These would be affected by larger systematic uncertainties, as the parallax systematics are correlated on small angular scales and therefore do not average out over small areas. To avoid this effect, we partitioned the LMC into Voronoi cells using the adaptive binning algorithm of \citet{Cappellari2003}, applied independently within four concentric rings, centered at the median values  ($\alpha$, $\delta$) = (80.05, -69.23)\degr. In each ring, we adopted a different target number of sources per cell, increasing towards the centre ([10\,000, 12\,000, 15\,000, 20\,000] sources from the outermost to the innermost ring), so that the central cells cover a larger area. Figure~\ref{fig:Nstars_Voronoi} shows the distribution of Voronoi cells, the rings used to define the minimum number of sources and the logarithm of the number of sources in each cell.

\section{Angular covariance of the samples}\label{app:angular_covariance}

\begin{figure}[h!]
    \centering
    \includegraphics[width=1\linewidth]{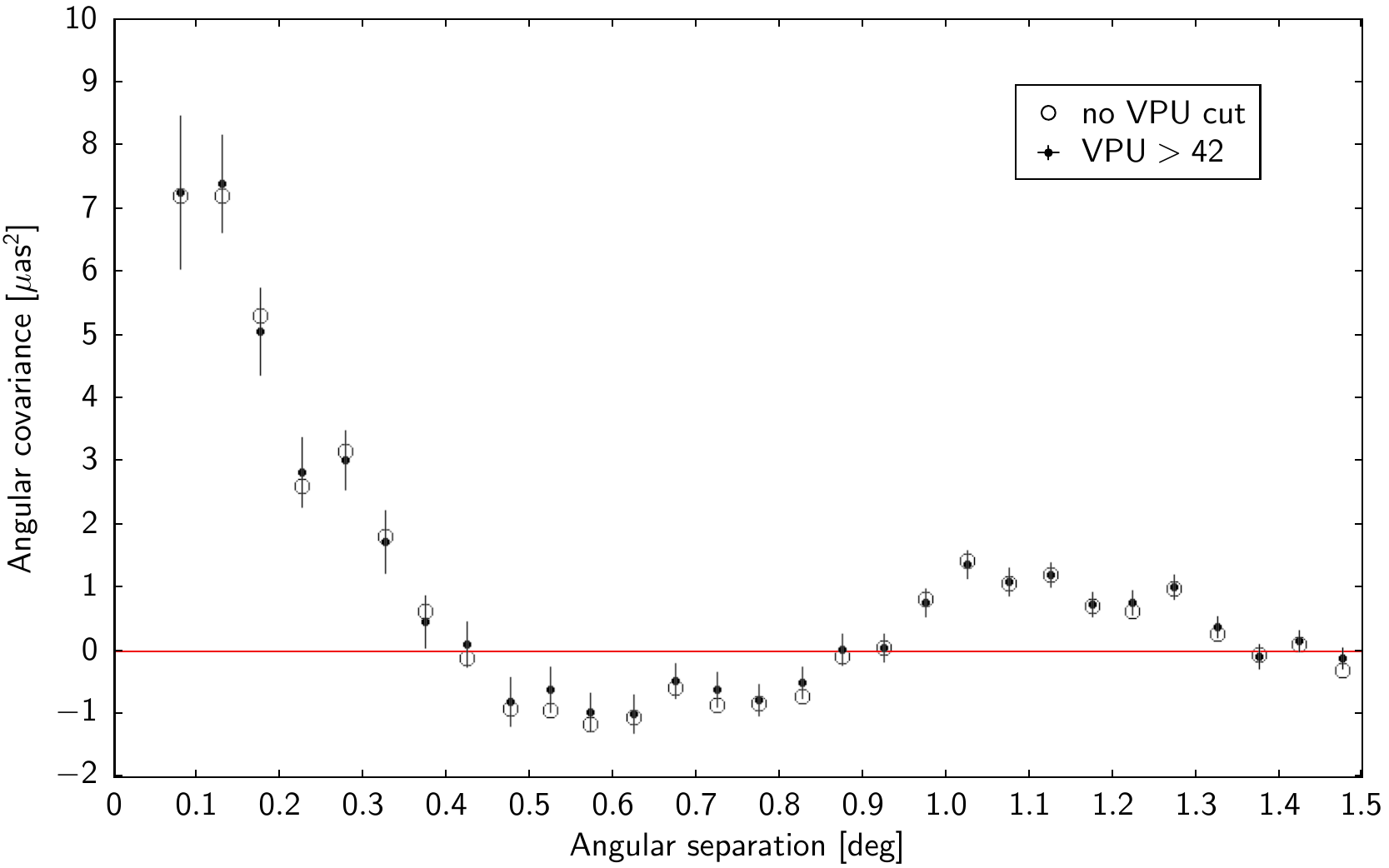}
    \caption{Angular covariance before (open) and after (black circles) applying $\mathrm{visibility\_periods\_used}>42$. Both samples otherwise have identical selection criteria. The angular covariance was obtained by dividing the sample using a HEALPix level 10, the median value per pixel and correcting for linear trends across the area.}
    \label{fig:covariance}
\end{figure}

Figure~\ref{fig:covariance} compares the angular covariance with and without the VPU cut, $V(\theta) = \langle \Delta\varpi_i\,\Delta\varpi_j \rangle$, where $\Delta\varpi$ is the bias-corrected parallax relative to each sample's mean, for the full samples ($G = 0-20$), derived as in \citetalias{DR4-DPACP-207}. Both samples have the same level of angular covariance, within the uncertainties. The VPU cut is effective in reducing the scatter of the bias-corrected parallax values across all the LMC area, without introducing an additional source of spatially-correlated uncertainties. 

\newpage
\section{Voronoi maps for the old and young populations}\label{app:pop_stats}

\begin{figure}[h]
    \centering
    \includegraphics[width=\columnwidth]{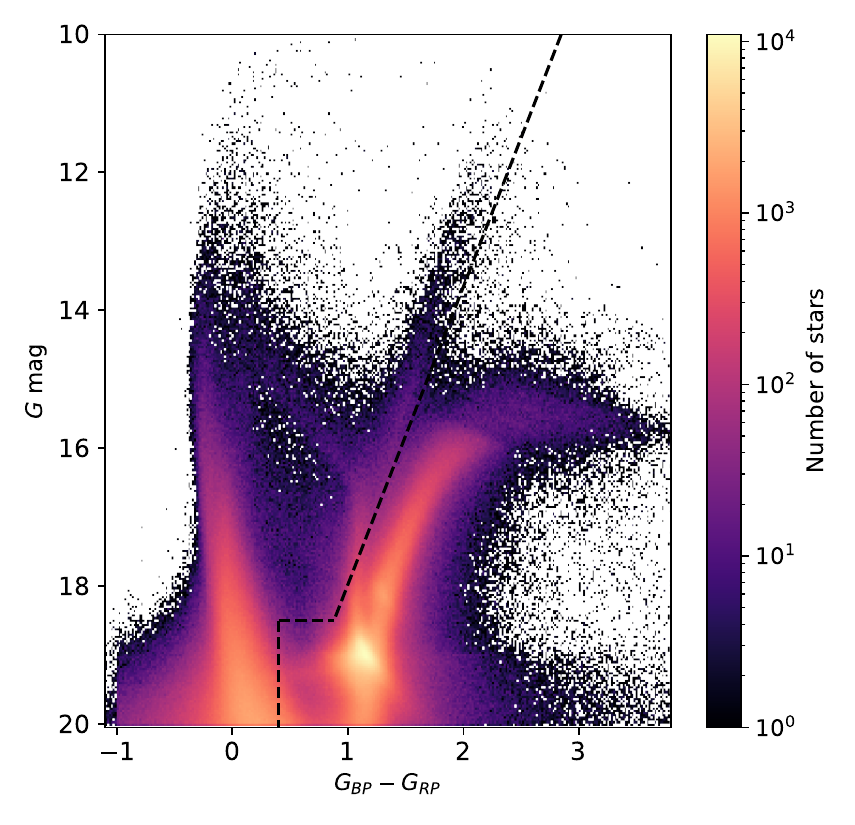}
    \caption{Colour-magnitude diagram of the VPU sample, after the outlier rejection through sigma clipping. The black dashed line shows the separation between the old (redder) and young (bluer) populations.}
    \label{fig:CMD_young_old}
\end{figure}

Section~\ref{sect:LMC_3D_populations} defines the selection of old and young populations in the LMC, based on its colour-magnitude diagram. The selection applied is illustrated in Figure~\ref{fig:CMD_young_old}. 

\begin{figure*}
    \centering
    \includegraphics[width=1\linewidth]{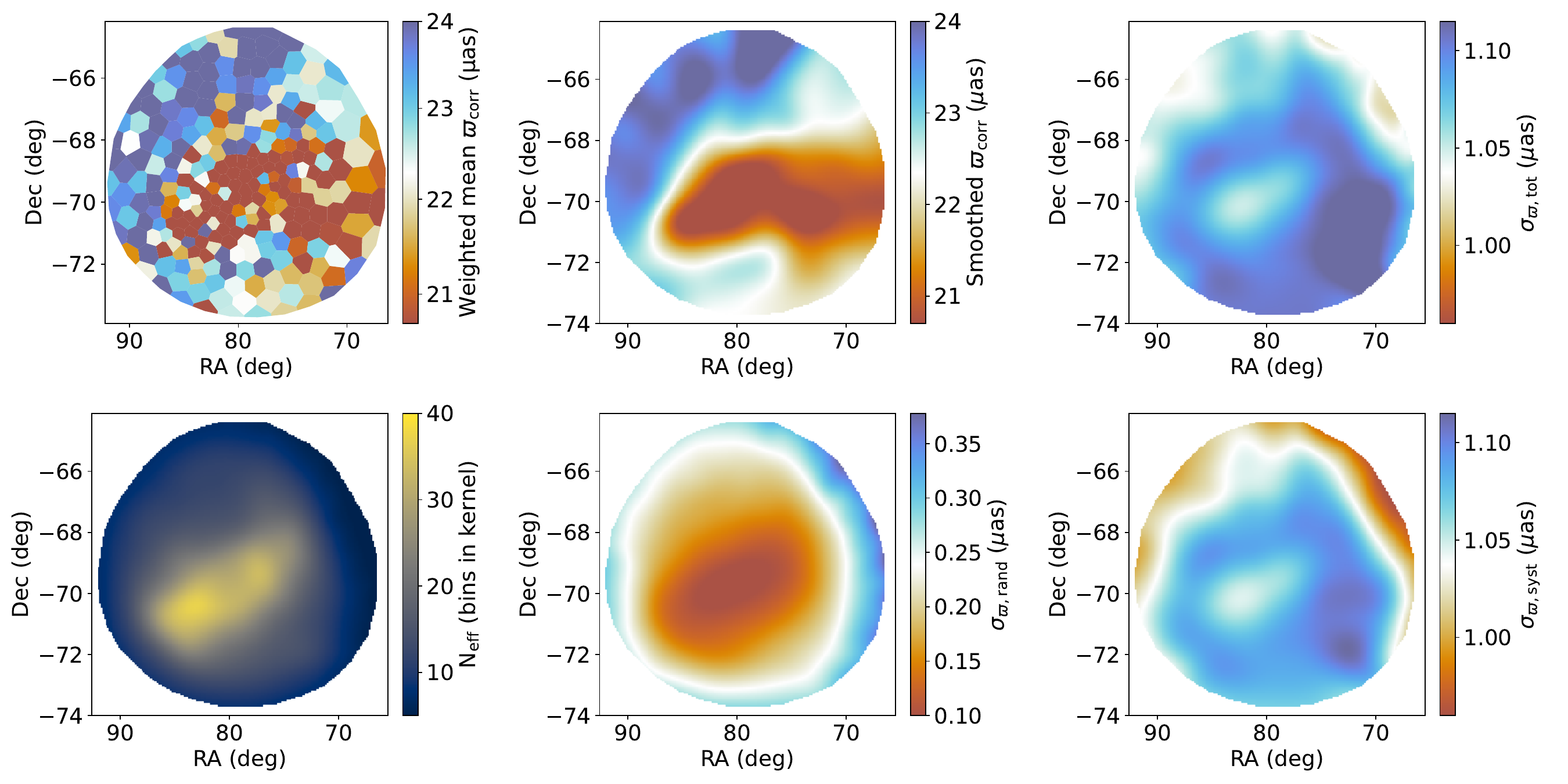}
    \caption{
    Weighted mean parallax for the old population. Top left: Voronoi cells for the old population with the weighted mean parallax for each cell. Top middle: Smoothed (using a Gaussian kernel $\sigma =0.85$ deg) parallax map. Top right: Map of the total uncertainty in the smoothed map of parallaxes. Bottom left: Number of effective cells used in the smoothing. Bottom middle and right: random and systematic parallax uncertainty in the smoothed parallax map.}
    \label{fig:old_stats}
\end{figure*}

\begin{figure*}
    \centering
    \includegraphics[width=1\linewidth]{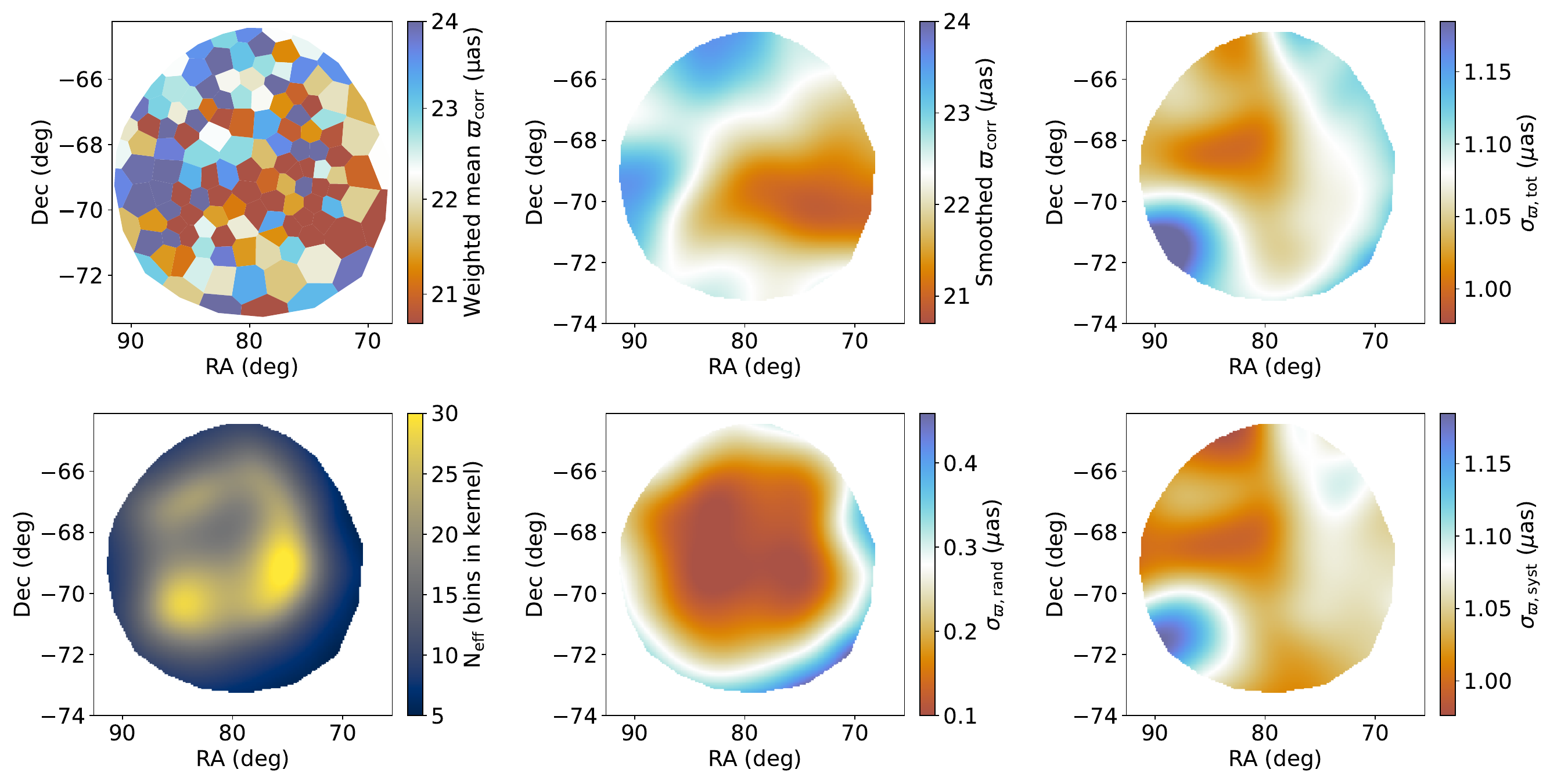}
    \caption{Weighted mean parallax for the young population. The panels are the same as in Fig.~\ref{fig:old_stats}. }
    \label{fig:young_stats}
\end{figure*}

Figures~\ref{fig:old_stats} and ~\ref{fig:young_stats} show the Voronoi tessellation used (top left panels), considering the different number of sources in each sample. In particular, 297 cells were used in the Voronoi tessellation of the old population, with a minimum, maximum and mean number of sources per cell of $\approx$8\,000, $\approx$36\,000 and $\approx$14\,000, respectively. For the young population, we used 130 cells, with a mean of $\approx$15\,000 sources per cell, and a minimum and maximum of 9\,000 and 33\,000 stars, respectively. 

\section{Distance estimates from the parallax measurements}\label{app:distances}

Given a measured parallax with its uncertainty of the form $\varpi_{obs}\pm \sigma_{\varpi}$, the probability density that the true parallax is $\varpi$ is quantified by the Gaussian likelihood
\begin{equation}
    \label{Eq_likelihood}
    P(\varpi_{obs}|\varpi; \sigma_{\varpi}) \propto \exp{\left(-\frac{(\varpi-\varpi_{obs})^2}{2\sigma^2_{\varpi}}\right)},
\end{equation}
while the impossibility of negative distances is introduced by the prior $P(\varpi)=\theta(\varpi)$, where $\theta(\varpi)$ is the Heaviside function. No correlation terms are considered for simplicity. Multiplying the likelihood times the prior, and expressing the true parallax as the inverse of the distance ($\varpi=r^{-1}$), we obtain a posterior of the form
\begin{equation}
    \label{Eq_posterior}
    P(r|\varpi_{obs}; \sigma_{\varpi}) \propto r^{-2} \exp{\left(-\frac{(r^{-1}-\varpi_{obs})^2}{2\sigma^2_{\varpi}}\right)}\theta(r),
\end{equation}
where the term $r^{-2}$ corresponds to the Jacobian of the transformation. The probability $P(r|\varpi_{obs}; \sigma_{\varpi})$ given by Eq.~(\ref{Eq_posterior}) has a maximum at 
\begin{equation}
    \label{Eq_rmode}
    r_{mode} = \frac{\sqrt{\varpi_{obs}^2+8\sigma_{\varpi}^2}-\varpi_{obs}}{4\sigma_{\varpi}^2},
\end{equation}
while the cumulative probability distribution can be computed analytically as
\begin{equation}
    \label{Eq_cumprob}
    \begin{aligned}
    P&(r'<r|\varpi_{obs};\sigma_{\varpi}) 
    &= \frac{1-\operatorname{erf}\left(\frac{r^{-1}-\varpi_{obs}}{\sqrt{2}\sigma_{\varpi}}\right)}{1+\operatorname{erf}\left(\frac{\varpi_{obs}}{\sqrt{2}\sigma_{\varpi}}\right)}.
    \end{aligned}
\end{equation}
This expression can be inverted to obtain the distance at any quantile, $Q$, as
\begin{equation}
    \label{Eq_r_of_Q}
   \frac{1}{r}=\varpi_{obs} + \sqrt{2}\sigma_{\varpi}\operatorname{erf^{-1}}\left(1-Q-Q\operatorname{erf}\left(\frac{\varpi_{obs}}{\sqrt{2}\sigma_{\varpi}}\right) \right).
\end{equation}

Thus, by setting the appropriate values of $Q$ we can obtain the median distance ($Q=0.5$) and the upper ($Q=0.84$) and lower ($Q=0.16$) confidence limits. Note that, when the relative parallax error is small ($\sigma_{\varpi}/\varpi_{obs} \rightarrow 0$), the median converges to $r=1/\varpi_{obs}$ as expected. 
\newpage 
\section{Comparison of the DEBs with the Voronoi, unsmoothed, parallax map}

\begin{figure}
    \centering
    \includegraphics[width=0.99\linewidth]{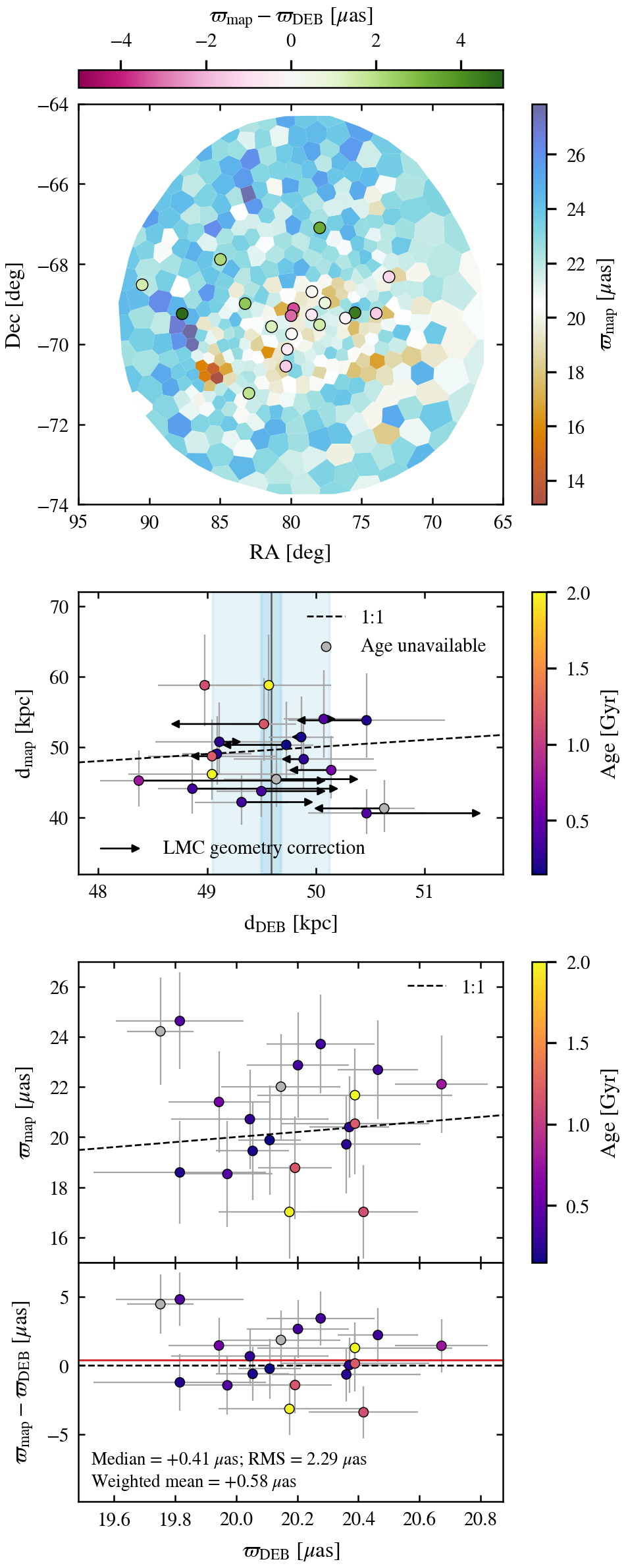}
    \caption{Same as Fig.~\ref{fig:debs_NicolasDistribution}  but using the Voronoi map instead of the smoothed map. The distance middle panel is based on the methodology described in Sect.~\ref{sec:distance}.}
    \label{fig:debs_NicolasDistribution_smooth}
\end{figure}

In Sect.~\ref{sec:debs}, we compared the smoothed parallax map for all populations with the DEBs from \cite{2019Natur.567..200P}. This appendix compares the unsmoothed version of the same map with all DEBs in Fig.~\ref{fig:debs_NicolasDistribution_smooth}. The median difference $\varpi_{\rm map} - \varpi_{\rm DEB}$ is $+0.41\,\mu$as, while the scatter is $2.29\,\mu$as. As shown in Sect.~\ref{sec:debs}, smoothing the map reduces the scatter, but increases the median difference to $0.95\,\mu$as, which is comparable to the mean uncertainty of the smoothed map ($\sim 1\,\mu$as).

\end{appendix}

\end{document}